\documentclass[10pt,aps,prd,twocolumn,nofootinbib,amsmath,amssymb,
  superscriptaddress,floatfix]{revtex4-2}

\usepackage{graphicx}
\graphicspath{{./}{figures/}}
\usepackage[dvipsnames]{xcolor}
\usepackage{bm}
\usepackage[expansion=false]{microtype}
\usepackage{hyperref}
\hypersetup{colorlinks=true,linkcolor=NavyBlue,citecolor=NavyBlue,
  urlcolor=NavyBlue,breaklinks=true,
  pdftitle={Analytical and Semi-Analytical Benchmark Solutions for Second-Order Dissipative Hydrodynamics in Bjorken and Gubser Flows},
  pdfauthor={Jose C. Jimenez, Junior Ururi},
  pdfkeywords={Relativistic hydrodynamics; DNMR theory; quark-gluon plasma;
Bjorken flow; Gubser flow}}

\newif\ifshowchanges
\showchangesfalse         % Clean version after revision
\DeclareRobustCommand{\chg}[1]{\ifshowchanges{\color{blue}#1}\else#1\fi}

\begin{document}
\raggedbottom

\title{Analytical and Semi-Analytical Benchmark Solutions for\\
Second-Order Dissipative Hydrodynamics in Bjorken and Gubser Flows}

\author{Jos\'e C. Jim\'enez}
\affiliation{Department of Astrophysics, The Brazilian Center for Research
in Physics (CBPF), Rua Dr. Xavier Sigaud, 150, URCA,
Rio de Janeiro CEP 22210-180, RJ, Brazil}
\affiliation{Department of Physics, San Diego State University, San Diego, CA, 92182, USA}

\author{Junior Ururi}
\affiliation{Grupo de Astrof\'isica Te\'orica y Part\'iculas, Escuela Profesional de F\'isica,
Universidad Nacional de San Agust\'in de Arequipa,
Av. Independencia S/N, Arequipa 04000, Peru}

\date{\today}

\begin{abstract}
We develop analytical and semi-analytical benchmark solutions
for relativistic dissipative hydrodynamics with a nonzero
conserved number density under Bjorken and Gubser symmetries.
The models employ a selected second-order
Denicol--Niemi--Moln\'ar--Rischke (DNMR) truncation, a Gamma-law
equation of state, and kinetic-theory-motivated transport
coefficients. For nonconformal Bjorken flow, the shear stress
and an auxiliary longitudinal diffusion current are obtained
in closed form on the ideal-order background, while bulk
pressure and energy density are evaluated by quadrature.
Across 40 sampled parameter pairs with
$0.05\leq\bar\eta\leq0.6$ and $0.05\leq m/T_0\leq1$, the
maximum pointwise relative discrepancy of the energy density
remains below $1\%$. The first-pass shear-stress discrepancy
reaches about $17\%$, while one further iteration reduces the
shear-stress and diffusion discrepancies to below $0.25\%$
and at most about $2.01\%$, respectively.
For conformal Gubser flow, recursively matched local solutions
expressed through elementary and Gauss hypergeometric functions
exhibit first-order global error reduction under interval refinement.
At the relaxation-phase threshold $\delta_\chi=10^{-3}$, the
maximum profile-amplitude-normalized discrepancies from the
coupled numerical solution are below $0.09\%$ for the
reported fields of the customary initialization.
An alternative initialization on an earlier hypersurface
maintains positive effective pressures and a maximum
absolute longitudinal shear-to-enthalpy ratio below $0.15$
over the sampled profiles, with energy and shear-stress discrepancies
below $0.05\%$ under the same normalization.
We specify the initial data and coordinate reconstruction
required to use these solutions as reference tests for
(3+1)-dimensional hydrodynamic codes.
\end{abstract}

\maketitle

%%%%%%%%%%%%%%%%%%%%%%%%%%%%%%%%%%%%%%%%%%%%%%%%%%%%%%%%%%%%%%%%%%%%%%%%%%%%%%%%
\section{Introduction}
\label{sec:introduction}
%%%%%%%%%%%%%%%%%%%%%%%%%%%%%%%%%%%%%%%%%%%%%%%%%%%%%%%%%%%%%%%%%%%%%%%%%%%%%%%%

Relativistic hydrodynamics provides an effective description
of the collective evolution of strongly interacting matter
produced in ultrarelativistic heavy-ion collisions
\cite{JeonHeinz2015,Shen_2020}.
Dissipative effects, including shear and bulk viscosity and
conserved-charge diffusion, require an extension beyond ideal
hydrodynamics. Early formulations of transient relativistic
dissipative hydrodynamics were developed by Israel
\cite{Israel1976} and Israel and Stewart
\cite{IsraelStewart1979}.
A systematic kinetic-theory derivation was later developed by
Denicol, Niemi, Moln\'ar, and Rischke (DNMR)
\cite{Denicol2012}, in which the evolution equations are
organized through a power counting in Knudsen and inverse
Reynolds numbers. Numerical implementations incorporating
viscous stresses and net-baryon diffusion have been developed
for heavy-ion applications at finite baryon density
\cite{Denicol2018,Du2020}.

Symmetry-reduced flows provide controlled settings for examining
dissipative dynamics and testing hydrodynamic implementations.
Bjorken flow describes boost-invariant longitudinal expansion
with transverse homogeneity \cite{Bjorken1983}, whereas Gubser
flow incorporates azimuthally symmetric transverse expansion
through additional conformal symmetries
\cite{Gubser2010,GubserYarom2011}.
Analytical solutions and relaxation attractors in Bjorken
hydrodynamics have been investigated by Jaiswal et al.~\cite{Jaiswal2019}. Marrochio et al.~\cite{Marrochio2015}
and Pang et al.~\cite{Pang2015} developed viscous Gubser
solutions and corresponding numerical benchmarks.

Exactly solvable kinetic models have also played an important
role in these studies. Solutions of the relativistic Boltzmann
equation in the relaxation-time approximation for Bjorken and
Gubser flows \cite{Florkowski2013,Denicol2014Gubser} have been
used to assess dissipative and anisotropic hydrodynamic
descriptions. Within hydrodynamics, attractor behavior in
longitudinally expanding systems has been examined in
Refs.~\cite{Heller2015,DenicolNoronha2018,Jaiswal2019}, while
comparisons of anisotropic and higher-order formulations
have been extended to transverse expansion
\cite{Martinez2017,Chattopadhyay2018}.
These complementary studies establish symmetry-reduced
solutions as valuable tools for investigating relaxation,
pressure anisotropy, and the accuracy of hydrodynamic models.
Controlled numerical tests also facilitate the identification
of implementation errors before extending simulations to more
general geometries \cite{Molnar_2010}.

Particularly relevant precedents are the finite-density
benchmarks of Du and Heinz \cite{Du2020}, who tested their
(3+1)-dimensional code \textsc{BEShydro} using numerically
integrated reduced equations. Their Bjorken tests exercise
shear stress, bulk pressure, and longitudinal baryon diffusion.
Their conformal Gubser test includes an auxiliary longitudinal
diffusion current evolved on a viscous background.
More recently, Ingles et al.~\cite{Ingles2026} constructed
semi-analytical viscous Gubser solutions with conserved
baryon number, strangeness, and electric charge, employing
equations of state with chemical-potential dependence.
They used their solutions, with vanishing diffusion currents,
to benchmark a smoothed-particle hydrodynamics (SPH) code.
These developments motivate complementary analytical
representations for reduced systems with conserved densities
and dissipative relaxation.

In the present work, we construct reference solutions within
a selected DNMR-type second-order truncation. We employ a
Gamma-law equation of state with a single-component ideal-gas
thermodynamic closure, following the formulation discussed
by Pandya et al.~\cite{Pandya}. In this effective model,
the temperature entering the relaxation times depends
algebraically on both the energy density $\mathcal E$ and
the conserved number density $\mathcal N$.
The closure allows us to include the thermodynamic feedback
of the dissipative stresses in a relatively simple coupled
system. For Bjorken flow a finite mass parameter is retained,
yielding a nonconformal configuration with shear and bulk
viscous contributions. For Gubser flow we take the massless
limit with $\Gamma=4/3$, giving the conformal relation
$P_0=\mathcal E/3$. The adopted thermodynamics and transport
prescription define a controlled model for benchmark studies.

Longitudinal diffusion is included as an auxiliary relaxation
mode in both configurations, following the strategy of
Ref.~\cite{Du2020}. A nonzero longitudinal current breaks
rapidity-reflection symmetry. Its divergence vanishes, and it
is decoupled from the energy-momentum sector within the
adopted truncation. The gradient-driven source of diffusion
vanishes under the symmetry assumptions, allowing the
relaxation equation and its geometric terms to be tested.
This mode complements the tests of shear relaxation and,
in the nonconformal Bjorken configuration, bulk relaxation.

We construct analytical and semi-analytical approximations
to the coupled ordinary differential equations describing
each flow. For Bjorken flow, evaluating the thermodynamic
coefficients on the ideal-order background gives closed
expressions for the shear stress and the auxiliary diffusion
current. The bulk pressure and the dissipative correction
to the energy density are subsequently obtained by
quadrature. A further iteration incorporates the corrected
thermodynamic background in the shear and diffusion
equations and restores the bulk-to-shear contribution in
the shear equation. We examine its accuracy over a range of
viscosities and initial mass-to-temperature ratios.

For conformal Gubser flow, we develop a recursive
piecewise construction for shear stress, energy density,
and diffusion, expressed locally through elementary and
Gauss hypergeometric functions. The thermodynamic state
is updated at each interval boundary. A semi-analytical
variant preserves the exterior shear-relaxation exponential
and evaluates the energy source by quadrature.
The accuracy of both constructions is controlled by a
threshold on the accumulated local relaxation phase and
assessed through interval refinement.

In both flows, direct numerical integration of the coupled
reduced equations provides the primary reference.
The analytical representations offer complementary tests
and quantify the effects of approximating the thermodynamic
feedback and dissipative couplings. By specifying the
equation of state, transport coefficients, initial conditions,
and error normalization, the benchmarks allow the accuracy
required for a particular numerical test to be assessed.
We also provide the reconstruction of the hydrodynamic
variables on surfaces of constant Milne proper time,
including the independent and dependent tensor components
needed to initialize a multidimensional code.

To examine the physical scope of the Gubser benchmarks,
we compare effective principal pressures and the magnitude
of the shear-stress correction for different initial
conditions. The customary initialization at $\rho=0$
requires backward integration to reconstruct its outer
transverse region. We therefore also consider an earlier
initial hypersurface from which the equations are integrated
forward in de Sitter time, and examine the effect of the
initial shear stress. This comparison helps identify a
configuration with smaller dissipative corrections for
numerical validation. Throughout, the accuracy of the
analytical constructions is assessed with respect to the
specified reduced equations. The physical applicability
of the hydrodynamic model requires separate consideration
of the strength of dissipative stresses and gradients.

The paper is organized as follows.
Section~\ref{sec:theoretical_framework} introduces the
hydrodynamic framework, the thermodynamic closure, and the
transport parametrization.
Sections~\ref{sec:bjorken} and~\ref{sec:gubser} present the
analytical constructions for Bjorken and Gubser flow,
respectively.
The numerical methodology and the results are discussed
in Secs.~\ref{sec:numerical_methodology}
and~\ref{sec:results_discussion}.
Section~\ref{sec:benchmark_protocol} describes the use of
the solutions as benchmarks for multidimensional codes, and
Sec.~\ref{sec:conclusions} summarizes our conclusions.
We use natural units $\hbar=c=k_B=1$ and the metric signature
$(+,-,-,-)$, restoring factors of $\hbar c$ explicitly
when expressing numerical results in physical units.

%%%%%%%%%%%%%%%%%%%%%%%%%%%%%%%%%%%%%%%%%%%%%%%%%%%%%%%%%%%%%%%%%%%%%%%%%%%%%%%%
\section{Framework}
\label{sec:theoretical_framework}
%%%%%%%%%%%%%%%%%%%%%%%%%%%%%%%%%%%%%%%%%%%%%%%%%%%%%%%%%%%%%%%%%%%%%%%%%%%%%%%%

\subsection{Relativistic dissipative hydrodynamics}
\label{subsec:hydrodynamic_variables}

The energy-momentum tensor and conserved number current
are decomposed as \cite{Denicol2012,Du2020}
\begin{align}
T^{\mu\nu}
&=\mathcal E u^\mu u^\nu
 -(P_0+\Pi)\Delta^{\mu\nu}+\pi^{\mu\nu},
\label{eq:energy_momentum_tensor}\\
N^\mu&=\mathcal N u^\mu+n^\mu,
\label{eq:baryon_current}
\end{align}
where $u^\mu u_\mu=1$ and
$\Delta^{\mu\nu}=g^{\mu\nu}-u^\mu u^\nu$ projects onto the local
rest space. The quantities $\mathcal E$, $P_0$, and $\mathcal N$
denote the local rest-frame energy density, equilibrium pressure,
and conserved number density, respectively. In heavy-ion
applications $\mathcal N$ plays the role of the net-baryon density,
and we refer to $n^\mu$ as the baryon diffusion current.
The dissipative fields are the bulk pressure $\Pi$,
shear-stress tensor $\pi^{\mu\nu}$, and diffusion current $n^\mu$.
The shear-stress tensor satisfies
\begin{equation}
\pi^{\mu\nu}=\pi^{\nu\mu},\quad
u_\mu\pi^{\mu\nu}=0,\quad
\pi^\mu{}_{\mu}=0.
\label{eq:shear_constraints}
\end{equation}
We adopt the Landau frame, in which the fluid four-velocity is
the future-directed timelike eigenvector of $T^{\mu\nu}$,
\begin{equation}
u_\mu T^{\mu\nu}=\mathcal E u^\nu.
\label{eq:landau_condition}
\end{equation}
The diffusion current is orthogonal to the fluid four-velocity,
\begin{equation}
u_\mu n^\mu=0.
\label{eq:diffusion_orthogonality}
\end{equation}
The evolution obeys the covariant conservation laws
\begin{align}
\nabla_\mu T^{\mu\nu}&=0,
\label{eq:energy_momentum_conservation}\\
\nabla_\mu N^\mu&=0.
\label{eq:baryon_conservation}
\end{align}
Here $\nabla_\mu$ denotes the covariant derivative
associated with the Levi-Civita connection of the
spacetime metric \cite{Carroll2004}.

\subsection{DNMR evolution equations}
\label{subsec:dnmr_equations}

We employ a selected second-order relaxation system based
on the DNMR moment expansion of the relativistic Boltzmann
equation \cite{Denicol2012,Du2020}. We write
$D=u^\mu\nabla_\mu$, $\theta=\nabla_\mu u^\mu$, and
$\nabla_\perp^\mu=\Delta^{\mu\nu}\nabla_\nu$. The shear tensor is
\begin{equation}
\sigma^{\mu\nu}=\nabla^{\langle\mu}u^{\nu\rangle},
\label{eq:shear_tensor_definition}
\end{equation}
where angular brackets indicate symmetric, traceless
projection orthogonal to $u^\mu$ (and projection onto the
rest space for a single index).

The dissipative equations retained in this work are
\begin{align}
\tau_\Pi D\Pi+\Pi
={}&-\zeta\theta-\delta_{\Pi\Pi}\Pi\theta
+\lambda_{\Pi\pi}\pi^{\mu\nu}\sigma_{\mu\nu},
\label{eq:dnmr_bulk_general}\\
\tau_\pi D\pi^{\langle\mu\nu\rangle}+\pi^{\mu\nu}
={}&2\eta\sigma^{\mu\nu}
-\delta_{\pi\pi}\pi^{\mu\nu}\theta
\nonumber\\
&-\tau_{\pi\pi}\pi^{\lambda\langle\mu}
\sigma^{\nu\rangle}{}_{\lambda}
+\lambda_{\pi\Pi}\Pi\sigma^{\mu\nu},
\label{eq:dnmr_shear_general}\\
\tau_n D n^{\langle\mu\rangle}+n^\mu
={}&\kappa_n\nabla_\perp^\mu\left(\frac{\mu_B}{T}\right)
-\delta_{nn}n^\mu\theta
\nonumber\\
&-\lambda_{nn}n_\nu\sigma^{\mu\nu}.
\label{eq:dnmr_diffusion_general}
\end{align}
Here $\eta$ and $\zeta$ are the shear and bulk viscosities,
$\kappa_n$ is the baryon diffusion coefficient, and $\mu_B$ is
the chemical potential associated with the conserved charge.
The relaxation times are $\tau_\pi$, $\tau_\Pi$, and $\tau_n$.
Vorticity-dependent contributions vanish for the flows considered.
The truncation omits acceleration-dependent terms, terms quadratic
in the inverse Reynolds numbers \cite{Denicol2012}, and other
nonlinear couplings not displayed above. In particular, the
auxiliary longitudinal diffusion current has vanishing divergence
in both symmetry reductions, and the retained bulk and shear
equations contain no diffusion-current terms. The current can
therefore relax without modifying the background evolution.
Terms quadratic in $n^\mu$ could otherwise source the bulk
or shear stress.

\subsection{Gamma-law equation of state}
\label{subsec:gamma_eos}

We use a Gamma-law equation of state with an
ideal-gas thermodynamic closure, following the
formulation discussed by Pandya et al.\ \cite{Pandya}:
\begin{equation}
P_0=(\Gamma-1)(\mathcal E-m\mathcal N),
\label{eq:gamma_eos}
\end{equation}
where $1<\Gamma<2$ and $m$ is a constant rest-mass
parameter. The temperature and enthalpy density are
\begin{align}
T&=(\Gamma-1)\left(\frac{\mathcal E}{\mathcal N}-m\right),
\label{eq:gamma_temperature}\\
h&\equiv\mathcal E+P_0
=\Gamma\mathcal E-(\Gamma-1)m\mathcal N.
\label{eq:enthalpy_density}
\end{align}
For isentropic variations at fixed entropy per conserved
particle, the adiabatic sound speed is
\begin{equation}
c_s^2=\frac{\Gamma P_0}{h},
\label{eq:sound_speed_gamma}
\end{equation}
or, explicitly,
\begin{equation}
c_s^2=
\frac{\Gamma(\Gamma-1)(\mathcal E-m\mathcal N)}
{\Gamma\mathcal E-(\Gamma-1)m\mathcal N}.
\label{eq:sound_speed_explicit}
\end{equation}
We take $\mathcal N>0$ and $T>0$, and define
\begin{equation}
\Phi\equiv\frac13-c_s^2.
\label{eq:phi_definition}
\end{equation}
For the Bjorken configuration we use $\Gamma=4/3$ with
$m>0$; consequently,
\begin{equation}
\begin{gathered}
\mathcal E=\mathcal N(m+3T),\qquad
h=\mathcal N(m+4T),\\
\Phi=\frac{m}{3(m+4T)}.
\end{gathered}
\label{eq:phi_gamma_43}
\end{equation}
For the conformal Gubser flow we instead take $m=0$ and
$\Gamma=4/3$, so that $P_0=\mathcal E/3$ and $\Phi=0$.
Notice that the identification $P_0=\mathcal N T$ is an additional
single-component ideal-gas assumption, not a generic
relation between QGP pressure and net-baryon density.

\subsection{Transport coefficients\\ and approximation scheme}
\label{subsec:transport_coefficients}

We follow the simplified kinetic-theory-motivated
parametrization employed by Du and Heinz \cite{Du2020},
using the small-mass results of Denicol, Jeon, and Gale
as guidance \cite{DenicolJeonGale2014}. The shear-sector
coefficients are
\begin{align}
\frac{\eta}{\tau_\pi}&=\frac{h}{5},
\label{eq:shear_transport_ratio}\\
\frac{\delta_{\pi\pi}}{\tau_\pi}&=\frac43,\qquad
\frac{\tau_{\pi\pi}}{\tau_\pi}=\frac{10}{7},
\nonumber\\
\frac{\lambda_{\pi\Pi}}{\tau_\pi}&=\frac65.
\label{eq:shear_bulk_coupling}
\end{align}
With the constant dimensionless parameter
$\bar\eta\equiv\eta T/h$, Eq.~\eqref{eq:shear_transport_ratio} gives
\begin{equation}
\tau_\pi=\frac{5\bar\eta}{T}.
\label{eq:tau_pi_definition}
\end{equation}
Since $h=Ts+\mu_B\mathcal N$, where $s$ is the entropy density,
$\bar\eta$ reduces to $\eta/s$ at vanishing chemical potential.
For $\mu_B\mathcal N\ne0$ the two ratios generally differ.

For the bulk sector we take
\begin{align}
\frac{\zeta}{\tau_\Pi}&=15\Phi^2h,
\label{eq:bulk_transport_ratio}\\
\frac{\delta_{\Pi\Pi}}{\tau_\Pi}&=\frac23,\qquad
\frac{\lambda_{\Pi\pi}}{\tau_\Pi}=\frac85\Phi.
\label{eq:bulk_shear_coupling}
\end{align}
The factor $15$ is the approximate prescription in
Ref.~\cite{Du2020}. The corresponding small-mass
14-moment calculation gives approximately $14.55$
\cite{DenicolJeonGale2014}. In the nonconformal
Bjorken model we prescribe a constant $\zeta=\zeta_0>0$,
which yields
\begin{equation}
\tau_\Pi=\frac{\zeta_0}{15\Phi^2h},
\label{eq:tau_Pi_definition}
\end{equation}
for $\Phi\ne0$. With this choice and $\Gamma=4/3$, the
integrating factor of the bulk equation on the ideal Bjorken
background has the elementary form given in
Eq.~\eqref{eq:Mbulk_closed}. If $\tau_{\Pi,0}$ is specified instead,
$\zeta_0=15\tau_{\Pi,0}\Phi_0^2 h_0$.
In the conformal Gubser system the bulk channel is
excluded by putting $\Pi=\zeta=0$, i.e. Eq.~\eqref{eq:tau_Pi_definition}
is not evaluated at $\Phi=0$.

For baryon diffusion, we choose
\begin{align}
\tau_n&=\frac{C_B}{T},
\label{eq:tau_n_definition}\\
\delta_{nn}&=\tau_n,\qquad
\lambda_{nn}=\frac35\tau_n,
\label{eq:lambda_nn_definition}
\end{align}
where $C_B>0$. In both symmetry reductions used here,
$\nabla_\perp^\mu(\mu_B/T)=0$, so the source proportional
to $\kappa_n$ drops out.

These relations specify a phenomenological DNMR-type
closure, not exact microscopic transport coefficients
for a massive Gamma-law gas. In particular, the
near-massless approximation is better motivated when
$z(\tau)=m/T(\tau)$ remains small throughout Bjorken
evolution. The Gamma-law thermodynamics does not
reproduce every coefficient in a systematic small-$z$
kinetic expansion. For instance, Eq.~\eqref{eq:phi_gamma_43}
gives $\Phi=z/12+\mathcal O(z^2)$ for $z\ll1$, whereas the
single-component relativistic Boltzmann gas at vanishing
chemical potential gives
$1/3-c_s^2=z^2/36+\mathcal O(z^4)$ \cite{DenicolJeonGale2014}.
The approximate analytical treatment in Bjorken evaluates
thermodynamic coefficients on zeroth-order profiles and neglects
the bulk-to-shear term at leading order. The coupled equations
retained for the numerical comparison do not make that latter
simplification. Gubser uses a separate piecewise construction
described in Sec.~\ref{sec:gubser}.

%%%%%%%%%%%%%%%%%%%%%%%%%%%%%%%%%%%%%%%%%%%%%%%%%%%%%%%%%%%%%%%%%%%%%%%%%%%%%%%%%%%%%%%%%%%%%%%%%%%%%%%%%%%%%%%%%%%%%%%%%%%%%%%%%%%%%%%%%%%%%%%%%%%%%%%%%%%%%%%%%%%%%%%%%%%%%%%%%%%%%%%%%%%%%%%%%%%%%%%%%%%%%%%%%%%%%%%%%%%%%%%%%%%%%%%%%%%%%%%%%%%%%%%%%%%%%%%%%%%%%%%%%%%%%%%%%%%%%%%%%%%%%%%%%%%%%%

\section{Bjorken Flow}
\label{sec:bjorken}

\subsection{Bjorken symmetry and Milne coordinates}
\label{subsec:bjorken_geometry}

The Bjorken flow is invariant under longitudinal boosts,
transverse translations, and rotations in the transverse plane
\cite{Bjorken1983,Florkowski2010}.
Starting from the Minkowski line element,
\begin{equation}
ds^2=dt^2-dx^2-dy^2-dz^2,
\label{eq:minkowski_metric}
\end{equation}
we introduce the proper time $\tau$ and spacetime
rapidity $\eta_s$ through
\begin{align}
\tau&=\sqrt{t^2-z^2},
\label{eq:milne_tau}\\
\eta_s&=\tanh^{-1}(z/t),
\label{eq:milne_eta}
\end{align}
with $t=\tau\cosh\eta_s$ and
$z=\tau\sinh\eta_s$. The line element becomes
\begin{equation}
ds^2=d\tau^2-dx^2-dy^2-\tau^2d\eta_s^2,
\label{eq:milne_metric}
\end{equation}
so that
\begin{equation}
g_{\mu\nu}=\operatorname{diag}(1,-1,-1,-\tau^2).
\label{eq:milne_metric_tensor}
\end{equation}
The nonzero Christoffel symbols are
\begin{equation}
\Gamma^{\tau}_{\eta_s\eta_s}=\tau,\qquad
\Gamma^{\eta_s}_{\tau\eta_s}
=\Gamma^{\eta_s}_{\eta_s\tau}=\frac1\tau.
\label{eq:milne_christoffel}
\end{equation}
All hydrodynamic scalar fields depend only on $\tau$,
and the comoving four-velocity is
\begin{equation}
u^\mu=(1,0,0,0).
\label{eq:bjorken_velocity}
\end{equation}
The comoving derivative acting on scalars and the expansion rate are
\begin{equation}
D=\frac{d}{d\tau},\qquad\theta=\frac1\tau.
\label{eq:bjorken_kinematics}
\end{equation}
The nonzero components of the shear tensor are
\begin{equation}
\sigma^{xx}=\sigma^{yy}=\frac{1}{3\tau},\qquad
\sigma^{\eta_s\eta_s}=-\frac{2}{3\tau^3}.
\label{eq:bjorken_sigma_components}
\end{equation}
The unique independent shear-stress variable is
\begin{equation}
\pi(\tau)\equiv-\tau^2\pi^{\eta_s\eta_s}(\tau),
\label{eq:bjorken_shear_definition}
\end{equation}
with transverse components
\begin{equation}
\pi^{xx}=\pi^{yy}=\frac{\pi}{2}.
\label{eq:bjorken_shear_transverse}
\end{equation}
The longitudinal and transverse pressures are
\begin{align}
P_L&=P_0+\Pi-\pi,
\label{eq:bjorken_longitudinal_pressure}\\
P_T&=P_0+\Pi+\frac{\pi}{2}.
\label{eq:bjorken_transverse_pressure}
\end{align}
The longitudinal component of the diffusion current
is denoted by $n^{\eta_s}(\tau)$, with a raised
index throughout. A nonzero value is compatible with
longitudinal boost invariance but not with the additional
discrete reflection symmetry $\eta_s\mapsto-\eta_s$.
We therefore treat it as an auxiliary relaxation mode.

\subsection{Reduced hydrodynamic equations}
\label{subsec:bjorken_equations}

With an overdot denoting $d/d\tau$, the temporal component
of energy-momentum conservation yields
\begin{equation}
\dot{\mathcal E}=-\frac{\mathcal E+P_L}{\tau},
\label{eq:Bjorken_energy}
\end{equation}
and hence
\begin{equation}
\dot{\mathcal E}
=-\frac{\mathcal E+P_0+\Pi-\pi}{\tau}.
\label{eq:Bjorken_final_E}
\end{equation}
Spatial homogeneity reduces number conservation to
\begin{equation}
\dot{\mathcal N}=-\frac{\mathcal N}{\tau}.
\label{eq:Bjorken_final_N}
\end{equation}
The shear contraction entering the bulk equation is
$\pi^{\mu\nu}\sigma_{\mu\nu}=\pi/\tau$.

The independent shear relaxation equation, obtained by
specializing the selected DNMR-type system to Bjorken
symmetry \cite{Denicol2012,Du2020}, is
\begin{equation}
\tau_\pi\dot\pi+\pi
=\frac{4\eta}{3\tau}
-\left(\delta_{\pi\pi}+\frac{\tau_{\pi\pi}}{3}\right)
\frac{\pi}{\tau}
+\frac{2\lambda_{\pi\Pi}}{3}\frac{\Pi}{\tau}.
\label{eq:Bjorken_shear}
\end{equation}
Using the ratios specified in
Sec.~\ref{subsec:transport_coefficients},
\begin{equation}
\frac{\delta_{\pi\pi}}{\tau_\pi}
+\frac{\tau_{\pi\pi}}{3\tau_\pi}
=\frac43+\frac{10}{21}=\frac{38}{21},
\end{equation}
and $2\lambda_{\pi\Pi}/(3\tau_\pi)=4/5$, we obtain
\begin{equation}
\dot\pi=-\frac{T}{5\bar\eta}\pi
+\frac{4h}{15\tau}
-\frac{38\pi}{21\tau}
+\frac{4\Pi}{5\tau}.
\label{eq:Bjorken_final_pi}
\end{equation}

The bulk-pressure equation reduces to
\begin{equation}
\tau_\Pi\dot\Pi+\Pi
=-\frac{\zeta_0}{\tau}
-\delta_{\Pi\Pi}\frac{\Pi}{\tau}
+\lambda_{\Pi\pi}\frac{\pi}{\tau}.
\label{eq:Bjorken_bulk}
\end{equation}
After substitution of the bulk transport ratios,
\begin{equation}
\dot\Pi=-\frac{15\Phi^2h}{\zeta_0}\Pi
-\frac{15\Phi^2h}{\tau}
-\frac{2\Pi}{3\tau}
+\frac{8\Phi\pi}{5\tau}.
\label{eq:Bjorken_final_Pi}
\end{equation}

For the contravariant diffusion component, the
covariant comoving derivative and shear contraction obey
\begin{equation}
D n^{\langle\eta_s\rangle}
=\dot n^{\eta_s}+\frac{n^{\eta_s}}{\tau},\qquad
n_\nu\sigma^{\eta_s\nu}
=\frac{2n^{\eta_s}}{3\tau}.
\label{eq:bjorken_diffusion_geometry}
\end{equation}
Because $\nabla_\perp^{\eta_s}(\mu_B/T)=0$,
the selected diffusion relaxation equation becomes
\begin{equation}
\tau_n\dot n^{\eta_s}+n^{\eta_s}
=-\left(\tau_n+\delta_{nn}
+\frac23\lambda_{nn}\right)
\frac{n^{\eta_s}}{\tau}.
\label{eq:Bjorken_diffusion}
\end{equation}
Using $\tau_n=C_B/T$,
$\delta_{nn}=\tau_n$, and
$\lambda_{nn}=3\tau_n/5$, we finally obtain
\begin{equation}
\dot n^{\eta_s}
=-\left(\frac{T}{C_B}+\frac{12}{5\tau}\right)n^{\eta_s}.
\label{eq:Bjorken_final_n}
\end{equation}
For comparison, the covariant component is
$n_{\eta_s}=-\tau^2n^{\eta_s}$ and obeys a different
equation, with $2/(5\tau)$ in place of $12/(5\tau)$.

The pressure and temperature are obtained from the
Gamma-law equation of state,
\begin{align}
P_0(\tau)&=(\Gamma-1)
\left[\mathcal E(\tau)-m\mathcal N(\tau)\right],
\label{eq:bjorken_pressure_closure}\\
T(\tau)&=(\Gamma-1)
\left[\frac{\mathcal E(\tau)}{\mathcal N(\tau)}-m\right],
\label{eq:bjorken_temperature_closure}
\end{align}
with $h$ and $\Phi$ as defined in
Sec.~\ref{subsec:gamma_eos}.
The reduced coupled system evolves
\begin{equation}
\mathbf Y(\tau)=
\begin{pmatrix}
\mathcal E(\tau) & \mathcal N(\tau) &
\pi(\tau) & \Pi(\tau) & n^{\eta_s}(\tau)
\end{pmatrix}^{\!T}.
\label{eq:bjorken_state_vector}
\end{equation}
For prescribed model parameters and initial conditions,
Eqs.~\eqref{eq:Bjorken_final_E},
\eqref{eq:Bjorken_final_N},
\eqref{eq:Bjorken_final_pi},
\eqref{eq:Bjorken_final_Pi}, and
\eqref{eq:Bjorken_final_n} determine the Bjorken
reference evolution. Analytical approximations to this
system are developed below and compared against its
coupled numerical solution.

% ============================================================
% III.C. IDEAL-ORDER BACKGROUND
% ============================================================

\subsection{Ideal-order background}
\label{subsec:bjorken_ideal}

We first determine the zeroth-order thermodynamic
profiles used in the analytical treatment of the
dissipative equations. Neglecting dissipative
contributions at this order, the conservation laws
reduce to
\begin{align}
\dot{\mathcal{E}}^{(0)}
&=
-\frac{\mathcal{E}^{(0)}+P_0^{(0)}}{\tau},
\label{eq:bjorken_energy_ideal}
\\
\dot{\mathcal{N}}^{(0)}
&=
-\frac{\mathcal{N}^{(0)}}{\tau}.
\end{align}

The number-conservation equation can be integrated
independently of the dissipative variables, giving
\begin{equation}
\mathcal{N}(\tau)
=
\mathcal{N}_0\frac{\tau_0}{\tau}.
\label{eq:N_exact}
\end{equation}
This expression is also exact for the coupled
dissipative system, since the divergence of the
longitudinal diffusion current vanishes under
the assumed spatial homogeneity.

Substituting the Gamma-law equation of state
\eqref{eq:gamma_eos} into the ideal energy
equation yields
\begin{equation}
\dot{\mathcal{E}}^{(0)}
+\frac{\Gamma}{\tau}\mathcal{E}^{(0)}
=
\frac{(\Gamma-1)m\mathcal{N}_0\tau_0}{\tau^2}.
\label{eq:energy_ideal_linear}
\end{equation}

With the initial condition
$\mathcal{E}^{(0)}(\tau_0)=\mathcal{E}_0$,
the solution is
\begin{equation}
\mathcal{E}^{(0)}(\tau)
=
A\left(\frac{\tau_0}{\tau}\right)^\Gamma
+
B\left(\frac{\tau_0}{\tau}\right),
\label{eq:E0}
\end{equation}
where
\begin{equation}
A=\mathcal{E}_0-m\mathcal{N}_0,
\qquad
B=m\mathcal{N}_0.
\label{eq:bjorken_AB}
\end{equation}

The corresponding pressure and temperature
follow directly from the thermodynamic closure:
\begin{align}
P_0^{(0)}(\tau)
&=
(\Gamma-1)A
\left(\frac{\tau_0}{\tau}\right)^\Gamma,
\label{eq:P0_ideal}
\\
T^{(0)}(\tau)
&=
T_0
\left(\frac{\tau_0}{\tau}\right)^{\Gamma-1},
\label{eq:T0_compact}
\end{align}
with
\begin{equation}
T_0
\equiv T^{(0)}(\tau_0)
=
(\Gamma-1)\frac{A}{\mathcal{N}_0}.
\label{eq:bjorken_initial_temperature}
\end{equation}

Finally, the zeroth-order enthalpy density is
\begin{equation}
h^{(0)}(\tau)
=
\Gamma A
\left(\frac{\tau_0}{\tau}\right)^\Gamma
+
B\left(\frac{\tau_0}{\tau}\right).
\label{eq:enthalpy_ideal}
\end{equation}

These profiles determine the thermodynamic
coefficients entering the approximate
dissipative evolution equations.

% ============================================================
% III.D. ANALYTICAL SOLUTION FOR SHEAR STRESS
% ============================================================

\subsection{Analytical solution for shear stress}
\label{subsec:bjorken_shear_solution}

We consider the shear-stress evolution
equation \eqref{eq:Bjorken_final_pi}, evaluating
its thermodynamic coefficients on the
zeroth-order profiles derived above.
The coupling to the bulk viscous pressure
is neglected at this stage, while the
shear-stress relaxation terms are retained.

The resulting equation is
\begin{equation}
\frac{d\pi^{(1)}}{d\tau}
+
\left[
\frac{T^{(0)}(\tau)}{5\bar{\eta}}
+\frac{38}{21\tau}
\right]\pi^{(1)}
=
S^{(0)}(\tau),
\label{eq:pi_first_approx}
\end{equation}
where
\begin{equation}
S^{(0)}(\tau)
=
\frac{4h^{(0)}(\tau)}{15\tau}.
\label{eq:S0}
\end{equation}

Using Eq.~\eqref{eq:enthalpy_ideal},
the source can be expressed as
\begin{equation}
S^{(0)}(\tau)
=
\frac{4}{15}
\left[
\Gamma A\tau_0^\Gamma\tau^{-(\Gamma+1)}
+
B\tau_0\tau^{-2}
\right].
\label{eq:S0_explicit}
\end{equation}

Equation~\eqref{eq:pi_first_approx} is
linear in $\pi^{(1)}$ and admits the
integrating factor
\begin{equation}
\mathcal{I}^{(0)}(\tau)
=
\exp\left[
\int_{\tau_0}^{\tau}
\left(
\frac{T^{(0)}(s)}{5\bar{\eta}}
+\frac{38}{21s}
\right)ds
\right].
\label{eq:I0}
\end{equation}

Substituting the temperature profile
\eqref{eq:T0_compact}, we obtain
\begin{equation}
\mathcal{I}^{(0)}(\tau)
=
\left(\frac{\tau}{\tau_0}\right)^{38/21}
\exp\left[
C_\pi
\left(
\tau^{2-\Gamma}
-\tau_0^{2-\Gamma}
\right)
\right],
\label{eq:I0_explicit}
\end{equation}
where
\begin{equation}
C_\pi
=
\frac{T_0\tau_0^{\Gamma-1}}
{5\bar{\eta}(2-\Gamma)},
\qquad 1<\Gamma<2.
\label{eq:Cpi}
\end{equation}

With $\pi^{(1)}(\tau_0)=\pi_0$ and
$\mathcal{I}^{(0)}(\tau_0)=1$, integration
gives
\begin{equation}
\pi^{(1)}(\tau)
=
\frac{1}{\mathcal{I}^{(0)}(\tau)}
\left[
\pi_0+
\int_{\tau_0}^{\tau}
\mathcal{I}^{(0)}(s)S^{(0)}(s)\,ds
\right].
\label{eq:pi1_general_article}
\end{equation}

To evaluate the integral analytically,
we define
\begin{equation}
p_1=\frac{38}{21}-(\Gamma+1),
\qquad
p_2=\frac{38}{21}-2,
\label{eq:bjorken_p}
\end{equation}
and introduce
\begin{equation}
I_j(\tau)
=
\int_{\tau_0}^{\tau}
s^{p_j}
e^{C_\pi(s^{2-\Gamma}-\tau_0^{2-\Gamma})}
\,ds,
\qquad j=1,2.
\label{eq:Ij_definition}
\end{equation}

Expanding the exponential in powers of
$C_\pi s^{2-\Gamma}$,
\begin{equation}
e^{C_\pi s^{2-\Gamma}}
=
\sum_{k=0}^{\infty}
\frac{C_\pi^k}{k!}
s^{k(2-\Gamma)},
\label{eq:bjorken_expansion}
\end{equation}
allows term-by-term integration because the series converges
uniformly on every finite interval $[\tau_0,\tau]$ with $\tau_0>0$.
Introducing
\begin{equation}
q_{j,k}=p_j+k(2-\Gamma),
\label{eq:bjorken_qjk}
\end{equation}
we obtain
\begin{equation}
\begin{aligned}
I_j(\tau)
={}&
e^{-C_\pi\tau_0^{2-\Gamma}}
\sum_{k=0}^{\infty}
\frac{C_\pi^k}{k!}
\\
&\times
\frac{
\tau^{q_{j,k}+1}
-\tau_0^{q_{j,k}+1}
}{
q_{j,k}+1
}.
\end{aligned}
\label{eq:Ij_series}
\end{equation}

When $q_{j,k}=-1$, the corresponding
term is understood in the limiting sense,
\begin{equation}
\lim_{q\to-1}
\frac{\tau^{q+1}-\tau_0^{q+1}}{q+1}
=
\ln\left(\frac{\tau}{\tau_0}\right).
\label{eq:bjorken_log_case}
\end{equation}
For $\Gamma=4/3$, $p_1+1=10/21$ and $p_2+1=17/21$.
Hence $q_{j,k}+1>0$ for every $k\geq 0$ and neither
integral contains a logarithmic term.

To sum Eq.~\eqref{eq:Ij_series}, let $a_j=(p_j+1)/(2-\Gamma)$,
so that $q_{j,k}+1=(2-\Gamma)(a_j+k)$. For
$a_j\notin\{0,-1,-2,\ldots\}$, the identity
$(a_j)_k/(a_j+1)_k=a_j/(a_j+k)$ gives the coefficients
of Kummer's confluent hypergeometric series,
${}_1F_1(a;b;z)=\sum_{k=0}^{\infty}(a)_k z^k/[(b)_k\,k!]$
\cite[Eq.~(13.2.2)]{DLMF}. Here $(a)_0=1$ and
$(a)_k=a(a+1)\cdots(a+k-1)$ for $k\geq 1$. Thus
\begin{equation}
\begin{aligned}
I_j(\tau)
&=
e^{-C_\pi\tau_0^{2-\Gamma}}
\left[\Psi_j(\tau)-\Psi_j(\tau_0)\right],
\\
\Psi_j(s)
&=
\frac{s^{p_j+1}}{p_j+1}\,
{}_1F_1\!\left(a_j;a_j+1;C_\pi s^{2-\Gamma}\right),
\end{aligned}
\label{eq:Ij_kummer}
\end{equation}
where $a_1=5/7$ and $a_2=17/14$ for $\Gamma=4/3$.
For these parameters the Kummer function in $\Psi_j$ can
also be written as $a_j z^{-a_j}\gamma(a_j,z)$ with
$z=-C_\pi s^{2-\Gamma}$. The power and the lower incomplete
gamma function must be continued on the same branch
\cite[Eq.~(13.6.5)]{DLMF}. Equation~\eqref{eq:Ij_kummer}
is real for $s>0$ and can be evaluated directly.

Substituting the source \eqref{eq:S0_explicit} into
Eq.~\eqref{eq:pi1_general_article} and collecting the two
integrals defined in Eq.~\eqref{eq:Ij_definition} gives
\begin{equation}
\begin{aligned}
\pi^{(1)}(\tau)
=
\frac{1}{\mathcal{I}^{(0)}(\tau)}
\Biggl[
\pi_0
+\frac{4}{15}\tau_0^{-38/21}
\Bigl(
&\Gamma A\tau_0^\Gamma I_1(\tau)
\\
&+B\tau_0 I_2(\tau)
\Bigr)
\Biggr].
\end{aligned}
\label{eq:pi1_explicit}
\end{equation}

This expression solves
Eq.~\eqref{eq:pi_first_approx} exactly
for the prescribed zeroth-order
thermodynamic profiles. Its approximation
relative to the fully coupled DNMR-type
system arises from neglecting the
bulk-pressure coupling and the dissipative
feedback on the thermodynamic coefficients.

The accuracy of this approximation is
examined through comparison with the
numerical solution of the coupled Bjorken
equations.

% ============================================================
% III.E. ANALYTICAL SOLUTION FOR BARYON DIFFUSION
% ============================================================

\subsection{Analytical solution for baryon diffusion}
\label{subsec:bjorken_diffusion_solution}

We consider the longitudinal component of the
baryon diffusion current, $n^{\eta_s}(\tau)$.
Evaluating the relaxation coefficient in
Eq.~\eqref{eq:Bjorken_final_n} on the
zeroth-order temperature profile gives
\begin{equation}
\frac{dn^{\eta_s(1)}}{d\tau}
+
\left[
\frac{T^{(0)}(\tau)}{C_B}
+\frac{12}{5\tau}
\right]n^{\eta_s(1)}
=0.
\label{eq:diffusion_bjorken_first}
\end{equation}

This homogeneous linear equation can be
integrated directly. Imposing
$n^{\eta_s(1)}(\tau_0)=n^{\eta_s}_0$,
we obtain
\begin{equation}
\begin{aligned}
n^{\eta_s(1)}(\tau)
={}&
n^{\eta_s}_0
\left(\frac{\tau_0}{\tau}\right)^{12/5}
\\
&\times
\exp\left[
-\frac{1}{C_B}
\int_{\tau_0}^{\tau}T^{(0)}(s)\,ds
\right].
\end{aligned}
\label{eq:diffusion_bjorken_integral}
\end{equation}

Substituting Eq.~\eqref{eq:T0_compact}
and performing the integration yields
\begin{equation}
\begin{aligned}
n^{\eta_s(1)}(\tau)
={}&
n^{\eta_s}_0
\left(\frac{\tau_0}{\tau}\right)^{12/5}
\\
&\times
\exp\Bigg[
-\frac{T_0\tau_0^{\Gamma-1}}
{C_B(2-\Gamma)}
\\
&\qquad\times
\left(
\tau^{2-\Gamma}
-\tau_0^{2-\Gamma}
\right)
\Bigg].
\end{aligned}
\label{eq:diffusion_bjorken_analytical}
\end{equation}

The result is exact for the diffusion
relaxation equation with the prescribed
zeroth-order temperature. In the coupled system, the evolving
temperature sets the diffusion relaxation rate. Within the
adopted truncation, the longitudinal current does not feed back
into the energy density, number density, or viscous stresses.

Since the diffusion-driving gradient
vanishes, Eq.~\eqref{eq:diffusion_bjorken_analytical}
describes the relaxation of an initially
prescribed longitudinal current.

% ============================================================
% III.F. SEMI-ANALYTICAL BULK PRESSURE
% ============================================================

\subsection{Semi-analytical approximation for bulk pressure}
\label{subsec:bjorken_bulk_solution}

We next construct the bulk-pressure
approximation, retaining its coupling
to the previously obtained shear-stress
solution $\pi^{(1)}(\tau)$.

The transport coefficients are evaluated
on the zeroth-order thermodynamic profiles.
In particular, we define
\begin{equation}
\Phi^{(0)}(\tau)
=
\frac{1}{3}
-\frac{\Gamma P_0^{(0)}(\tau)}
{h^{(0)}(\tau)}.
\label{eq:Phi}
\end{equation}

Substitution into
Eq.~\eqref{eq:Bjorken_final_Pi}
gives
\begin{equation}
\begin{aligned}
\frac{d\Pi^{(1)}}{d\tau}
+
\left[
\frac{15[\Phi^{(0)}]^2h^{(0)}}{\zeta_0}
+\frac{2}{3\tau}
\right]\Pi^{(1)}
={}&
-\frac{15[\Phi^{(0)}]^2h^{(0)}}{\tau}
\\
&+
\frac{8\Phi^{(0)}\pi^{(1)}}{5\tau}.
\end{aligned}
\label{eq:bulk_first_equation}
\end{equation}

This equation is linear in $\Pi^{(1)}$
and can be written as
\begin{equation}
\frac{d\Pi^{(1)}}{d\tau}
+\mathcal{K}(\tau)\Pi^{(1)}
=\mathcal{Q}(\tau),
\label{eq:bulk_linear}
\end{equation}
where
\begin{equation}
\mathcal{K}(\tau)
=
\frac{15[\Phi^{(0)}(\tau)]^2
h^{(0)}(\tau)}{\zeta_0}
+\frac{2}{3\tau},
\label{eq:Kbulk}
\end{equation}
and
\begin{equation}
\begin{aligned}
\mathcal{Q}(\tau)
={}&
-\frac{15[\Phi^{(0)}(\tau)]^2
h^{(0)}(\tau)}{\tau}
\\
&+
\frac{8\Phi^{(0)}(\tau)
\pi^{(1)}(\tau)}{5\tau}.
\end{aligned}
\label{eq:Qbulk}
\end{equation}

The corresponding integrating factor is
\begin{equation}
\mathcal{M}(\tau)
=
\exp\left[
\int_{\tau_0}^{\tau}
\mathcal{K}(s)\,ds
\right].
\label{eq:Mbulk}
\end{equation}

Using Eq.~\eqref{eq:Kbulk}, this can
also be expressed as
\begin{equation}
\begin{aligned}
\mathcal{M}(\tau)
={}&
\left(\frac{\tau}{\tau_0}\right)^{2/3}
\\
&\times
\exp\left[
\frac{15}{\zeta_0}
\int_{\tau_0}^{\tau}
[\Phi^{(0)}(s)]^2
h^{(0)}(s)\,ds
\right].
\end{aligned}
\label{eq:Mbulk_explicit}
\end{equation}

For $\Gamma=4/3$ and constant $\zeta_0$, the remaining
integral is elementary on the ideal Bjorken background.
In this case $\Phi^{(0)}=B\tau_0/(3\tau h^{(0)})$, and
Eq.~\eqref{eq:enthalpy_ideal} gives
$\dot h^{(0)}/h^{(0)}+4/(3\tau)=\Phi^{(0)}/\tau$.
These identities reduce the integral in
Eq.~\eqref{eq:Mbulk_explicit} to a logarithm and give
\begin{equation}
\mathcal{M}(\tau)
=
\left(\frac{\tau}{\tau_0}\right)^{2/3}
\left[
\frac{h^{(0)}(\tau)}{h^{(0)}(\tau_0)}
\left(\frac{\tau}{\tau_0}\right)^{4/3}
\right]^{5B\tau_0/\zeta_0}.
\label{eq:Mbulk_closed}
\end{equation}

For the initial condition
$\Pi^{(1)}(\tau_0)=\Pi_0$,
the solution is
\begin{equation}
\Pi^{(1)}(\tau)
=
\frac{1}{\mathcal{M}(\tau)}
\left[
\Pi_0+
\int_{\tau_0}^{\tau}
\mathcal{M}(s)\mathcal{Q}(s)\,ds
\right].
\label{eq:Pi1_general}
\end{equation}
Since $\mathcal K>0$, $\mathcal M$ increases with $\tau$.
For numerical evaluation, the initial term is
$\Pi_0/\mathcal M(\tau)$ and the source at time $s$ is weighted
by $\mathcal M(s)/\mathcal M(\tau)$. This ratio lies in $(0,1]$
for $\tau_0\leq s\leq\tau$. It can be evaluated as
$\exp[\ln\mathcal M(s)-\ln\mathcal M(\tau)]$, taking the
logarithm analytically in Eq.~\eqref{eq:Mbulk_closed}.

The integrating factor and source
are determined by the zeroth-order
thermodynamic profiles and the analytical
shear-stress solution. The remaining
source integral is evaluated numerically,
yielding a semi-analytical approximation
for the bulk viscous pressure.

Unlike the fully coupled system,
this construction retains the influence
of shear stress on bulk pressure without
including the reciprocal bulk-pressure
contribution to the analytical shear
solution.

% ============================================================
% III.G. SEMI-ANALYTICAL ENERGY DENSITY
% ============================================================

\subsection{Semi-analytical solution for energy density}
\label{subsec:bjorken_energy_solution}

We now incorporate the dissipative
contributions into the energy-density
evolution. Combining
Eqs.~\eqref{eq:Bjorken_final_E},
\eqref{eq:gamma_eos}, and
\eqref{eq:N_exact}, we obtain
\begin{equation}
\frac{d\mathcal{E}}{d\tau}
+\frac{\Gamma}{\tau}\mathcal{E}
=
\frac{(\Gamma-1)m\mathcal{N}_0\tau_0}
{\tau^2}
+
\frac{\pi-\Pi}{\tau}.
\label{eq:energy_linear}
\end{equation}

We introduce the dissipative
energy-density correction
$\delta\mathcal{E}^{(1)}(\tau)$
through
\begin{equation}
\mathcal{E}^{(1)}(\tau)
=
\mathcal{E}^{(0)}(\tau)
+\delta\mathcal{E}^{(1)}(\tau),
\label{eq:energy_decomposition}
\end{equation}
where $\mathcal{E}^{(1)}$ denotes
the approximate total energy density.

Subtracting the ideal-order equation
\eqref{eq:energy_ideal_linear}
and substituting the previously
determined dissipative functions gives
\begin{equation}
\frac{d\,\delta\mathcal{E}^{(1)}}{d\tau}
+
\frac{\Gamma}{\tau}
\delta\mathcal{E}^{(1)}
=
\frac{\pi^{(1)}(\tau)
-\Pi^{(1)}(\tau)}{\tau}.
\label{eq:energy_first_approx}
\end{equation}

This linear equation admits the
integrating factor $\tau^\Gamma$.
Multiplication by this factor yields
\begin{equation}
\frac{d}{d\tau}
\left[
\tau^\Gamma
\delta\mathcal{E}^{(1)}(\tau)
\right]
=
\tau^{\Gamma-1}
\left[
\pi^{(1)}(\tau)-\Pi^{(1)}(\tau)
\right].
\end{equation}

Since the ideal and approximate energy
densities share the same initial value,
$\delta\mathcal{E}^{(1)}(\tau_0)=0$.
Integration therefore gives
\begin{equation}
\delta\mathcal{E}^{(1)}(\tau)
=
\frac{1}{\tau^\Gamma}
\int_{\tau_0}^{\tau}
s^{\Gamma-1}
\left[
\pi^{(1)}(s)-\Pi^{(1)}(s)
\right]ds.
\label{eq:energy_correction_integral}
\end{equation}

The resulting approximation for
the total energy density is
\begin{equation}
\begin{aligned}
\mathcal{E}^{(1)}(\tau)
={}&
\mathcal{E}^{(0)}(\tau)
\\
&+
\frac{1}{\tau^\Gamma}
\int_{\tau_0}^{\tau}
s^{\Gamma-1}
\left[
\pi^{(1)}(s)-\Pi^{(1)}(s)
\right]ds.
\end{aligned}
\label{eq:E1_general}
\end{equation}

The dissipative correction is thus
determined by a single quadrature
involving the analytical shear-stress
solution and the semi-analytical bulk
pressure. Its evaluation completes the first pass of the
sequential approximation for Bjorken flow.

The resulting profiles are compared
with direct numerical integrations
of the coupled reduced system to
quantify the effects of the neglected
feedback contributions.

The corrected energy density and the exact number density
define the updated temperature,
\begin{equation}
T^{(1)}(\tau)
=
(\Gamma-1)
\left[
\frac{\mathcal E^{(1)}(\tau)}{\mathcal N(\tau)}-m
\right],
\label{eq:T1_bjorken}
\end{equation}
so that $T^{(1)}-T^{(0)}=(\Gamma-1)\delta\mathcal E^{(1)}/\mathcal N$.
This difference measures the viscous correction to ideal Bjorken
cooling. Replacing $T^{(0)}$ by $T^{(1)}$ in
Eq.~\eqref{eq:diffusion_bjorken_integral} gives the second
diffusion iterate
\begin{equation}
\begin{aligned}
n^{\eta_s(2)}(\tau)
={}&
n^{\eta_s}_0
\left(\frac{\tau_0}{\tau}\right)^{12/5}
\\
&\times
\exp\left[
-\frac{1}{C_B}
\int_{\tau_0}^{\tau}T^{(1)}(s)\,ds
\right],
\end{aligned}
\label{eq:diffusion_bjorken_iterated}
\end{equation}
where the superscript $(2)$ labels the iteration.
Section~\ref{subsec:results_bjorken} compares this expression
with the diffusion mode on the coupled temperature profile at
late times.

For the second shear-stress iterate, we evaluate the relaxation
rate and enthalpy on the updated background,
$h^{(1)}=\Gamma\mathcal E^{(1)}-(\Gamma-1)m\mathcal N$,
and restore the bulk-pressure source using $\Pi^{(1)}$.
With these prescribed profiles, Eq.~\eqref{eq:Bjorken_final_pi}
is linear and its solution is
\begin{equation}
\begin{aligned}
\pi^{(2)}(\tau)
&=
\frac{1}{\mathcal I^{(1)}(\tau)}
\left[
\pi_0+
\int_{\tau_0}^{\tau}
\mathcal I^{(1)}(s)S^{(1)}(s)\,ds
\right],
\\
\mathcal I^{(1)}(\tau)
&=
\left(\frac{\tau}{\tau_0}\right)^{38/21}
\exp\left[
\frac{1}{5\bar\eta}
\int_{\tau_0}^{\tau}T^{(1)}(s)\,ds
\right],
\\
S^{(1)}(\tau)
&=
\frac{4h^{(1)}(\tau)}{15\tau}
+\frac{4\Pi^{(1)}(\tau)}{5\tau}.
\end{aligned}
\label{eq:pi2_iterated}
\end{equation}
This second iterate requires only quadratures of the first-pass
profiles. For each parameter set tested in
Sec.~\ref{subsec:results_bjorken}, this single update reduces
the maximum pointwise relative deviation of the shear stress
from the coupled solution.

% ============================================================
% IV. GUBSER FLOW
% ============================================================

\section{Gubser Flow}
\label{sec:gubser}

We consider the conformal Gubser configuration,
which extends Bjorken flow by including
azimuthally symmetric transverse expansion
\cite{Gubser2010,GubserYarom2011}.
In contrast to the massive Bjorken system,
we adopt the limit $m=0$ and $\Gamma=4/3$,
for which $\mathcal E=3P_0$ and the bulk
viscous sector vanishes. The resulting
equations describe the evolution of shear
stress and a conserved-current relaxation
mode in the Weyl-rescaled geometry.

% ============================================================
% IV.A. GEOMETRY AND COORDINATE TRANSFORMATION
% ============================================================

\subsection{Gubser symmetry and coordinate transformation}
\label{subsec:gubser_geometry}

In polar Milne coordinates $x^\mu=(\tau,r,\phi,\eta)$,
$\eta$ denotes the spacetime rapidity written as $\eta_s$ in
Sec.~\ref{sec:bjorken}. We denote the rescaled shear viscosity by
$\hat\eta$ and the dimensionless viscosity parameter of Sec.~\ref{subsec:transport_coefficients} by $\bar\eta$.
The Minkowski line element is
\begin{equation}
ds^2
=
d\tau^2-dr^2-r^2d\phi^2-\tau^2d\eta^2.
\label{eq:gubser_milne_metric}
\end{equation}

The radial flow velocity is characterized
by the transverse rapidity $\kappa(\tau,r)$,
defined through
\begin{equation}
\tanh\kappa(\tau,r)
=
\frac{2q^2\tau r}
{1+q^2\tau^2+q^2r^2},
\label{eq:gubser_radial_velocity}
\end{equation}
where $q$ is an inverse transverse length
scale. The corresponding four-velocity is
\begin{equation}
u^\mu
=
(\cosh\kappa,\sinh\kappa,0,0).
\label{eq:gubser_velocity_milne}
\end{equation}

Following the conformal mapping employed in
viscous Gubser-flow studies
\cite{GubserYarom2011,Marrochio2015}, we
perform the Weyl rescaling
\begin{equation}
d\hat{s}^{\,2}=\frac{ds^2}{\tau^2},
\label{eq:gubser_weyl}
\end{equation}
together with the coordinate transformation
$(\tau,r)\mapsto(\rho,\theta)$,
\begin{align}
\rho
&=
-\sinh^{-1}
\left(
\frac{1-q^2\tau^2+q^2r^2}{2q\tau}
\right),
\label{eq:gubser_rho}
\\
\tan\theta
&=
\frac{2qr}
{1+q^2\tau^2-q^2r^2}.
\label{eq:gubser_theta}
\end{align}
The angular branch is chosen such that
$0\leq\theta\leq\pi$.

In the new coordinates
$\hat{x}^\mu=(\rho,\theta,\phi,\eta)$,
the rescaled line element becomes
\begin{equation}
d\hat{s}^{\,2}
=
d\rho^2
-\cosh^2\rho
\left(
d\theta^2+\sin^2\theta\,d\phi^2
\right)
-d\eta^2,
\label{eq:gubser_desitter_metric}
\end{equation}
with
\begin{equation}
\hat g_{\mu\nu}
=
\operatorname{diag}
\left(
1,
-\cosh^2\rho,
-\cosh^2\rho\sin^2\theta,
-1
\right).
\label{eq:gubser_metric_tensor}
\end{equation}

This geometry corresponds to
$dS_3\times\mathbb R$, with $\rho$
playing the role of de Sitter time.
The fluid becomes static in these
coordinates,
\begin{equation}
\hat u^\mu=(1,0,0,0),
\label{eq:gubser_static_velocity}
\end{equation}
so that the comoving derivative acting on scalars and the
expansion rate are
\begin{equation}
\hat D=\frac{d}{d\rho},
\qquad
\hat\theta=2\tanh\rho.
\label{eq:gubser_expansion}
\end{equation}
Here $\hat\theta$ is the expansion scalar, while $\theta$ is
the polar angle on the two-sphere.

The inverse coordinate transformation is
\begin{align}
q\tau
&=
\frac{1}
{\cosh\rho\cos\theta-\sinh\rho},
\label{eq:gubser_inverse_tau}
\\
qr
&=
\frac{\cosh\rho\sin\theta}
{\cosh\rho\cos\theta-\sinh\rho}.
\label{eq:gubser_inverse_r}
\end{align}

These relations will be used to reconstruct
the physical profiles in Milne coordinates
from solutions expressed in $\rho$.

% ============================================================
% IV.B. HYDRODYNAMIC VARIABLES AND REDUCED EQUATIONS
% ============================================================

\subsection{Hydrodynamic variables and reduced equations}
\label{subsec:gubser_equations}

Under the Weyl transformation, scalar
thermodynamic variables are rescaled
according to
\begin{align}
\hat{\mathcal E}
&=\tau^4\mathcal E,
\label{eq:gubser_energy_rescale}
\\
\hat P&=\tau^4P_0,
\\
\hat{\mathcal N}
&=\tau^3\mathcal N,
\label{eq:gubser_baryon_rescale}
\\
\hat T&=\tau T.
\label{eq:gubser_temperature_rescale}
\end{align}

The corresponding contravariant
shear-stress tensor and diffusion
current transform as
\begin{equation}
\hat\pi^{\alpha\beta}
=
\tau^6
\frac{\partial\hat x^\alpha}{\partial x^\mu}
\frac{\partial\hat x^\beta}{\partial x^\nu}
\pi^{\mu\nu},
\label{eq:gubser_shear_rescale}
\end{equation}
and
\begin{equation}
\hat n^\alpha
=
\tau^4
\frac{\partial\hat x^\alpha}{\partial x^\mu}
n^\mu.
\label{eq:gubser_diffusion_rescale}
\end{equation}

The $SO(3)_q$ symmetry of the flow, together with
orthogonality to $\hat u^\mu$ and tracelessness, leaves
one independent shear-stress component
\cite{Marrochio2015,Martinez2017}, chosen here as
$\hat\pi^{\eta\eta}(\rho)$.
The remaining nonvanishing components
are
\begin{equation}
\hat\pi^{\theta\theta}
=
-\frac{\hat\pi^{\eta\eta}}
{2\cosh^2\rho},
\qquad
\hat\pi^{\phi\phi}
=
-\frac{\hat\pi^{\eta\eta}}
{2\cosh^2\rho\sin^2\theta}.
\label{eq:gubser_shear_components}
\end{equation}

We emphasize that $\hat\pi^{\eta\eta}$
denotes the contravariant component.
With the metric \eqref{eq:gubser_metric_tensor},
the corresponding mixed component obeys
$\hat\pi^\eta{}_\eta=-\hat\pi^{\eta\eta}$.

The massless Gamma-law closure gives
\begin{equation}
\hat P=\frac{\hat{\mathcal E}}{3},
\qquad
\hat\Pi=\hat\zeta=0.
\label{eq:gubser_conformal_EoS}
\end{equation}

We additionally retain the ideal-gas
relation $\hat P=\hat{\mathcal N}\hat T$,
so that
\begin{equation}
\hat T(\rho)
=
\frac{\hat{\mathcal E}(\rho)}
{3\hat{\mathcal N}(\rho)}.
\label{eq:sys_T}
\end{equation}

As discussed in Sec.~\ref{subsec:gamma_eos}, this closure
describes an effective single-component ultrarelativistic
gas. At fixed $\hat{\mathcal N}$, the temperature entering
the relaxation rates varies linearly with $\hat{\mathcal E}$.
Conformal benchmarks at zero chemical potential instead use
$\hat{\mathcal E}\propto\hat T^4$
\cite{Marrochio2015,Pang2015}. Both closures give
$\hat P=\hat{\mathcal E}/3$, but they determine the
temperature entering the dissipative evolution differently.

The relaxation times follow the conformal
scaling of the transport prescription
introduced in
Sec.~\ref{subsec:transport_coefficients},
\begin{equation}
\hat\tau_\pi
=
\frac{5\bar\eta}{\hat T},
\qquad
\hat\tau_n
=
\frac{C_B}{\hat T}.
\label{eq:gubser_relaxation_times}
\end{equation}

Specializing energy-momentum conservation
and the selected DNMR-type shear-stress
equation to this background
\cite{Denicol2012,Du2020} gives
\begin{equation}
\frac{d\hat{\mathcal E}}{d\rho}
+
\frac{8}{3}\tanh\rho\,
\hat{\mathcal E}
=
\tanh\rho\,
\hat\pi^{\eta\eta},
\label{eq:sys_E}
\end{equation}
and
\begin{equation}
\frac{d\hat\pi^{\eta\eta}}{d\rho}
+
\left(
\frac{\hat T}{5\bar\eta}+
\frac{46}{21}\tanh\rho
\right)\hat\pi^{\eta\eta}
=
\frac{16}{45}
\hat{\mathcal E}\tanh\rho.
\label{eq:sys_pi}
\end{equation}

The coefficient
$46/21=2\delta_{\pi\pi}/\tau_\pi-\tau_{\pi\pi}/(3\tau_\pi)=8/3-10/21$
follows from the expansion and shear-gradient
contributions to the DNMR relaxation equation, and the
source coefficient is
$\tfrac43(\hat\eta/\hat\tau_\pi)/\hat{\mathcal E}=\tfrac43\cdot\tfrac15\cdot\tfrac43=16/45$.
The $\tau_{\pi\pi}$ contribution enters with the sign
opposite to that in Eq.~\eqref{eq:Bjorken_shear} because the
rapidity direction does not expand in the de Sitter
frame, $\hat\sigma^{\eta}{}_{\eta}=-\hat\theta/3$, whereas
$\sigma^{\eta_s}{}_{\eta_s}=2\theta/3$ in Bjorken flow.
The sign of the shear-stress source is consistent with
the contravariant definition adopted above.

The number-conservation equation reduces to
\begin{equation}
\frac{d\hat{\mathcal N}}{d\rho}
+
2\tanh\rho\,\hat{\mathcal N}
=0.
\label{eq:sys_N}
\end{equation}

We also consider a longitudinal diffusion
component $\hat n^\eta(\rho)$.
Within the selected transport truncation,
its relaxation equation is
\begin{equation}
\frac{d\hat n^\eta}{d\rho}
+
\left(
\frac{8}{5}\tanh\rho
+\frac{\hat T}{C_B}
\right)\hat n^\eta
=0,
\label{eq:sys_n}
\end{equation}
where $8/5=2\delta_{nn}/\tau_n-\tfrac23\lambda_{nn}/\tau_n$.
We keep $\bar\eta$ and $C_B$ general. For the benchmark
values $\bar\eta=0.2$ and $C_B=4$, the shear and diffusion
relaxation rates become $\hat T$ and $\hat T/4$, respectively.

As in Bjorken flow, a nonzero $\hat n^\eta$ breaks the
reflection symmetry $\eta\mapsto-\eta$ and is treated as an
auxiliary relaxation mode on the conformal background.
Since the current is independent of
$\eta$, its divergence does not contribute
to the number-conservation equation.
Within the adopted truncation, this mode
also remains decoupled from the
energy-momentum evolution.

The reduced system is represented by
the state vector
\begin{equation}
\hat{\mathbf Y}(\rho)
=
\begin{pmatrix}
\hat{\mathcal E}(\rho)\\
\hat{\mathcal N}(\rho)\\
\hat\pi^{\eta\eta}(\rho)\\
\hat n^\eta(\rho)
\end{pmatrix}.
\label{eq:gubser_state_vector}
\end{equation}

The analytical and semi-analytical
constructions developed below are based
on these reduced equations.

% ============================================================
% IV.C. IDEAL-ORDER BACKGROUND
% ============================================================

\subsection{Ideal-order background}
\label{subsec:gubser_ideal}

We determine the zeroth-order thermodynamic
profiles from the conservation equations
derived in Sec.~\ref{subsec:gubser_equations}.
In the conformal limit, these profiles
provide the temperature and enthalpy
entering the dissipative relaxation
equations.

\subsubsection{Conserved number density}

Integrating the number-density conservation equation,
Eq.~\eqref{eq:sys_N}, with the initial condition
$\hat{\mathcal N}(\rho_0)=\hat{\mathcal N}_0$
gives
\begin{equation}
\hat{\mathcal N}(\rho)
=
\hat{\mathcal N}_0
\left(
\frac{\cosh\rho_0}{\cosh\rho}
\right)^2.
\label{eq:Nhat_IC}
\end{equation}

This solution is exact within the reduced
system, since the longitudinal diffusion
current does not contribute to the
number-density conservation equation.

Using the Weyl transformation
\eqref{eq:gubser_baryon_rescale},
the density in Milne coordinates is
\begin{equation}
\mathcal N(\tau,r)
=
\frac{\hat{\mathcal N}_0}{\tau^3}
\left[
\frac{\cosh\rho_0}
{\cosh\rho(\tau,r)}
\right]^2.
\label{eq:N_milne_explicit}
\end{equation}

\subsubsection{Ideal-order energy density}

Neglecting the shear-stress contribution
in Eq.~\eqref{eq:sys_E}, the energy
equation reduces to
\begin{equation}
\frac{d\hat{\mathcal E}^{(0)}}{d\rho}
+
\frac{8}{3}\tanh\rho\,
\hat{\mathcal E}^{(0)}
=0.
\label{eq:E_gubser_linear}
\end{equation}

The coefficient $8/3$ follows from the
conformal equation of state
$\hat P=\hat{\mathcal E}/3$.
Integrating from $\rho_0$ to $\rho$,
with
$\hat{\mathcal E}^{(0)}(\rho_0)
=\hat{\mathcal E}_0$, yields
\begin{equation}
\hat{\mathcal E}^{(0)}(\rho)
=
\hat{\mathcal E}_0
\left(
\frac{\cosh\rho_0}{\cosh\rho}
\right)^{8/3}.
\label{eq:E_gubser_ideal_solution}
\end{equation}

Unlike the massive Bjorken background,
the conformal energy density follows
a single scaling law determined by
the expansion geometry.

\subsubsection{Ideal-order temperature and enthalpy}

The equilibrium pressure and temperature
follow from the thermodynamic relations
introduced in
Sec.~\ref{subsec:gubser_equations}.
In particular,
\begin{equation}
\hat P^{(0)}(\rho)
=
\frac{\hat{\mathcal E}^{(0)}(\rho)}{3}.
\label{eq:gubser_ideal_pressure}
\end{equation}

Combining this relation with
$\hat P^{(0)}=\hat{\mathcal N}\hat T^{(0)}$
and the solutions obtained above gives
\begin{equation}
\hat T^{(0)}(\rho)
=
\hat T_0
\left(
\frac{\cosh\rho_0}{\cosh\rho}
\right)^{2/3},
\label{eq:T_recall}
\end{equation}
where
\begin{equation}
\hat T_0
=
\frac{\hat{\mathcal E}_0}
{3\hat{\mathcal N}_0}.
\label{eq:T0_gubser}
\end{equation}

The corresponding enthalpy density is
\begin{equation}
\hat h^{(0)}(\rho)
=
\frac{4}{3}\hat{\mathcal E}_0
\left(
\frac{\cosh\rho_0}{\cosh\rho}
\right)^{8/3}.
\label{eq:gubser_ideal_enthalpy}
\end{equation}

For the reference choice $\rho_0=0$,
the number density, energy density,
temperature, and enthalpy scale as
$\operatorname{sech}^{2}\rho$,
$\operatorname{sech}^{8/3}\rho$,
$\operatorname{sech}^{2/3}\rho$, and
$\operatorname{sech}^{8/3}\rho$,
respectively.

These profiles specify the zeroth-order
thermodynamic background. In particular,
$\hat T^{(0)}$ determines the relaxation
rates, while $\hat h^{(0)}$ enters the
shear-stress source term.

% ============================================================
% IV.D. RECURSIVE PIECEWISE CONSTRUCTION (common tools)
% ============================================================

\subsection{Recursive piecewise construction}
\label{subsec:gubser_piecewise}

The dissipative sectors are treated with a common
recursive construction, which we set up before turning
to the individual equations.
To account for the evolving thermodynamic
background, we partition the evolution domain into
successive intervals,
\begin{equation}
\rho_0<\rho_1<\cdots<\rho_M,
\label{eq:gubser_partition}
\end{equation}
with the same construction applicable
to integration toward decreasing $\rho$.
At each interval
boundary, the energy density, number
density, shear stress, and diffusion current are updated.
Here and below, hydrodynamic fields carrying the interval index
without an argument denote values at $\rho_j$, whereas the
same symbols with the argument $\rho$ denote local
solutions within the $j$-th interval.

The local temperature is determined by
\begin{equation}
\hat T_j
=
\frac{\hat{\mathcal E}_j}
{3\hat{\mathcal N}_j},
\label{eq:gubser_diffusion_Tj}
\end{equation}
where $\hat{\mathcal E}_j$ includes the
dissipative energy correction accumulated
in the preceding intervals.

Within the $j$-th interval, we approximate
the temperature using the locally
initialized ideal-order scaling,
\begin{equation}
\hat T_j^{(0)}(\rho)
=
\hat T_j
\left(
\frac{\cosh\rho_j}{\cosh\rho}
\right)^{2/3}.
\label{eq:gubser_diffusion_local_temperature}
\end{equation}
The ideal energy profile used in the local shear source is
\begin{equation}
\hat{\mathcal E}_j^{(0)}(\rho)
=
\hat{\mathcal E}_j
\left(
\frac{\cosh\rho_j}{\cosh\rho}
\right)^{8/3}.
\label{eq:gubser_shear_local_energy}
\end{equation}

The temperature integral entering the relaxation exponents is
$\int_{\rho_j}^{\rho}\hat T_j^{(0)}(s)\,ds=\hat T_j\Delta I_j(\rho)$,
where
\begin{equation}
\Delta I_j(\rho)
=
\int_{\rho_j}^{\rho}
\left(
\frac{\cosh\rho_j}{\cosh s}
\right)^a ds,
\qquad
a=2(\Gamma-1)=\frac23.
\label{eq:I_diffusion}
\end{equation}

\subsubsection{Hypergeometric representation}

The remaining integral can be expressed
in terms of the Gauss hypergeometric
function ${}_2F_1(a,b;c;z)$ \cite[Chap.~15]{DLMF}. Introducing $x=\sinh s$,
we obtain
\begin{equation}
\int \operatorname{sech}^{a}s\,ds
=
\int (1+x^2)^{-(a+1)/2}\,dx.
\label{eq:gubser_hyper_integral}
\end{equation}

A real-valued primitive for real
$\rho$ is
\begin{equation}
\mathcal G_a(\rho)
=
\sinh\rho\,
{}_2F_1\left(
\frac12,\frac{a+1}{2};
\frac32;-\sinh^2\rho
\right),
\label{eq:Ga_primitive}
\end{equation}
which satisfies
\begin{equation}
\frac{d\mathcal G_a}{d\rho}
=
\operatorname{sech}^{a}\rho.
\label{eq:Ga_derivative}
\end{equation}
This follows from Euler's integral representation of
${}_2F_1$ \cite[Eq.~(15.6.1)]{DLMF}.
The argument $-\sinh^2\rho$ lies outside the unit disk for
$|\rho|>\sinh^{-1}1\simeq0.88$, where the hypergeometric
series does not converge and the function is defined by
analytic continuation. An equivalent representation with
argument in $[0,1)$ follows from the Pfaff transformation
\cite[Eq.~(15.8.1)]{DLMF},
\begin{equation}
{}_2F_1(a,b;c;z)
=
(1-z)^{-a}\,
{}_2F_1\left(a,c-b;c;\frac{z}{z-1}\right),
\label{eq:pfaff_transformation}
\end{equation}
which, applied to Eq.~\eqref{eq:Ga_primitive} with
$z=-\sinh^2\rho$, gives
\begin{equation}
\mathcal G_a(\rho)
=
\tanh\rho\,
{}_2F_1\left(
\frac12,1-\frac{a}{2};
\frac32;\tanh^2\rho
\right),
\label{eq:Ga_pfaff}
\end{equation}
whose argument lies in $[0,1)$ for finite real $\rho$.
This form permits evaluation inside the disk of convergence,
although the argument approaches unity as $|\rho|$ increases.

For the conformal value $a=2/3$,
the parameters in Eq.~\eqref{eq:Ga_primitive} become
$(1/2,5/6;3/2)$. Consequently,
\begin{equation}
\Delta I_j(\rho)
=
\cosh^{2/3}\rho_j
\left[
\mathcal G_{2/3}(\rho)
-
\mathcal G_{2/3}(\rho_j)
\right].
\label{eq:DeltaI_hyper}
\end{equation}

This expression satisfies
$\Delta I_j(\rho_j)=0$ and
\begin{equation}
\frac{d\Delta I_j}{d\rho}
=
\left(
\frac{\cosh\rho_j}{\cosh\rho}
\right)^{2/3}.
\label{eq:gubser_diffusion_I_derivative}
\end{equation}

The hypergeometric representation
remains real-valued for arbitrary
real $\rho$ and $\rho_j$, including
intervals crossing $\rho=0$.

\subsubsection{Matching of the thermodynamic state}

The number density is propagated
using its exact conservation law,
\begin{equation}
\hat{\mathcal N}_{j+1}
=
\hat{\mathcal N}_j
\left(
\frac{\cosh\rho_j}
{\cosh\rho_{j+1}}
\right)^2,
\label{eq:gubser_diffusion_N_matching}
\end{equation}
while the temperature is updated as
\begin{equation}
\hat T_{j+1}
=
\frac{\hat{\mathcal E}_{j+1}}
{3\hat{\mathcal N}_{j+1}}.
\label{eq:gubser_diffusion_T_matching}
\end{equation}
Here, $\hat{\mathcal E}_{j+1}$ is supplied by the piecewise
shear-stress and energy-density constructions of
Secs.~\ref{subsec:gubser_shear_solution}
and~\ref{subsec:gubser_energy_solution}.

% IV.E. ANALYTICAL AND PIECEWISE SHEAR-STRESS SOLUTIONS
% ============================================================

\subsection{Analytical and piecewise approximations for shear stress}
\label{subsec:gubser_shear_solution}

We construct a piecewise analytical
approximation for the shear-stress component
$\hat\pi^{\eta\eta}$, using the locally initialized
thermodynamic profiles of
Sec.~\ref{subsec:gubser_piecewise}.

We denote the coefficient of $\tanh\rho\,\hat\pi^{\eta\eta}$
in Eq.~\eqref{eq:sys_pi} by
\begin{equation}
k=\frac{46}{21}.
\label{eq:gubser_k}
\end{equation}
Evaluating the relaxation rate and shear source on the local
temperature and energy profiles
\eqref{eq:gubser_diffusion_local_temperature} and
\eqref{eq:gubser_shear_local_energy}, the shear-stress
equation in the $j$-th interval becomes
\begin{equation}
\frac{d\hat\pi_j^{\eta\eta}}{d\rho}
+
\left[
\frac{\hat T_j^{(0)}(\rho)}{5\bar\eta}
+k\tanh\rho
\right]\hat\pi_j^{\eta\eta}
=
S_j^{(0)}(\rho),
\label{eq:gubser_pi_first_order}
\end{equation}
with
\begin{equation}
S_j^{(0)}(\rho)
=
\frac{16}{45}\hat{\mathcal E}_j
\left(
\frac{\cosh\rho_j}{\cosh\rho}
\right)^{8/3}
\tanh\rho.
\label{eq:gubser_S0_shear}
\end{equation}

\subsubsection{Integrating-factor solution}

We use the auxiliary integral
$\Delta I_j(\rho)$ introduced in
Eq.~\eqref{eq:I_diffusion}.
The local relaxation exponent is
\begin{equation}
\Delta\chi_j(\rho)
=
\frac{\hat T_j}{5\bar\eta}\Delta I_j(\rho),
\label{eq:Deltachi_piecewise}
\end{equation}
so that
$d\Delta\chi_j/d\rho=\hat T_j^{(0)}(\rho)/(5\bar\eta)$.

The normalized integrating factor
associated with
Eq.~\eqref{eq:gubser_pi_first_order}
is therefore
\begin{equation}
\mu_j(\rho)
=
\left(
\frac{\cosh\rho}{\cosh\rho_j}
\right)^k
e^{\Delta\chi_j(\rho)}.
\label{eq:local_integrating_factor_piecewise}
\end{equation}

With
$\hat\pi_j^{\eta\eta}(\rho_j)=\hat\pi_j$,
the local solution becomes
\begin{equation}
\hat\pi_j^{\eta\eta}(\rho)
=
\frac{1}{\mu_j(\rho)}
\left[
\hat\pi_j+
\int_{\rho_j}^{\rho}
\mu_j(s)S_j^{(0)}(s)\,ds
\right].
\label{eq:gubser_pi_formal}
\end{equation}

To simplify the source integral, we
introduce
\begin{equation}
A_{\pi,j}
=
\frac{16}{45}
\hat{\mathcal E}_j
\cosh^{8/3}\rho_j,
\label{eq:gubser_A_shear}
\end{equation}
and
\begin{equation}
p=k-\frac83=-\frac{10}{21}.
\label{eq:gubser_p_shear}
\end{equation}

Defining
\begin{equation}
\mathcal J_{p,j}(\rho)
=
\int_{\rho_j}^{\rho}
e^{\Delta\chi_j(s)}
\tanh s\,\cosh^p s\,ds,
\label{eq:gubser_Jp}
\end{equation}
we obtain
\begin{equation}
\begin{aligned}
\hat\pi_j^{\eta\eta}(\rho)
={}&
\left(
\frac{\cosh\rho_j}{\cosh\rho}
\right)^k
e^{-\Delta\chi_j(\rho)}
\\
&\times
\left[
\hat\pi_j+
A_{\pi,j}\cosh^{-k}\rho_j
\mathcal J_{p,j}(\rho)
\right].
\end{aligned}
\label{eq:gubser_pi_semianalytic}
\end{equation}

This representation is exact for the
local linear equation with the prescribed
thermodynamic profiles. The remaining
source integral is treated analytically
through a local expansion.

\subsubsection{Local analytical approximation}

For
$|\Delta\chi_j|\ll1$ within the
$j$-th interval, we expand the exponential
inside the source integral,
\begin{equation}
e^{\Delta\chi_j(s)}
=
1+\Delta\chi_j(s)
+\mathcal O\!\left(\Delta\chi_j(s)^2\right).
\label{eq:gubser_exponential_expansion}
\end{equation}

Retaining terms through first order gives
\begin{equation}
\mathcal J_{p,j}(\rho)
\simeq
\mathcal J_{p,j}^{[0]}(\rho)
+
\frac{\hat T_j}{5\bar\eta}\mathcal J_{p,j}^{[1]}(\rho),
\label{eq:gubser_Jp_expansion}
\end{equation}
where
\begin{align}
\mathcal J_{p,j}^{[0]}(\rho)
&=
\int_{\rho_j}^{\rho}
\tanh s\,\cosh^p s\,ds,
\\
\mathcal J_{p,j}^{[1]}(\rho)
&=
\int_{\rho_j}^{\rho}
\Delta I_j(s)
\tanh s\,\cosh^p s\,ds.
\label{eq:gubser_Jp1_definition}
\end{align}

The leading contribution is
\begin{equation}
\mathcal J_{p,j}^{[0]}(\rho)
=
\frac{
\cosh^p\rho-\cosh^p\rho_j
}{p}.
\label{eq:gubser_Jp0}
\end{equation}

For the first correction, integration
by parts yields
\begin{equation}
\begin{aligned}
\mathcal J_{p,j}^{[1]}(\rho)
=
\frac1p
\Bigg[
&\Delta I_j(\rho)\cosh^p\rho
\\
&-
\cosh^a\rho_j
\int_{\rho_j}^{\rho}
\cosh^{p-a}s\,ds
\Bigg].
\end{aligned}
\label{eq:gubser_Jp1_reduced}
\end{equation}

The remaining integral admits a
hypergeometric representation. We define
\begin{equation}
\mathcal H_\lambda(\rho)
=
\sinh\rho\,
{}_2F_1\left(
\frac12,\frac{1-\lambda}{2};
\frac32;-\sinh^2\rho
\right),
\label{eq:gubser_Hnu}
\end{equation}
which satisfies
\begin{equation}
\frac{d\mathcal H_\lambda}{d\rho}
=
\cosh^\lambda\rho.
\label{eq:gubser_Hnu_derivative}
\end{equation}

This function is related to the primitive
introduced in Sec.~\ref{subsec:gubser_piecewise} by
$\mathcal H_{\lambda}=\mathcal G_{-\lambda}$.

For the conformal parameters,
\begin{equation}
p-a=-\frac87,
\label{eq:gubser_p_minus_a}
\end{equation}
and the required primitive is
\begin{equation}
\mathcal H_{-8/7}(\rho)
=
\sinh\rho\,
{}_2F_1\left(
\frac12,\frac{15}{14};
\frac32;-\sinh^2\rho
\right).
\label{eq:gubser_H_conformal}
\end{equation}

The first-order source correction is
therefore
\begin{equation}
\begin{aligned}
\mathcal J_{p,j}^{[1]}(\rho)
=
\frac1p
\Bigg\{
&\Delta I_j(\rho)\cosh^p\rho
\\
&-
\cosh^a\rho_j
\left[
\mathcal H_{p-a}(\rho)
-
\mathcal H_{p-a}(\rho_j)
\right]
\Bigg\}.
\end{aligned}
\label{eq:gubser_Jp1}
\end{equation}

Both contributions are thus expressed
in terms of elementary functions and
Gauss hypergeometric functions, with
real-valued representations for
arbitrary real $\rho$.

\subsubsection{Piecewise analytical approximation}

For compactness, we introduce
\begin{align}
\mathcal B_{0,j}(\rho)
&=
\hat\pi_j+
A_{\pi,j}\cosh^{-k}\rho_j
\mathcal J_{p,j}^{[0]}(\rho),
\label{eq:B0_piecewise}
\\
\mathcal B_{1,j}(\rho)
&=
A_{\pi,j}\cosh^{-k}\rho_j
\mathcal J_{p,j}^{[1]}(\rho).
\label{eq:B1_piecewise}
\end{align}

Substitution into
Eq.~\eqref{eq:gubser_pi_semianalytic}
gives
\begin{equation}
\begin{aligned}
\hat\pi_{\mathrm{pw},j}^{\eta\eta}(\rho)
\simeq{}&
\left(
\frac{\cosh\rho_j}{\cosh\rho}
\right)^k
e^{-\Delta\chi_j(\rho)}
\\
&\times
\left[
\mathcal B_{0,j}(\rho)
+
\frac{\hat T_j}{5\bar\eta}\mathcal B_{1,j}(\rho)
\right].
\end{aligned}
\label{eq:final_piecewise_solution}
\end{equation}

This approximation retains the exact
homogeneous relaxation factor
$e^{-\Delta\chi_j}$ and truncates only
the exponential inside the source
integral.

For the subsequent analytical treatment
of the energy-density correction, we
also introduce the consistently expanded
form obtained from
\begin{equation}
e^{-\Delta\chi_j(\rho)}
=
1-\Delta\chi_j(\rho)
+\mathcal O(\Delta\chi_j^2).
\end{equation}

Discarding terms of second order in
the local relaxation exponent gives
\begin{equation}
\begin{aligned}
\widetilde\pi_j^{\eta\eta}(\rho)
=
\left(
\frac{\cosh\rho_j}{\cosh\rho}
\right)^k
\Bigl[
&\mathcal B_{0,j}(\rho)
\\
&+
\frac{\hat T_j}{5\bar\eta}
\left(
\mathcal B_{1,j}(\rho)
-
\Delta I_j(\rho)
\mathcal B_{0,j}(\rho)
\right)
\Bigr].
\end{aligned}
\label{eq:gubser_pi_analytical}
\end{equation}

The two expressions represent distinct
approximations of the same local
integrating-factor solution.
Equation~\eqref{eq:final_piecewise_solution}
preserves the homogeneous exponential,
whereas Eq.~\eqref{eq:gubser_pi_analytical}
expands it consistently to first order.
The latter permits an analytical evaluation of the
energy-density correction.

For a smooth, prescribed local background, let
$\ell_j=|\rho_{j+1}-\rho_j|$ denote the interval size,
so that $\Delta\chi_j=\mathcal O(\ell_j)$ throughout
the interval. The source-integral truncation in
Eq.~\eqref{eq:final_piecewise_solution} produces a local
shear-stress error of $\mathcal O(\ell_j^3)$ relative to
Eq.~\eqref{eq:gubser_pi_semianalytic}. Expanding the exterior
relaxation factor in Eq.~\eqref{eq:gubser_pi_analytical}
adds an error of $\mathcal O(\ell_j^2|\hat\pi_j|+\ell_j^3)$,
so the fully expanded form generally has a second-order
local error. These estimates refer to the local linear
equation; the approximation to the coupled system also
involves thermodynamic feedback.

\subsubsection{Recursive matching and validity}

For the construction retaining the exterior exponential,
continuity across successive intervals is imposed through
\begin{equation}
\hat\pi_{j+1}
=
\hat\pi_{\mathrm{pw},j}^{\eta\eta}
(\rho_{j+1}).
\label{eq:piecewise_matching}
\end{equation}
For the fully analytical shear and energy construction,
we instead use $\hat\pi_{j+1}=
\widetilde\pi_j^{\eta\eta}(\rho_{j+1})$, as described in
Sec.~\ref{subsec:gubser_energy_solution}.

Since
$\Delta\chi_j(\rho_j)=0$ and
$\mathcal J_{p,j}^{[0]}(\rho_j)
=\mathcal J_{p,j}^{[1]}(\rho_j)=0$,
both local approximations recover the initial value. In particular,
\begin{equation}
\hat\pi_{\mathrm{pw},j}^{\eta\eta}
(\rho_j)=\hat\pi_j.
\label{eq:piecewise_initial_recovery}
\end{equation}

The thermodynamic variables are then updated using the
corresponding local shear-stress approximation. The number density and
temperature follow the matching relations
established in
Sec.~\ref{subsec:gubser_piecewise},
while the energy density is propagated
using the construction developed in
Sec.~\ref{subsec:gubser_energy_solution}.

The updated values determine the local
source amplitude, relaxation exponent,
and thermodynamic profiles in the
subsequent interval.

The first-order expansion requires
\begin{equation}
\max_{\rho\in[\rho_j,\rho_{j+1}]}
|\Delta\chi_j(\rho)|
\leq\varepsilon,
\qquad
\varepsilon\ll1.
\label{eq:piecewise_validity}
\end{equation}

For intervals traversed toward decreasing
$\rho$, the maximum is understood over
the corresponding unordered endpoints.

Under this condition, Taylor's theorem
provides the bound
\begin{equation}
\left|
e^{\Delta\chi_j}
-1-\Delta\chi_j
\right|
\leq
\frac{\varepsilon^2}{2}
e^\varepsilon.
\label{eq:piecewise_exp_error}
\end{equation}

This controls the local exponential
truncation but not the additional error
introduced by replacing the coupled
thermodynamic evolution with a locally
initialized ideal-order background.
The local ideal-order profiles agree with the updated
thermodynamic state at $\rho_j$, but differ in general from
the coupled profiles initialized with the same state by
$\mathcal O(\ell_j)$ within the interval.
Their use in the dissipative equations therefore introduces
an $\mathcal O(\ell_j^2)$ local error. On a finite, regular
evolution domain with bounded coefficients and temperature
bounded away from zero, the relaxation threshold controls
the maximum interval size. Both recursions are consequently
expected to exhibit first-order global convergence
\cite{Hairer1993}, with errors of $\mathcal O(\varepsilon)$
under refinement. This behavior is assessed by interval
refinement and comparison with direct numerical integration
of the coupled reduced equations in
Sec.~\ref{subsec:results_gubser}.
% ============================================================
% IV.F. ANALYTICAL AND SEMI-ANALYTICAL ENERGY-DENSITY SOLUTIONS
% ============================================================

\subsection{Analytical and semi-analytical solutions for energy density}
\label{subsec:gubser_energy_solution}

We now consider the energy-density evolution
associated with the piecewise shear-stress
approximations derived in
Sec.~\ref{subsec:gubser_shear_solution}.

Within the $j$-th interval, we introduce
the notation
\begin{equation}
c(\rho)=\cosh\rho,
\qquad
c_j=\cosh\rho_j.
\label{eq:gubser_energy_c_notation}
\end{equation}
The shorthand $c(\rho)$ is distinct from the speed of
light $c$ appearing in physical units and conversion factors.

In this notation the local ideal-order energy density
\eqref{eq:gubser_shear_local_energy} reads
$\hat{\mathcal E}_j^{(0)}(\rho)=\hat{\mathcal E}_j[c_j/c(\rho)]^{8/3}$,
where $\hat{\mathcal E}_j$ is the updated energy density
at $\rho_j$ for the construction being propagated.

We decompose the local energy evolution as
\begin{equation}
\hat{\mathcal E}_j(\rho)
=
\hat{\mathcal E}_j^{(0)}(\rho)
+
\delta\hat{\mathcal E}_j(\rho),
\label{eq:gubser_energy_decomposition}
\end{equation}
with
$\delta\hat{\mathcal E}_j(\rho_j)=0$.

Subtracting the local ideal equation
from Eq.~\eqref{eq:sys_E} gives
\begin{equation}
\frac{d\,\delta\hat{\mathcal E}_j}{d\rho}
+
\frac83\tanh\rho\,
\delta\hat{\mathcal E}_j
=
\tanh\rho\,
\hat\pi_j^{\eta\eta}(\rho).
\label{eq:gubser_energy_correction_ode}
\end{equation}

The integrating factor is $c(\rho)^{8/3}$.
Consequently, the dissipative correction
takes the form
\begin{equation}
\begin{aligned}
\delta\hat{\mathcal E}_j(\rho)
=
\frac{1}{c(\rho)^{8/3}}
\int_{\rho_j}^{\rho}
&c(s)^{8/3}\tanh s
\\
&\times
\hat\pi_j^{\eta\eta}(s)\,ds.
\end{aligned}
\label{eq:gubser_energy_exact_integral}
\end{equation}

The total energy density is therefore
\begin{equation}
\hat{\mathcal E}_j(\rho)
=
\frac{
c_j^{8/3}\hat{\mathcal E}_j
+
\displaystyle\int_{\rho_j}^{\rho}
c(s)^{8/3}\tanh s\,
\hat\pi_j^{\eta\eta}(s)\,ds
}{
c(\rho)^{8/3}
}.
\label{eq:gubser_energy_total_integral}
\end{equation}

This representation is exact for a
prescribed shear-stress source.
We consider two approximations,
distinguished by their treatment
of the local shear-stress relaxation
factor.

\subsubsection{Semi-analytical energy-density solution}

We first employ the piecewise shear-stress
solution \eqref{eq:final_piecewise_solution},
which retains the exterior homogeneous
relaxation exponential.

The corresponding energy source is
\begin{equation}
\begin{aligned}
\mathcal W_j^{\mathrm{sa}}(\rho)
=
\int_{\rho_j}^{\rho}
&c(s)^{8/3}\tanh s
\\
&\times
\hat\pi_{\mathrm{pw},j}^{\eta\eta}(s)\,ds.
\end{aligned}
\label{eq:gubser_energy_W_semianalytical}
\end{equation}

Substituting the analytical shear-stress
approximation gives
\begin{equation}
\begin{aligned}
\mathcal W_j^{\mathrm{sa}}(\rho)
={}&
c_j^k
\int_{\rho_j}^{\rho}
c(s)^\nu\tanh s\,
e^{-\Delta\chi_j(s)}
\\
&\times
\left[
\mathcal B_{0,j}(s)
+
\frac{\hat T_j}{5\bar\eta}\mathcal B_{1,j}(s)
\right]ds,
\end{aligned}
\label{eq:gubser_energy_W_semianalytical_explicit}
\end{equation}
where
\begin{equation}
\nu=\frac83-k=\frac{10}{21}.
\label{eq:gubser_energy_nu}
\end{equation}

The functions $\mathcal B_{0,j}$,
$\mathcal B_{1,j}$, and
$\Delta\chi_j$ were defined in
Sec.~\ref{subsec:gubser_shear_solution}.

The semi-analytical energy-density
solution is then
\begin{equation}
\hat{\mathcal E}_j^{\mathrm{sa}}(\rho)
=
\frac{
c_j^{8/3}\hat{\mathcal E}_j
+
\mathcal W_j^{\mathrm{sa}}(\rho)
}{
c(\rho)^{8/3}
}.
\label{eq:gubser_energy_semianalytical_solution}
\end{equation}

The source integral is evaluated
numerically, without further expanding
the exterior shear-stress relaxation
exponential.

\subsubsection{Closed analytical approximation}

A closed analytical representation can
be obtained using the consistently
expanded shear-stress approximation
\eqref{eq:gubser_pi_analytical}.

We introduce the interval-dependent
coefficients
\begin{align}
D_j
&=
\frac{A_{\pi,j}}{p},
\label{eq:gubser_energy_Dj}
\\
C_j
&=
c_j^k\hat\pi_j-D_jc_j^p,
\label{eq:gubser_energy_Cj}
\end{align}
where $A_{\pi,j}$ and $p$ are given
in Eqs.~\eqref{eq:gubser_A_shear}
and~\eqref{eq:gubser_p_shear}.

We also define the hypergeometric
increment
\begin{equation}
\Delta\mathcal H_{\lambda,j}(\rho)
=
\mathcal H_\lambda(\rho)
-
\mathcal H_\lambda(\rho_j).
\label{eq:gubser_energy_delta_H}
\end{equation}

Using the analytical source integrals
derived previously, the expanded
shear-stress approximation reduces to
\begin{equation}
\begin{aligned}
\widetilde\pi_j^{\eta\eta}(\rho)
=
\frac{1}{c(\rho)^k}
\Bigg\{
&C_j
\left[
1-\frac{\hat T_j}{5\bar\eta}\Delta I_j(\rho)
\right]
\\
&+
D_j
\left[
c(\rho)^p
-
\frac{\hat T_j}{5\bar\eta}c_j^a
\Delta\mathcal H_{p-a,j}(\rho)
\right]
\Bigg\}.
\end{aligned}
\label{eq:gubser_energy_shear_expanded}
\end{equation}

The cancellation of the terms
proportional to
$\Delta I_j(\rho)c(\rho)^p$
leads to this compact form.

The corresponding energy source is
\begin{equation}
\begin{aligned}
\mathcal W_j^{\mathrm{an}}(\rho)
=
\int_{\rho_j}^{\rho}
&c(s)^{8/3}\tanh s
\\
&\times
\widetilde\pi_j^{\eta\eta}(s)\,ds.
\end{aligned}
\label{eq:gubser_energy_W_analytic_definition}
\end{equation}

Substitution of
Eq.~\eqref{eq:gubser_energy_shear_expanded}
gives
\begin{equation}
\begin{aligned}
\mathcal W_j^{\mathrm{an}}(\rho)
={}&
C_j
\int_{\rho_j}^{\rho}
c(s)^\nu\tanh s
\left[
1-\frac{\hat T_j}{5\bar\eta}\Delta I_j(s)
\right]ds
\\
&+
D_j
\int_{\rho_j}^{\rho}
c(s)^\nu\tanh s
\\
&\quad\times
\left[
c(s)^p
-
\frac{\hat T_j}{5\bar\eta}c_j^a
\Delta\mathcal H_{p-a,j}(s)
\right]ds.
\end{aligned}
\label{eq:gubser_energy_W_expanded}
\end{equation}

The remaining integrals can be
evaluated in terms of elementary
functions and the hypergeometric
primitives introduced above.

\subsubsection{Analytical evaluation of the energy source}

We define the auxiliary primitive
\begin{equation}
F_\lambda(\rho)
=
\begin{cases}
\dfrac{c(\rho)^\lambda-1}{\lambda},
&\lambda\neq0,
\\[6pt]
\ln c(\rho),
&\lambda=0,
\end{cases}
\label{eq:gubser_energy_Flambda}
\end{equation}
which satisfies
\begin{equation}
\frac{dF_\lambda}{d\rho}
=
\tanh\rho\,c(\rho)^\lambda.
\label{eq:gubser_energy_F_derivative}
\end{equation}

Its interval increment is
\begin{equation}
\Delta F_{\lambda,j}(\rho)
=
F_\lambda(\rho)-F_\lambda(\rho_j).
\label{eq:gubser_energy_delta_F}
\end{equation}

Since
\begin{equation}
\nu+p=0,
\label{eq:gubser_energy_exponent_identities}
\end{equation}
one of the source contributions
reduces to
\begin{equation}
\Delta F_{\nu+p,j}(\rho)
=
\ln\left(
\frac{c(\rho)}{c_j}
\right).
\label{eq:gubser_energy_F1}
\end{equation}

The remaining contributions involve
the integrals
\begin{align}
\mathcal K_{\nu,j}(\rho)
&=
\int_{\rho_j}^{\rho}
\Delta I_j(s)\,
\tanh s\,c(s)^\nu ds,
\\
\mathcal L_j(\rho)
&=
\int_{\rho_j}^{\rho}
\Delta\mathcal H_{p-a,j}(s)\,
\tanh s\,c(s)^\nu ds.
\end{align}

Integrating by parts, and using
$d\Delta I_j/ds=c_j^ac(s)^{-a}$,
we obtain
\begin{equation}
\begin{aligned}
\mathcal K_{\nu,j}(\rho)
=
\frac{1}{\nu}
\Big[
&\Delta I_j(\rho)c(\rho)^\nu
\\
&-
c_j^a
\Delta\mathcal H_{\nu-a,j}(\rho)
\Big].
\end{aligned}
\label{eq:gubser_energy_K_conformal}
\end{equation}

Similarly, using
$d\mathcal H_\lambda/d\rho
=c(\rho)^\lambda$, we find
\begin{equation}
\begin{aligned}
\mathcal L_j(\rho)
=
\frac{1}{\nu}
\Big[
&c(\rho)^\nu
\Delta\mathcal H_{p-a,j}(\rho)
\\
&-
\Delta\mathcal H_{\nu+p-a,j}(\rho)
\Big].
\end{aligned}
\label{eq:gubser_energy_L1}
\end{equation}

For the conformal parameters,
\begin{equation}
\nu-a=-\frac4{21},
\qquad
p-a=-\frac87,
\qquad
\nu+p-a=-\frac23.
\label{eq:gubser_energy_H_identities}
\end{equation}

Recalling
$\mathcal H_{-a}=\mathcal G_a$,
the latter expression becomes
\begin{equation}
\begin{aligned}
\mathcal L_j(\rho)
=
\frac{1}{\nu}
\Big[
&c(\rho)^\nu
\Delta\mathcal H_{-8/7,j}(\rho)
\\
&-
\Delta\mathcal G_{2/3,j}(\rho)
\Big],
\end{aligned}
\label{eq:gubser_energy_L_conformal}
\end{equation}
where
\begin{equation}
\Delta\mathcal G_{2/3,j}(\rho)
=
\mathcal G_{2/3}(\rho)
-
\mathcal G_{2/3}(\rho_j)
=
c_j^{-a}\Delta I_j(\rho).
\end{equation}

Combining these results, the
analytical energy source is
\begin{equation}
\begin{aligned}
\mathcal W_j^{\mathrm{an}}(\rho)
={}&
C_j
\left[
\Delta F_{\nu,j}(\rho)
-
\frac{\hat T_j}{5\bar\eta}\mathcal K_{\nu,j}(\rho)
\right]
\\
&+
D_j
\Bigg[
\ln\left(
\frac{c(\rho)}{c_j}
\right)
-
\frac{\hat T_j}{5\bar\eta}c_j^a
\mathcal L_j(\rho)
\Bigg].
\end{aligned}
\label{eq:gubser_energy_W_closed}
\end{equation}

All terms are now expressed
through elementary functions and
Gauss hypergeometric functions,
without unevaluated integrals.

\subsubsection{Closed piecewise energy-density solution}

The closed analytical energy-density
approximation follows as
\begin{equation}
\hat{\mathcal E}_j^{\mathrm{an}}(\rho)
=
\frac{
c_j^{8/3}\hat{\mathcal E}_j
+
\mathcal W_j^{\mathrm{an}}(\rho)
}{
c(\rho)^{8/3}
}.
\label{eq:gubser_energy_analytical_final}
\end{equation}

The solution combines the local
ideal-order evolution of the updated
energy density with the analytically
evaluated shear-stress source.

At the interval boundary, continuity
is imposed through
\begin{equation}
\hat{\mathcal E}_{j+1}^{\mathrm{an}}
=
\hat{\mathcal E}_j^{\mathrm{an}}
(\rho_{j+1}),
\label{eq:gubser_energy_matching}
\end{equation}
with the corresponding condition
for the semi-analytical construction,
\begin{equation}
\hat{\mathcal E}_{j+1}^{\mathrm{sa}}
=
\hat{\mathcal E}_j^{\mathrm{sa}}
(\rho_{j+1}).
\label{eq:gubser_energy_matching_sa}
\end{equation}

Each approximation is propagated
using its own updated thermodynamic
state. The associated temperature
and source coefficients are recalculated
at every interval boundary.
For a consistent closed analytical
propagation, the expanded shear-stress
approximation
$\widetilde\pi_j^{\eta\eta}$
is also used in the corresponding
shear-stress matching condition.
The semi-analytical construction
instead employs
$\hat\pi_{\mathrm{pw},j}^{\eta\eta}$.

The closed analytical solution requires
no numerical quadrature within each
interval, whereas the semi-analytical
solution retains the exterior
relaxation exponential and evaluates
the energy source numerically.
Both constructions approximate the
coupled dissipative evolution through
locally prescribed thermodynamic
profiles and recursive updating.
Their accuracy is therefore
assessed by interval refinement
and comparison with direct numerical
integration of the coupled system.

% ============================================================
% IV.G. ANALYTICAL SOLUTION FOR BARYON DIFFUSION
% ============================================================

\subsection{Analytical solution for baryon diffusion}
\label{subsec:gubser_diffusion_solution}

We finally consider the longitudinal diffusion
relaxation equation \eqref{eq:sys_n},
treating $\hat n^\eta$ as the auxiliary
transport mode introduced previously.
With the local temperature profile
\eqref{eq:gubser_diffusion_local_temperature}, the diffusion
equation in the $j$-th interval becomes
\begin{equation}
\frac{d\hat n_{\mathrm{pw},j}^{\eta}}{d\rho}
+
\left[
\frac{8}{5}\tanh\rho
+
\frac{\hat T_j^{(0)}(\rho)}{C_B}
\right]
\hat n_{\mathrm{pw},j}^{\eta}
=0,
\label{eq:gubser_diffusion_first}
\end{equation}
where the subscript $\mathrm{pw}$
denotes the piecewise approximation.

For the initial condition
$\hat n_{\mathrm{pw},j}^{\eta}(\rho_j)
=\hat n_j^\eta$, direct integration yields
\begin{equation}
\begin{aligned}
\hat n_{\mathrm{pw},j}^{\eta}(\rho)
={}&
\hat n_j^\eta
\left(
\frac{\cosh\rho_j}{\cosh\rho}
\right)^{8/5}
\\
&\times
\exp\left[
-\frac{\hat T_j}{C_B}
\Delta I_j(\rho)
\right],
\end{aligned}
\label{eq:n_diff_general}
\end{equation}
with $\Delta I_j(\rho)$ given by
Eq.~\eqref{eq:I_diffusion}.

Substituting Eq.~\eqref{eq:DeltaI_hyper}
into Eq.~\eqref{eq:n_diff_general},
we obtain
\begin{equation}
\begin{aligned}
\hat n_{\mathrm{pw},j}^{\eta}(\rho)
={}&
\hat n_j^\eta
\left(
\frac{\cosh\rho_j}{\cosh\rho}
\right)^{8/5}
\\
&\times
\exp\Bigg\{
-\frac{\hat T_j}{C_B}
\cosh^{2/3}\rho_j
\\
&\qquad\times
\left[
\mathcal G_{2/3}(\rho)
-
\mathcal G_{2/3}(\rho_j)
\right]
\Bigg\}.
\end{aligned}
\label{eq:n_solution_hyper}
\end{equation}

This is an exact analytical solution
of Eq.~\eqref{eq:gubser_diffusion_first}
for the prescribed local temperature
profile. Once the boundary temperature $\hat T_j$ is
specified, the diffusion propagator requires no additional
numerical quadrature within the interval.

Continuity of the diffusion current
at $\rho_{j+1}$ requires
\begin{equation}
\hat n_{j+1}^\eta
=
\hat n_{\mathrm{pw},j}^{\eta}
(\rho_{j+1}).
\label{eq:gubser_diffusion_matching}
\end{equation}

Equivalently,
\begin{equation}
\begin{aligned}
\hat n_{j+1}^\eta
={}&
\hat n_j^\eta
\left(
\frac{\cosh\rho_j}
{\cosh\rho_{j+1}}
\right)^{8/5}
\\
&\times
\exp\left[
-\frac{\hat T_j}{C_B}
\Delta I_j(\rho_{j+1})
\right].
\end{aligned}
\label{eq:gubser_diffusion_recursive}
\end{equation}
The number density and the temperature are updated
according to Eqs.~\eqref{eq:gubser_diffusion_N_matching}
and~\eqref{eq:gubser_diffusion_T_matching}, using the energy
density from the corresponding analytical or semi-analytical
construction.

For completeness, we introduce the accumulated
temperature integral over the preceding intervals,
\begin{equation}
\mathcal R_j
=
\sum_{\ell=0}^{j-1}
\hat T_\ell
\Delta I_\ell(\rho_{\ell+1}),
\qquad
\mathcal R_0=0.
\label{eq:gubser_diffusion_accumulated_phase}
\end{equation}

The accumulated thermal relaxation exponent at
$\rho_j$ is $\mathcal R_j/C_B$. Repeated application of
the matching conditions yields the global piecewise
representation
\begin{equation}
\begin{aligned}
\hat n_{\mathrm{pw}}^\eta(\rho)
={}&
\hat n_0^\eta
\left(
\frac{\cosh\rho_0}
{\cosh\rho}
\right)^{8/5}
\\
&\times
\exp\left[
-\frac{1}{C_B}
\left(
\mathcal R_j+
\hat T_j\Delta I_j(\rho)
\right)
\right],
\end{aligned}
\label{eq:gubser_diffusion_global_piecewise}
\end{equation}
for $\rho$ between $\rho_j$ and $\rho_{j+1}$, including
intervals traversed toward decreasing $\rho$.

In particular, for $\rho_0=0$,
the solution in the initial interval
reduces to
\begin{equation}
\begin{aligned}
\hat n_{\mathrm{pw},0}^\eta(\rho)
={}&
\hat n_0^\eta
\operatorname{sech}^{8/5}\rho
\\
&\times
\exp\left[
-\frac{\hat T_0}{C_B}
\mathcal G_{2/3}(\rho)
\right].
\end{aligned}
\label{eq:n_solution_hyper_rho0}
\end{equation}

The recursive construction accounts
for changes in the thermodynamic state
between successive intervals.
Its approximation consists of replacing
the coupled temperature evolution
within each interval by the locally
initialized ideal-order profile.

The diffusion current remains decoupled
from the energy-momentum evolution
within the adopted reduced system.
The resulting piecewise analytical
solution will be compared with direct
numerical integration using the
temperature from the coupled
hydrodynamic equations.

% ============================================================
% V. NUMERICAL METHODOLOGY
% ============================================================

\section{Numerical Methodology}
\label{sec:numerical_methodology}

We assess the analytical and semi-analytical
solutions through direct numerical integration
of the reduced hydrodynamic equations for
Bjorken and Gubser flow.
The coupled numerical systems serve as references
for the analytical and semi-analytical constructions.
For Bjorken flow we also integrate the equations on the
ideal-order thermodynamic background to verify the
first-pass expressions. For Gubser flow we assess the
recursive construction through interval refinement.
These comparisons quantify the effects of the prescribed
background approximations and the numerical evaluation
of the integral representations.

% ============================================================
% V.A. BJORKEN FLOW
% ============================================================

\subsection{Numerical implementation for Bjorken flow}
\label{subsec:numerical_bjorken}

The Bjorken equations derived in
Sec.~\ref{sec:bjorken} form a system
of ordinary differential equations
in the proper time $\tau$.
We integrate the state vector $\mathbf Y(\tau)$ of
Eq.~\eqref{eq:bjorken_state_vector}, where $n^{\eta_s}$ denotes the
contravariant longitudinal diffusion
component in Milne coordinates.
The thermodynamic quantities $P_0$, $T$, $h$, and $\Phi$
are evaluated from the Gamma-law closure of
Sec.~\ref{subsec:gamma_eos} and, during the coupled
evolution, are updated from the
instantaneous energy and number densities.

\paragraph{Initial conditions and model parameters.}

The numerical evolution is performed over
\begin{equation}
\tau\in[0.5,5.0]\ \mathrm{fm}/c,
\qquad
\tau_0=0.5\ \mathrm{fm}/c.
\label{eq:bjorken_numerical_domain}
\end{equation}

We choose the equation-of-state parameters
\begin{equation}
\Gamma=\frac43,
\qquad
m=0.10\ \mathrm{GeV},
\label{eq:bjorken_numerical_eos_parameters}
\end{equation}
and prescribe
\begin{equation}
T_0=0.70\ \mathrm{GeV},
\qquad
\mathcal N_0=0.70\ \mathrm{fm}^{-3}.
\label{eq:bjorken_numerical_initial_thermo}
\end{equation}
These parameters define a controlled benchmark in a
weakly nonconformal regime.

The initial energy density follows
consistently from the equation of state:
\begin{equation}
\begin{aligned}
\mathcal E_0
&=
\mathcal N_0
\left(
m+\frac{T_0}{\Gamma-1}
\right)
\\
&=
1.54\ \mathrm{GeV/fm^3}.
\end{aligned}
\label{eq:bjorken_numerical_E0}
\end{equation}

The corresponding equilibrium pressure
and enthalpy density are
\begin{equation}
P_{0,\mathrm{init}}
=
0.49\ \mathrm{GeV/fm^3},
\qquad
h_0
=
2.03\ \mathrm{GeV/fm^3}.
\label{eq:bjorken_numerical_initial_pressure}
\end{equation}

The dissipative initial conditions are
\begin{equation}
\pi_0=0.02\ \mathrm{GeV/fm^3},
\qquad
\Pi_0=0,
\qquad
n^{\eta_s}_0=0.
\label{eq:bjorken_numerical_initial_dissipative}
\end{equation}

The transport parameters are fixed to
\begin{equation}
\bar\eta=0.2,
\qquad
C_B=4.0,
\qquad
\tau_{\Pi,0}=0.1\ \mathrm{fm}/c.
\label{eq:bjorken_numerical_transport_parameters}
\end{equation}

Following the transport prescription
of Sec.~\ref{subsec:transport_coefficients},
the constant bulk viscosity is determined
from the initial bulk relaxation time:
\begin{equation}
\zeta_0
=
15\left(\Phi_0\right)^2
h_0\tau_{\Pi,0},
\label{eq:bjorken_numerical_zeta}
\end{equation}
where
\begin{equation}
\Phi_0
=
\frac13-\frac{\Gamma P_{0,\mathrm{init}}}{h_0}
\simeq 0.011494.
\label{eq:bjorken_numerical_phi0}
\end{equation}

For the chosen parameters,
\begin{equation}
\zeta_0
\simeq
4.023\times10^{-4}\
\mathrm{GeV/fm^2}.
\label{eq:bjorken_numerical_zeta_value}
\end{equation}
With this prescription $\tau_\Pi$ grows from $0.10$ to about
$0.57\ \mathrm{fm}/c$ along the coupled benchmark solution.
The shear and diffusion relaxation times scale as $1/T$.

The initial mass-to-temperature ratio is
\begin{equation}
\frac{m}{T_0}
\simeq0.143.
\label{eq:bjorken_numerical_mass_ratio}
\end{equation}

This choice places the benchmark
relatively close to the ultrarelativistic
regime motivating the simplified
kinetic transport coefficients
(see the discussion at the end of
Sec.~\ref{subsec:transport_coefficients}).

The initial dissipative ratios are
\begin{equation}
\frac{\pi_0}{P_{0,\mathrm{init}}}
\simeq0.0408,
\qquad
\frac{\pi_0}{h_0}
\simeq0.00985.
\label{eq:bjorken_numerical_initial_ratios}
\end{equation}

Both the longitudinal and transverse
effective pressures are initially
positive. The selected parameters
therefore define a weakly dissipative
initial state for a controlled
comparison of the different solutions.
The numerical implementation uses
proper time in $\mathrm{fm}/c$,
temperature and mass in GeV, and
energy densities and pressures in
$\mathrm{GeV/fm^3}$.

The conversion constant
\begin{equation}
\hbar c
=
0.1973269804\ \mathrm{GeV\,fm}
\label{eq:bjorken_hbarc}
\end{equation}
is included explicitly in the shear
and diffusion relaxation rates:
\begin{equation}
\tau_\pi
=
\frac{5\bar\eta\,\hbar c}{T},
\qquad
\tau_n
=
\frac{C_B\,\hbar c}{T}.
\label{eq:bjorken_numerical_relaxation_units}
\end{equation}

Here $T$ is evaluated in GeV, so that
both relaxation times are expressed
in $\mathrm{fm}/c$.
The same conversion is applied to every temperature in
the relaxation exponents of Sec.~\ref{sec:bjorken}. In particular, Eq.~\eqref{eq:Cpi} is
evaluated as
\begin{equation}
C_\pi
=
\frac{T_0\tau_0^{\Gamma-1}}
{5\bar\eta\,\hbar c\,(2-\Gamma)}
\simeq4.22\ \mathrm{fm}^{-2/3},
\label{eq:Cpi_units}
\end{equation}
The corresponding factors $1/(\hbar c)$ are included in
the diffusion exponent of
Eq.~\eqref{eq:diffusion_bjorken_analytical} and in the
temperature integrals of Eqs.~\eqref{eq:diffusion_bjorken_iterated}
and \eqref{eq:pi2_iterated}.

\paragraph{Direct numerical integration.}

The coupled Bjorken system
\eqref{eq:Bjorken_final_E}--
\eqref{eq:Bjorken_final_n}
is integrated using the
\texttt{solve\_ivp} routine from
\texttt{SciPy} \cite{Virtanen2020},
with the adaptive eighth-order
Runge--Kutta method \texttt{DOP853} \cite{Hairer1993}.

We employ the tolerances
\begin{equation}
\mathrm{rtol}=2\times10^{-11},
\qquad
\mathrm{atol}=2\times10^{-13},
\label{eq:bjorken_numerical_tolerances}
\end{equation}
and evaluate the solution at
1001 uniformly spaced proper-time
points.

The coupled integration retains
the reciprocal shear--bulk coupling,
namely the term $4\Pi/(5\tau)$ in
Eq.~\eqref{eq:Bjorken_final_pi}, and the
dissipative feedback on the
thermodynamic state.
We denote the resulting numerical
solution by $\mathbf Y_{\mathrm{num}}(\tau)$.

\paragraph{Numerical evolution on the ideal background.}

An independent calculation is performed
using the ideal-order thermodynamic
profiles derived in
Sec.~\ref{subsec:bjorken_ideal}.
The prescribed background is given by
Eqs.~\eqref{eq:E0} and \eqref{eq:N_exact}, which
determine the temperature,
enthalpy, and transport coefficients
entering the approximate relaxation
equations.

Consistently with the analytical
construction of Sec.~\ref{sec:bjorken}, the
bulk-pressure contribution to the
shear-stress equation is neglected
in this auxiliary system.
The bulk-pressure equation, however,
retains its coupling to the evolving
shear-stress approximation.

The dissipative energy correction
satisfies Eq.~\eqref{eq:energy_first_approx} with
$\delta\mathcal E^{(1)}(\tau_0)=0$.
This sequential numerical integration
provides a reference for checking
the analytical and semi-analytical
expressions under the same approximation
scheme, independently of the fully
coupled numerical solution.

\paragraph{Analytical and semi-analytical evaluation.}

The first-pass analytical shear-stress expression
\eqref{eq:pi1_explicit} is evaluated using the closed
Kummer representation \eqref{eq:Ij_kummer} with
\texttt{scipy.special.hyp1f1}. For numerical stability,
we use Kummer's transformation
\cite[Eq.~(13.2.39)]{DLMF},
\begin{equation}
e^{-z}\,{}_1F_1(a;a+1;z)
={}_1F_1(1;a+1;-z).
\label{eq:bjorken_numerical_kummer}
\end{equation}
This avoids the direct evaluation of products involving
large positive exponentials. At the benchmark parameters
we also evaluate the 80-term series of Eq.~\eqref{eq:Ij_series}
as an independent check. The closed Kummer form is used
throughout the parameter scan to avoid finite-series
truncation errors at small $\bar\eta$. The number-density
and first-pass diffusion-current solutions are evaluated
directly from their analytical expressions.

The bulk pressure is reconstructed through the
integrating-factor solution \eqref{eq:Pi1_general}, using
the analytical shear-stress profile and the ideal-order
thermodynamic coefficients. We use the elementary
integrating factor \eqref{eq:Mbulk_closed} for $\Gamma=4/3$
and evaluate the source quadrature with the factor ratio
$\exp[\ln\mathcal M(s)-\ln\mathcal M(\tau)]$.
The energy density is then obtained from
Eq.~\eqref{eq:E1_general}. The source integrals for
$\Pi^{(1)}$ and $\mathcal E^{(1)}$ are evaluated by
cumulative trapezoidal quadrature on a uniform grid
of 8001 points.

The temperature $T^{(1)}$ is reconstructed from
Eq.~\eqref{eq:T1_bjorken} using the exact conserved
density. The second diffusion and shear-stress iterates
\eqref{eq:diffusion_bjorken_iterated} and
\eqref{eq:pi2_iterated} are evaluated using this updated
background, with the bulk-to-shear source restored through
$\Pi^{(1)}$. The definite integrals in these iterates are
evaluated by cumulative Simpson quadrature on the same
8001-point grid. For the shear source integral the
integrating factor is rescaled to keep the exponential
within numerical range. Both second iterates are thus
semi-analytical and use quantities obtained from the
first-pass approximation.

The resulting profiles are interpolated onto
the common 1001-point comparison grid. Independent
numerical integration on the ideal background checks
the first-pass formula evaluation separately.

\paragraph{Baryon-diffusion diagnostic.}

The strictly reflection-symmetric
Bjorken configuration is initialized
with a vanishing longitudinal
diffusion current,
$n^{\eta_s}_0=0$.

To test the nontrivial relaxation
solution, we independently introduce
an auxiliary current with
\begin{equation}
n^{\eta_s}_{0,\mathrm{diag}}
=
0.001\ \mathrm{fm}^{-4}.
\label{eq:bjorken_numerical_diffusion_test}
\end{equation}

The units correspond to the contravariant Milne
component $n^{\eta_s}$, with the covariant component
given by $n_{\eta_s}=-\tau^2n^{\eta_s}$.
For the coupled-temperature reference we integrate
the diffusion equation using $T(\tau)$ from the dense
output of the coupled hydrodynamic solution.
To improve the accuracy of the rapidly decaying
current, we integrate the dimensionless amplitude
$n^{\eta_s}/n^{\eta_s}_{0,\mathrm{diag}}$ with initial value
one and then restore the physical normalization.
This reference is compared with both the first
analytical diffusion solution on $T^{(0)}$ and the
second semi-analytical iterate on $T^{(1)}$.

A separate numerical integration on the ideal
background verifies the first analytical relaxation
formula. Within the adopted reduced system, the
auxiliary longitudinal mode evolves without feeding
back into the energy-momentum or number-density
equations.

\paragraph{Comparison procedure.}

The analytical and semi-analytical
profiles are compared with the
corresponding coupled numerical
solutions on the same proper-time grid.

For each observable $X$ with nonzero numerical peak
amplitude, we define the maximum regularized normalized
discrepancy (in percent)
\begin{equation}
\epsilon_X^{\max}
=
100\max_i
\frac{
\left|
X_{\mathrm{num}}(\tau_i)
-
X_{\mathrm{app}}(\tau_i)
\right|
}{
\max\left[
|X_{\mathrm{num}}(\tau_i)|,
0.1X_{\mathrm{scale}}
\right]
},
\label{eq:bjorken_numerical_error_metric}
\end{equation}
where
\begin{equation}
X_{\mathrm{scale}}
=
\max_i|X_{\mathrm{num}}(\tau_i)|.
\label{eq:bjorken_numerical_error_scale}
\end{equation}

The denominator is bounded from below by $10\%$ of
the peak amplitude, $X_{\mathrm{scale}}$. The regularized
measure therefore remains finite at zeros of the
reference and reduces the weight of discrepancies in
small-amplitude tails.

To examine the relative accuracy throughout the evolution,
we also define the signed pointwise relative deviation,
\begin{equation}
d_X(\tau_i)=
100\frac{X_{\mathrm{app}}(\tau_i)-X_{\mathrm{num}}(\tau_i)}
{|X_{\mathrm{num}}(\tau_i)|},
\label{eq:bjorken_pointwise_deviation}
\end{equation}
and report its maximum absolute value,
\begin{equation}
\epsilon_{X,\mathrm{pt}}^{\max}
=
\max_i |d_X(\tau_i)|.
\label{eq:bjorken_pointwise_error_metric}
\end{equation}
Both are expressed in percent. The lower panels of the
evolution figures show $d_X$. At a coincident zero of
the reference and approximation, the plotted deviation
is set to zero. At any zero of the reference with
a nonzero discrepancy, the pointwise ratio is undefined
and the corresponding point is omitted from this measure.

At times when $|X_{\mathrm{num}}(\tau_i)|\geq0.1X_{\mathrm{scale}}$,
the regularized and absolute pointwise deviations coincide.
At smaller amplitudes the regularized measure uses the
fixed denominator $0.1X_{\mathrm{scale}}$, so it can remain
small even when the pointwise relative deviation becomes
large. Reporting both measures is particularly relevant
for the auxiliary diffusion mode.

We also use the regularized discrepancy to check the
first-pass analytical and semi-analytical profiles against
the independent numerical integrations on the same ideal
background. For these numerical consistency checks, we
can report the corresponding fractional discrepancy
$\epsilon_X^{\max}/100$. The comparison to the coupled
reference additionally includes the effects of the
prescribed-background and coupling approximations.

\paragraph{Parameter scan.}

To delimit the range in which the analytical expressions
can serve as a reference, the comparison is repeated for
$\bar\eta\in\{0.05,0.08,0.10,0.15,0.20,0.30,0.40,0.60\}$ and
$m/T_0\in\{0.05,1/7,0.30,0.50,1.00\}$, yielding 40
parameter pairs. The value $m/T_0=1/7$ corresponds to
the benchmark above. All other independent inputs, including
$T_0$, $\mathcal N_0$, $\pi_0$, $\Pi_0$, $C_B$, and
$\tau_{\Pi,0}$, are kept fixed, with the initial
thermodynamic state recalculated from the equation of
state and $\zeta_0$ from
Eq.~\eqref{eq:bjorken_numerical_zeta}. The auxiliary
diffusion mode is initialized as in
Eq.~\eqref{eq:bjorken_numerical_diffusion_test}.

For every pair we record the maximum pointwise relative
deviation \eqref{eq:bjorken_pointwise_error_metric} for
$\mathcal E^{(1)}$, $\pi^{(1)}$, $\pi^{(2)}$,
$n^{\eta_s(1)}$, and $n^{\eta_s(2)}$.
The coupled bulk pressure changes sign for $m/T_0=0.05$
and the sampled values $\bar\eta\geq0.10$, when the positive
shear source in Eq.~\eqref{eq:Bjorken_final_Pi} becomes
larger in magnitude than the negative first-order source.
For the bulk-pressure scan we therefore normalize the
maximum absolute discrepancy by a single peak amplitude,
\begin{equation}
\epsilon_{\Pi,\mathrm{peak}}^{\max}
=
100\frac{\max_i|\Pi^{(1)}(\tau_i)-\Pi_{\mathrm{num}}(\tau_i)|}
{\max_i|\Pi_{\mathrm{num}}(\tau_i)|}.
\label{eq:bjorken_bulk_peak_error_metric}
\end{equation}
This measure is used for all bulk-pressure entries in the
parameter scan, including the benchmark pair.

% ============================================================
% V.B. NUMERICAL IMPLEMENTATION FOR GUBSER FLOW
% ============================================================

\subsection{Numerical implementation for Gubser flow}
\label{subsec:numerical_gubser}

For the conformal Gubser configuration, we compare
the recursively constructed closed analytical
approximation of Sec.~\ref{sec:gubser} with direct
numerical integration of the coupled reduced equations
in de Sitter time $\rho$. The semi-analytical variant of
Sec.~\ref{subsec:gubser_energy_solution}, which retains
the exterior shear-relaxation exponential, is also
included in the interval-refinement study. Its energy
source is evaluated by ten-point Gauss--Legendre quadrature
on each integration interval.

The conformal thermodynamic closure is that of
Sec.~\ref{subsec:gubser_equations}, with $m=0$, $\Gamma=4/3$,
$\hat P=\hat{\mathcal E}/3$, and
$\hat T=\hat{\mathcal E}/(3\hat{\mathcal N})$.
The transport parameters are $\bar\eta=0.2$ and $C_B=4$,
as in the Bjorken benchmark, so that
$1/\hat\tau_\pi=\hat T$ and $1/\hat\tau_n=\hat T/4$.
The coupled numerical integration evolves the state
vector $\hat{\mathbf Y}(\rho)$ of
Eq.~\eqref{eq:gubser_state_vector}. The auxiliary longitudinal
diffusion current is integrated simultaneously and is
decoupled from the energy-momentum and number-conservation
equations within the selected truncation.

\paragraph{Reference scale and initial conditions.}

For the reference initialization on $\rho_0=0$, we choose
the transverse scale
\begin{equation}
q=1.0\ \mathrm{fm}^{-1},
\qquad
\tau_\star=q^{-1}=1.0\ \mathrm{fm}/c.
\label{eq:gubser_numerical_scale}
\end{equation}

The physical reference values, assigned to the point
$(\tau,r)=(\tau_\star,0)$ of the $\rho=0$ hypersurface, are
\begin{equation}
\begin{aligned}
T_0 &=0.28\ \mathrm{GeV},\\
\mathcal N_0 &=12.0\ \mathrm{fm}^{-3},\\
\mathcal E_0 &=10.08\ \mathrm{GeV/fm^3},
\end{aligned}
\label{eq:gubser_numerical_physical_initial}
\end{equation}
which satisfy
$\mathcal E_0=3\mathcal N_0T_0$.

The corresponding rescaled initial
conditions are
\begin{equation}
\begin{aligned}
\hat{\mathcal E}_0
&=\frac{\tau_\star^4\mathcal E_0}{\hbar c}
\simeq51.08273,\\
\hat{\mathcal N}_0
&=\tau_\star^3\mathcal N_0=12.0,\\
\hat T_0
&=\frac{\tau_\star T_0}{\hbar c}
\simeq1.41896,
\end{aligned}
\label{eq:gubser_numerical_rescaling}
\end{equation}
where
$\hbar c=0.1973269804\ \mathrm{GeV\,fm}$.

The initial dissipative components are
\begin{equation}
\hat\pi^{\eta\eta}(0)=0,
\qquad
\hat n^\eta(0)=0.5.
\label{eq:gubser_numerical_initial_dissipative}
\end{equation}

The nonzero longitudinal diffusion
component is introduced solely as an
auxiliary relaxation diagnostic.
The initial data are prescribed on the $\rho=0$
hypersurface. Their Milne reconstruction therefore
varies with radius on a surface of constant proper time.

This initialization, with vanishing shear stress on the
hypersurface $\rho=0$ and integration toward both positive and
negative $\rho$, has been used in tests of numerical
codes against Gubser flow \cite{Du2020,Ingles2026}. We refer to
it as initialization~A. Our configuration shares with the
corresponding test of Ref.~\cite{Du2020} the transverse scale
$q$, the transport parameters $\bar\eta$ and $C_B$, and the
proper-time slices.

\paragraph{Initialization on an early hypersurface.}

When Eq.~\eqref{eq:sys_pi} is integrated toward decreasing
$\rho$, the shear-relaxation term amplifies perturbations.
For initialization~A, the backward branch develops
large shear-stress corrections in the outer region
(Sec.~\ref{subsec:results_gubser}).
We therefore also consider initialization~B, in which
the data are prescribed on an early hypersurface
$\rho_0<0$ and the equations are integrated forward only:
\begin{equation}
\begin{gathered}
\rho_0=-2.3,\qquad
\hat\pi^{\eta\eta}(\rho_0)=0,\qquad
\hat n^\eta(\rho_0)=0.5,\\
\hat{\mathcal N}(\rho_0)
=\hat{\mathcal N}_0\operatorname{sech}^2\rho_0
\simeq0.4729326,\\
\hat{\mathcal E}(\rho_0)\simeq0.5422466 .
\end{gathered}
\label{eq:gubser_numerical_initialization_B}
\end{equation}
The number density is the same function of $\rho$ as in
initialization~A, and $\hat{\mathcal E}(\rho_0)$ is fixed by a
one-dimensional bracketed root search (Brent's method).
For each trial energy density, the reduced equations
are integrated to $\rho=0$, and the root is determined
by requiring $\hat{\mathcal E}(0)=\hat{\mathcal E}_0$.
The coupled solutions A and B thus have the same
energy density, number density, and temperature at
$(\tau,r)=(\tau_\star,0)$. Their dissipative fields
at that point generally differ. The coupled
reference solution is obtained by integrating forward from
$\rho_0$ with the method described below, and the recursive
propagation likewise proceeds forward from $\rho_0$.
All sampled points lie within the forward integration
domain $\rho\geq\rho_0$. At fixed proper time this
condition becomes
\begin{equation}
r\leq\sqrt{\tau^2-q^{-2}-2q^{-1}\tau\sinh\rho_0},
\label{eq:gubser_numerical_B_domain}
\end{equation}
which gives $r\leq3.14$, $4.01$, and $4.77\ \mathrm{fm}$ at
$\tau=1.0$, $1.5$, and $2.0\ \mathrm{fm}/c$.
Moving the initial hypersurface to a more negative
$\rho_0$ increases this radial extent. The initial energy
density must then be adjusted again, and the pressure
anisotropy depends on the chosen hypersurface.

For comparison we also evaluate the variant of
initialization~B that starts from the Navier--Stokes value of
the shear stress. For the present closure
$\hat\eta=\bar\eta\hat h/\hat T=4\bar\eta\hat{\mathcal N}$,
so that the first-order value
$2\hat\eta\hat\sigma^{\eta\eta}$, with
$\hat\sigma^{\eta\eta}=\tfrac23\tanh\rho$, is
\begin{equation}
\hat\pi^{\eta\eta}_{\mathrm{NS}}(\rho)
=\frac{16}{3}\bar\eta\,
\hat{\mathcal N}(\rho)\tanh\rho,
\label{eq:gubser_NS_value}
\end{equation}
which is fixed by the exactly known number density. The energy
density on $\rho_0$ is again adjusted to reproduce
$\hat{\mathcal E}(0)=\hat{\mathcal E}_0$. This gives
$\hat\pi^{\eta\eta}(\rho_0)\simeq-0.4944209$ and
$\hat{\mathcal E}(\rho_0)\simeq0.1630285$.
We use the coupled numerical solution of this variant
(NS) in the pressure-anisotropy comparison.

\paragraph{Direct numerical integration.}

The coupled reference solution is obtained
by integrating
Eqs.~\eqref{eq:sys_E}, \eqref{eq:sys_pi},
\eqref{eq:sys_N}, and \eqref{eq:sys_n}
using the same \texttt{SciPy}
\texttt{solve\_ivp} implementation with
the adaptive \texttt{DOP853} method.

At each integration step, the temperature
is reconstructed from the instantaneous
energy and number densities, retaining
the thermodynamic feedback on shear
relaxation.

The integration tolerances are
\begin{equation}
\mathrm{rtol}=10^{-11},
\qquad
\mathrm{atol}=10^{-13}.
\label{eq:gubser_numerical_tolerances}
\end{equation}

For initialization~A, the system is integrated
independently from $\rho=0$ toward the positive and
negative endpoints of the sampled range. For
initializations~B and NS, the integration proceeds
forward from $\rho_0=-2.3$. Dense output from the
integrator is evaluated at the de Sitter coordinates
of the prescribed Milne positions. The resulting
solution for each initialization serves as its own
coupled numerical reference.

\paragraph{Recursive analytical propagation.}

The analytical construction proceeds
through successive de Sitter intervals.
Each interval begins with the updated
values of
$\hat{\mathcal E}_j$,
$\hat{\mathcal N}_j$,
$\hat\pi_j^{\eta\eta}$, and
$\hat n_j^\eta$.
These quantities determine $\hat T_j$ through
Eq.~\eqref{eq:gubser_diffusion_Tj}, together with the corresponding
local ideal-order thermodynamic profiles.

The interval boundaries are selected
using the accumulated local relaxation
exponent
$\Delta\chi_j(\rho)
=\hat T_j\Delta I_j(\rho)/(5\bar\eta)$
defined in Sec.~\ref{subsec:gubser_piecewise}.
The next endpoint is found by a bracketed root search
for $|\Delta\chi_j|=\delta_\chi$, with a shorter final
interval when the remaining phase is below the threshold.

For each interval $\mathcal I_j$,
the propagation satisfies
\begin{equation}
\max_{\rho\in\mathcal I_j}
|\Delta\chi_j(\rho)|
\leq\delta_\chi,
\qquad
\delta_\chi=10^{-3},
\label{eq:gubser_numerical_phase_criterion}
\end{equation}
where $\mathcal I_j$ denotes the interval
between $\rho_j$ and $\rho_{j+1}$,
irrespective of the integration direction.
For the three proper-time slices defined below, the
sampled de Sitter coordinates span approximately
$-2.20935\leq\rho\leq0.69315$. At the benchmark threshold
the closed construction uses 3545 intervals for A
(2608 backward and 937 forward) and 3020 forward
intervals for B, beginning at $\rho_0=-2.3$. In A,
$1.02\lesssim\hat T\lesssim1.42$ on this domain.
The maximum interval widths for the closed construction
are approximately $9.76\times10^{-4}$ in A and
$2.61\times10^{-3}$ in B. The phase criterion permits
wider intervals where the rescaled temperature is lower.

Within each interval, the shear stress
is evaluated using the consistently
expanded closed analytical expression
\eqref{eq:gubser_pi_analytical}.
The energy density follows from
Eq.~\eqref{eq:gubser_energy_analytical_final},
whose source term is expressed through
elementary and Gauss hypergeometric
functions without numerical quadrature.

The auxiliary diffusion current
is propagated using the local
exponential solution
\eqref{eq:n_solution_hyper}.

The matching conditions are
\begin{equation}
\begin{aligned}
\hat\pi_{j+1}^{\eta\eta}
&=
\widetilde\pi_j^{\eta\eta}
(\rho_{j+1}),\\
\hat{\mathcal E}_{j+1}
&=
\hat{\mathcal E}_j^{\mathrm{an}}
(\rho_{j+1}),\\
\hat n_{j+1}^\eta
&=
\hat n_{\mathrm{pw},j}^\eta
(\rho_{j+1}),
\end{aligned}
\label{eq:gubser_numerical_matching}
\end{equation}
while the number density
is propagated exactly according to
Eq.~\eqref{eq:gubser_diffusion_N_matching}.

For the semi-analytical variant, the shear stress
is evaluated with Eq.~\eqref{eq:final_piecewise_solution}
and the energy with Eq.~\eqref{eq:gubser_energy_semianalytical_solution}.
The number-density matching and local exponential
diffusion propagator are the same in both variants.
Each construction uses its own matched thermodynamic
state when initializing the next interval, including
its own phase-based partition. For each initialization,
both approximations start from the same data as their
coupled reference, including the root-adjusted energy
density for B. They evolve independently after that
starting point.

\paragraph{Reconstruction in Milne coordinates.}

At fixed proper time $\tau$, the
solutions are evaluated through
the coordinate transformation~\eqref{eq:gubser_rho},
\begin{equation}
\rho(\tau,r)
=
\sinh^{-1}\!\left(
\frac{q^2\tau^2-1-q^2r^2}
{2q\tau}
\right).
\label{eq:gubser_numerical_coordinate_map}
\end{equation}

We reconstruct transverse profiles
along $y=0$, where $r=|x|$, at
\begin{equation}
\begin{gathered}
\tau=1.0,\ 1.5,\ 2.0\ \mathrm{fm}/c,\\
-3.0\leq x\leq3.0\ \mathrm{fm},
\end{gathered}
\label{eq:gubser_numerical_taus}
\end{equation}
using 1301 uniformly spaced
positions for each proper time.

Restoring physical units, the
thermodynamic fields are
\begin{equation}
\mathcal E
=
\frac{\hbar c}{\tau^4}
\hat{\mathcal E},
\qquad
\mathcal N
=
\frac{\hat{\mathcal N}}{\tau^3},
\qquad
T
=
\frac{\hbar c}{\tau}\hat T.
\label{eq:gubser_numerical_milne_thermo}
\end{equation}

The longitudinal dissipative
components are reconstructed as
\begin{equation}
\pi^{\eta\eta}
=
\frac{\hbar c}{\tau^6}
\hat\pi^{\eta\eta},
\qquad
n^\eta
=
\frac{\hat n^\eta}{\tau^4}.
\label{eq:gubser_numerical_milne_dissipative}
\end{equation}

The remaining shear-stress components
are obtained from the Gubser velocity
field and the symmetry, transversality,
and tracelessness constraints.
The numerical implementation also
verifies the vanishing trace and transversality
of the reconstructed shear-stress tensor on the
$y=0$ axis within numerical precision.

For the off-diagonal component
$\pi^{xy}$, the Cartesian diagonal
$x=y=x_d$ is used, with
$x_d=x/\sqrt{2}$ and $r=|x|$.
This preserves the radial domain
used in the other profiles.

\paragraph{Effective-pressure reconstruction.}

To complement the shear-stress
analysis, we reconstruct the
effective principal pressures
in the local rest frame.

For the conformal equation of state,
the equilibrium pressure is
\begin{equation}
P_0(\tau,r)
=
\frac{\mathcal E(\tau,r)}{3}.
\label{eq:gubser_numerical_equilibrium_pressure}
\end{equation}

We define the longitudinal
shear-stress scalar as
\begin{equation}
\pi_L
=
-\tau^2\pi^{\eta\eta}
=
-\frac{\hbar c}{\tau^4}
\hat\pi^{\eta\eta}.
\label{eq:gubser_numerical_longitudinal_shear}
\end{equation}

The transverse and longitudinal
effective pressures are then
\begin{equation}
\begin{aligned}
P_\perp
&=
P_0+\frac{\pi_L}{2}
=
\frac{\hbar c}{\tau^4}
\left(
\frac{\hat{\mathcal E}}{3}
-\frac{\hat\pi^{\eta\eta}}{2}
\right),\\
P_L
&=
P_0-\pi_L
=
\frac{\hbar c}{\tau^4}
\left(
\frac{\hat{\mathcal E}}{3}
+\hat\pi^{\eta\eta}
\right).
\end{aligned}
\label{eq:gubser_numerical_effective_pressures}
\end{equation}

Here $P_\perp$ denotes the common transverse
principal pressure in the local rest frame.
Both effective pressures are reconstructed from
each solution, and the identity
$2P_\perp+P_L=\mathcal E$ is checked numerically.

To examine the onset of negative
transverse pressure, we generate
an enlarged radial profile of
$P_\perp$ over the outer part
of the investigated domain.
The zero-pressure line is displayed,
and crossings of the coupled
numerical profile are located
by cubic-spline interpolation
followed by bracketed root finding. We also compare
$P_L/P_0$ and $P_\perp/P_0$ for the three coupled
initializations, A, B, and NS.

% ============================================================
% V.C. COMPARISON STRATEGY
% ============================================================

\subsection{Comparison strategy and numerical diagnostics}
\label{subsec:numerical_comparisons}

The Gubser profiles are compared at the same
proper times and transverse positions. For a field
$X(\tau,x)$, define the reference amplitude at fixed
proper time by
\begin{equation}
S_X(\tau)=
\max\left\{
\max_{x'}|X_{\mathrm{num}}(\tau,x')|,
10^{-14}
\right\},
\label{eq:gubser_numerical_error_scale}
\end{equation}
where the maximum over $x'$ is taken over the sampled
transverse profile. The floor $10^{-14}$ applies to the
numerical values in the units used for each field.

The lower panels of the Gubser comparison figures
display the signed normalized difference (in percent)
\begin{equation}
d_X(\tau,x)=100\,
\frac{X_{\mathrm{app}}(\tau,x)-X_{\mathrm{num}}(\tau,x)}
{S_X(\tau)}.
\label{eq:gubser_normalized_deviation}
\end{equation}
Here $X_{\mathrm{app}}$ denotes the closed analytical
or semi-analytical approximation, and $X_{\mathrm{num}}$
denotes the coupled numerical reference.
Positive and negative values of $d_X$ indicate an
overestimate and an underestimate of the signed
reference value, respectively. Each proper-time slice
uses its own reference amplitude, constant across
the sampled transverse positions.

The maximum normalized discrepancy at fixed $\tau$ is
\begin{equation}
\begin{aligned}
\epsilon_X(\tau)
&=
100\,
\frac{
\displaystyle\max_x
\left|
X_{\mathrm{app}}(\tau,x)
-
X_{\mathrm{num}}(\tau,x)
\right|
}{
S_X(\tau)
}\\
&=\max_x|d_X(\tau,x)|.
\end{aligned}
\label{eq:numerical_normalized_error}
\end{equation}
The use of a profile amplitude is motivated by the
nodes of several reconstructed shear-stress components
and the sign changes of the principal pressures.
The pointwise relative deviation, with denominator
$|X_{\mathrm{num}}(\tau,x)|$, can become large near
these zeros and is undefined there. The amplitude-normalized
difference remains finite and measures agreement
on the scale of the complete transverse profile.
A small value of this measure can coexist with a
large local fractional discrepancy in a region where
the reference field is small.

For each observable, the reported maximum is
\begin{equation}
\epsilon_X^{\max}
=
\max_{\tau\in\{1.0,1.5,2.0\}}
\epsilon_X(\tau).
\label{eq:gubser_numerical_maximum_error}
\end{equation}
The proper times in the set are expressed in $\mathrm{fm}/c$.
The diagnostics include the energy and number densities,
temperature, auxiliary longitudinal diffusion current,
and reconstructed shear-stress components.
For $P_\perp$, the maximum is evaluated over the
full transverse interval $-3\leq x\leq3\ \mathrm{fm}$.
The enlarged pressure figure displays the outer
radial region of that interval. For $\pi^{xy}$, the diagonal
coordinate $x_d=x/\sqrt{2}$ parametrizes the same radial
range.

In addition to the numerical
discrepancies, we examine the
sign of $P_\perp$ and the
relative magnitude of the
longitudinal shear-stress correction,
\begin{equation}
R_\pi
=
\frac{|\pi_L|}
{\mathcal E+P_0},
\label{eq:gubser_numerical_shear_ratio}
\end{equation}
where $\mathcal E+P_0$ is the
equilibrium enthalpy density.

This ratio provides a diagnostic
of the importance of dissipative
effects relative to the
equilibrium thermodynamic scale.
The dependence of the recursive
analytical approximation on the
interval threshold $\delta_\chi$
is examined for A and B by repeating both recursive
constructions for
$\delta_\chi\in\{10^{-1},10^{-2},10^{-3},10^{-4}\}$.
The outcome is reported in Sec.~\ref{subsec:results_gubser}.

For Bjorken flow, the temporal profiles display the
signed pointwise relative deviation
\eqref{eq:bjorken_pointwise_deviation}. The reported
maxima include the regularized measure
\eqref{eq:bjorken_numerical_error_metric}, whose
denominator is bounded below by a fraction of the peak
amplitude, and the pointwise measure
\eqref{eq:bjorken_pointwise_error_metric}.
The bulk-pressure parameter scan uses the peak
normalization~\eqref{eq:bjorken_bulk_peak_error_metric}
because the bulk pressure may change sign.
The Bjorken and Gubser percentages must therefore
be interpreted according to their respective
normalization conventions.

The numerical results, including
the comparison of effective
pressures and their physical
interpretation, are presented in
Sec.~\ref{sec:results_discussion}.

%%%%%%%%%%%%%%%%%%%%%%%%%%%%%%%%%%%%%%%%%%%%%%%%%%%%%%%%%%%%%%%%%%%%%%%%%%%%%%%%%%%%%%%%%%%%%%%%%%%%%%%%%%%%%%%%%%%%%%%%%
\section{Results and Discussion}
\label{sec:results_discussion}

\subsection{Bjorken flow}
\label{subsec:results_bjorken}

We compare the analytical and semi-analytical Bjorken
solutions with the numerical integration of the coupled
DNMR-type system over $0.5\leq\tau\leq5.0\ \mathrm{fm}/c$.

The parameters and initial conditions are those specified
in Sec.~\ref{subsec:numerical_bjorken}, including
$m=0.10\ \mathrm{GeV}$, $T_0=0.70\ \mathrm{GeV}$,
$\mathcal N_0=0.70\ \mathrm{fm}^{-3}$, and
$\mathcal E_0=1.54\ \mathrm{GeV/fm^3}$.
The fully coupled numerical system retains the
bulk-to-shear contribution $4\Pi/(5\tau)$. This term is
omitted in the first analytical shear-stress approximation
$\pi^{(1)}$ and restored, using $\Pi^{(1)}$, in the second
iterate $\pi^{(2)}$. The first analytical shear-stress
solution, obtained on the ideal-order thermodynamic
background, is subsequently used as a source in the
bulk-pressure equation, whose integrating-factor
representation is evaluated semi-analytically.
The dissipative energy correction is then constructed
using both approximate stress contributions, and the
resulting temperature supplies the background for the
second shear-stress and diffusion iterates.

Although $\Gamma=4/3$, the finite mass breaks
conformality through $\mathcal E-3P_0=m\mathcal N$.
The initial ratio $m/T_0\simeq0.143$ increases to
approximately $0.259$ at the end of the coupled evolution.
Thus, the bulk channel remains nonzero but is relatively
weak for this near-conformal benchmark.
We report the two maximum error measures defined in
Sec.~\ref{subsec:numerical_bjorken}, namely the regularized
normalized discrepancy \eqref{eq:bjorken_numerical_error_metric}
and the maximum pointwise relative deviation
\eqref{eq:bjorken_pointwise_error_metric}. The lower panels
of the evolution figures display the signed pointwise
deviation \eqref{eq:bjorken_pointwise_deviation}.

\begin{figure*}[!t]
\centering
\begin{minipage}[t]{0.45\textwidth}
\centering
\includegraphics[width=\linewidth]{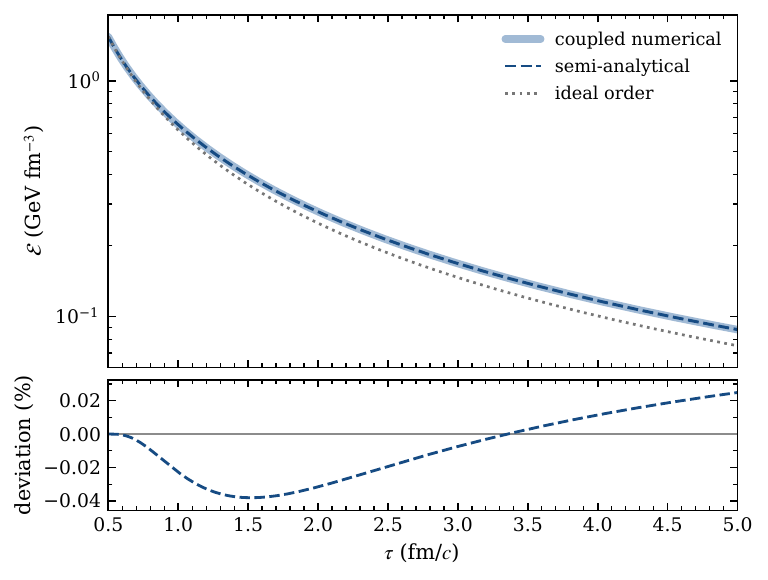}
\par\vspace{4pt}{\normalsize (a)}
\end{minipage}
\hfill
\begin{minipage}[t]{0.45\textwidth}
\centering
\includegraphics[width=\linewidth]{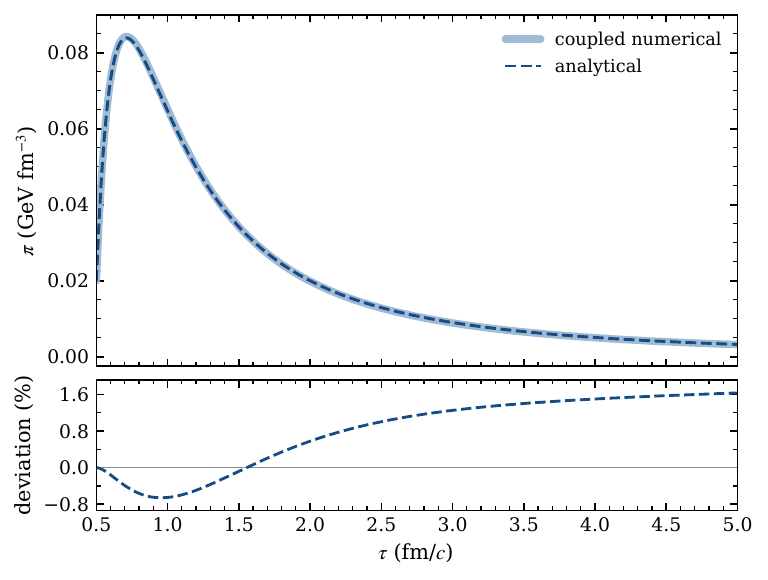}
\par\vspace{4pt}{\normalsize (b)}
\end{minipage}
\par\vspace{8pt}
\begin{minipage}[t]{0.45\textwidth}
\centering
\includegraphics[width=\linewidth]{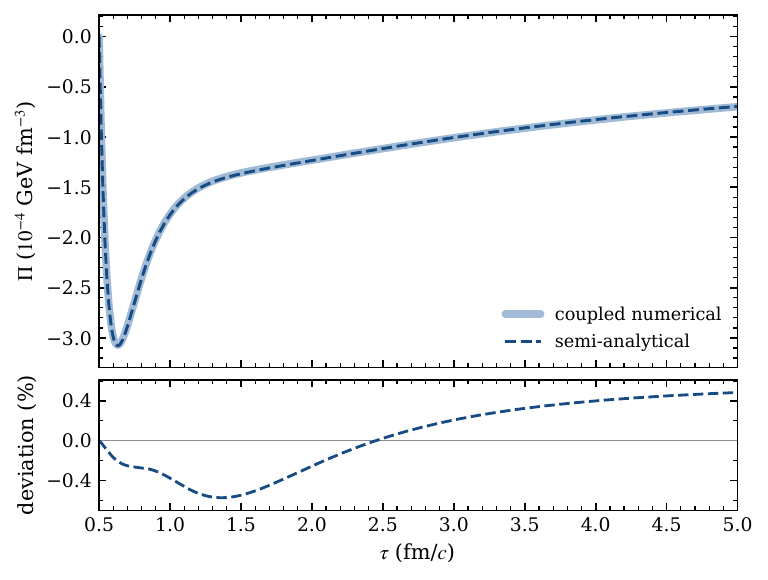}
\par\vspace{4pt}{\normalsize (c)}
\end{minipage}
\hfill
\begin{minipage}[t]{0.45\textwidth}
\centering
\includegraphics[width=\linewidth]{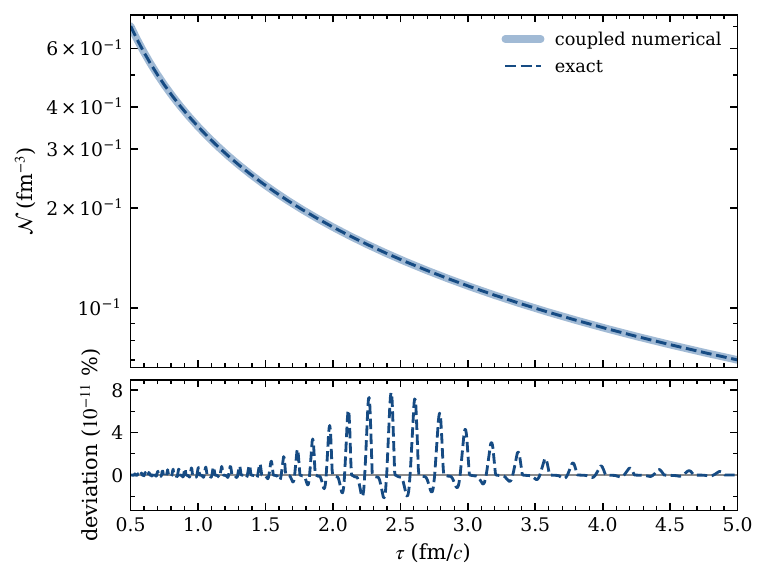}
\par\vspace{4pt}{\normalsize (d)}
\end{minipage}
\par\vspace{6pt}
\caption{Bjorken-flow evolution from the analytical or
semi-analytical approximations (dashed) and from the coupled
numerical integration (thick solid curves): (a) energy density
$\mathcal E$, together with the ideal-order profile
$\mathcal E^{(0)}$ (dotted),
(b) shear-stress scalar $\pi$,
(c) bulk viscous pressure $\Pi$, and
(d) number density $\mathcal N$.
The lower part of each panel shows the signed pointwise
relative deviation \eqref{eq:bjorken_pointwise_deviation}
of the approximation from the coupled solution.
The comparison uses the parameters specified in
Sec.~\ref{subsec:numerical_bjorken}.}
\label{fig:bjorken_results_combined}
\end{figure*}

Figure~\ref{fig:bjorken_results_combined}(a) shows the
monotonic decrease of the energy density during
longitudinal expansion. The semi-analytical result,
which includes the shear and bulk contributions through
the energy-conservation equation, closely follows the
coupled solution. The maximum normalized discrepancy is
$\epsilon_{\mathcal E}^{\max}=0.038\%$, occurring near
$\tau\simeq1.52\ \mathrm{fm}/c$.
The small deviation indicates that the sequential
approximation accurately reproduces the energy evolution
for the selected parameters.

The shear-stress scalar, shown in
Fig.~\ref{fig:bjorken_results_combined}(b), increases from
$\pi_0=0.02\ \mathrm{GeV/fm^3}$ to a maximum of approximately
$0.084\ \mathrm{GeV/fm^3}$ at
$\tau\simeq0.71\ \mathrm{fm}/c$, before decreasing as
the system expands. The analytical solution evaluated in
its closed Kummer representation reproduces this behavior, with a maximum
regularized normalized discrepancy of
$\epsilon_{\pi}^{\max}=1.28\%$ near
$\tau\simeq3.08\ \mathrm{fm}/c$.

The first shear-stress approximation employs the ideal-order
temperature and enthalpy and omits the reciprocal
bulk-pressure source, whereas the coupled system
evolves these quantities self-consistently. These
differences contribute to the observed discrepancy.
At $\tau=5.0\ \mathrm{fm}/c$, the ideal-order temperature
lies about $16\%$ below the coupled temperature, reflecting
the viscous correction to the ideal cooling. The weak
temperature sensitivity of the shear-stress scale can
be understood from its Navier--Stokes value
$\pi_{\mathrm{NS}}=4\eta/(3\tau)=4\bar\eta h/(3\tau T)$.
For $\Gamma=4/3$ one has
$h/T=\mathcal N(4+m/T)$, with the exact conserved density
$\mathcal N$. Temperature changes at fixed $\tau$ and
$\bar\eta$ therefore enter this scale only through $m/T$.
The finite-relaxation terms and bulk coupling also affect
the shear-stress evolution. The maximum pointwise relative
deviation, about $1.6\%$, is reached at the end of the
evolution.
Independent numerical integration of the same ideal-background
shear equation agrees with the closed Kummer result to a
maximum regularized fractional discrepancy of about
$5.3\times10^{-10}$, confirming that the discrepancy from
the coupled evolution is due to the background and coupling
approximations.

Figure~\ref{fig:bjorken_results_combined}(c) displays the
bulk-pressure response. Starting from $\Pi_0=0$, the
longitudinal expansion generates a negative bulk
pressure, which reaches approximately
$-3.07\times10^{-4}\ \mathrm{GeV/fm^3}$ at
$\tau\simeq0.63\ \mathrm{fm}/c$ and subsequently
decreases in magnitude. The semi-analytical solution
tracks the coupled evolution with a maximum regularized
normalized discrepancy of $\epsilon_{\Pi}^{\max}=0.57\%$,
attained near $\tau\simeq1.36\ \mathrm{fm}/c$.

The comparatively small magnitude of $\Pi$ is consistent
with the weak nonconformality of the selected benchmark,
for which $\Phi_0\simeq0.0115$. Consequently, the close
agreement obtained here should not be extrapolated
without further tests to configurations with stronger
bulk-viscous effects.

The number density in
Fig.~\ref{fig:bjorken_results_combined}(d) follows
$\mathcal N(\tau)=\mathcal N_0\tau_0/\tau$, decreasing
from $0.70$ to $0.070\ \mathrm{fm}^{-3}$ over the
considered interval. The analytical and numerical
profiles agree to numerical precision, as expected
because the number-conservation equation is
independent of the dissipative stresses in this
reduction.

\begin{figure}[!t]
\centering
\includegraphics[width=\columnwidth]{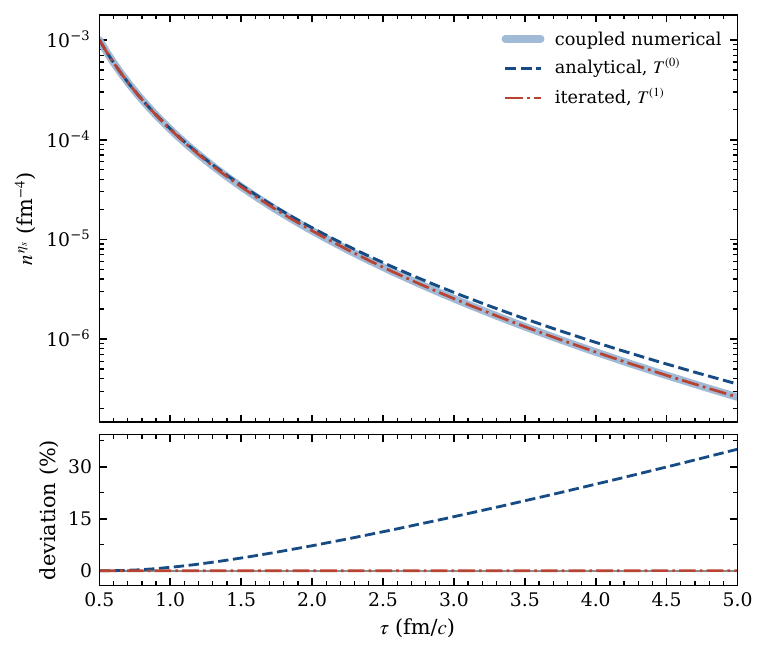}
\caption{Auxiliary longitudinal diffusion current $n^{\eta_s}$
in Bjorken flow obtained by numerical integration using
the coupled temperature profile (thick solid curve), from
the analytical solution
\eqref{eq:diffusion_bjorken_analytical} evaluated with the
ideal-order temperature $T^{(0)}$ (dashed), and from the iterated
solution \eqref{eq:diffusion_bjorken_iterated} evaluated with
$T^{(1)}$ (dash-dotted). The lower part shows the signed pointwise relative
deviations \eqref{eq:bjorken_pointwise_deviation} from
the coupled-temperature reference.}
\label{fig:bjorken_results_diffusion}
\end{figure}

Finally, Fig.~\ref{fig:bjorken_results_diffusion}
shows an auxiliary longitudinal diffusion mode initialized
at $n^{\eta_s}_{0,\mathrm{diag}}=10^{-3}\ \mathrm{fm}^{-4}$.
Its amplitude decays rapidly, reaching approximately
$2.62\times10^{-7}\ \mathrm{fm}^{-4}$ at
$\tau=5.0\ \mathrm{fm}/c$ in the coupled-temperature
calculation. For the first analytical approximation, the
maximum regularized normalized discrepancy is
$\epsilon_{n^{\eta_s}}^{\max}=1.36\%$ near
$\tau\simeq1.20\ \mathrm{fm}/c$. The current decays by
more than three orders of magnitude and its initial
amplitude sets the regularization floor
$0.1X_{\mathrm{scale}}=10^{-4}\ \mathrm{fm}^{-4}$.
At $\tau=5.0\ \mathrm{fm}/c$ the first analytical
approximation gives $3.53\times10^{-7}\ \mathrm{fm}^{-4}$,
so the absolute difference is approximately
$9.17\times10^{-8}\ \mathrm{fm}^{-4}$. The corresponding
regularized deviation is about $0.092\%$ at that time,
while the pointwise relative deviation reaches $35\%$.
The latter is sensitive to the small remaining current
and reflects the accumulated temperature difference in
the relaxation exponent.
Using the first-pass viscous temperature $T^{(1)}$ in
Eq.~\eqref{eq:diffusion_bjorken_iterated} reduces the
maximum pointwise deviation to about $0.041\%$. The
iterated diffusion solution thus substantially reduces
the accumulated relaxation-exponent error.

Table~\ref{tab:bjorken_results_errors} summarizes both
maximum error measures for the first-pass approximations
over the proper-time interval considered. At these
benchmark parameters the second shear-stress iterate
$\pi^{(2)}$ reduces the maximum pointwise relative deviation
from $1.634\%$ to $0.00244\%$.
The two columns of Table~\ref{tab:bjorken_results_errors}
coincide when the maximum pointwise deviation is attained
with the numerical amplitude at or above the
regularization floor, as for the energy and bulk
pressure in this benchmark.

\begin{table}[!t]
\caption{Maximum regularized normalized discrepancies
$\epsilon_X^{\max}$ [Eq.~\eqref{eq:bjorken_numerical_error_metric}]
and maximum pointwise relative deviations
$\epsilon_{X,\mathrm{pt}}^{\max}$
[Eq.~\eqref{eq:bjorken_pointwise_error_metric}] between
the first-pass analytical or semi-analytical Bjorken solutions
and the coupled numerical integration over
$0.5\leq\tau\leq5.0\ \mathrm{fm}/c$.
The number density agrees to numerical precision.}
\label{tab:bjorken_results_errors}
\begin{ruledtabular}
\begin{tabular}{lcc}
Field $X$ & $\epsilon_X^{\max}$ & $\epsilon_{X,\mathrm{pt}}^{\max}$ \\
\hline
$\mathcal E$ & $0.038\%$ & $0.038\%$ \\
$\mathcal N$ & \multicolumn{2}{c}{Numerical precision} \\
$\pi$ & $1.28\%$ & $1.6\%$ \\
$\Pi$ & $0.57\%$ & $0.57\%$ \\
$n^{\eta_s}$ & $1.36\%$ & $35\%$ \\
\end{tabular}
\end{ruledtabular}
\end{table}

\paragraph{Dependence on $\bar\eta$ and $m/T_0$.}

\begin{figure*}[!t]
\centering
\begin{minipage}[t]{0.45\textwidth}
\centering
\includegraphics[width=\linewidth]{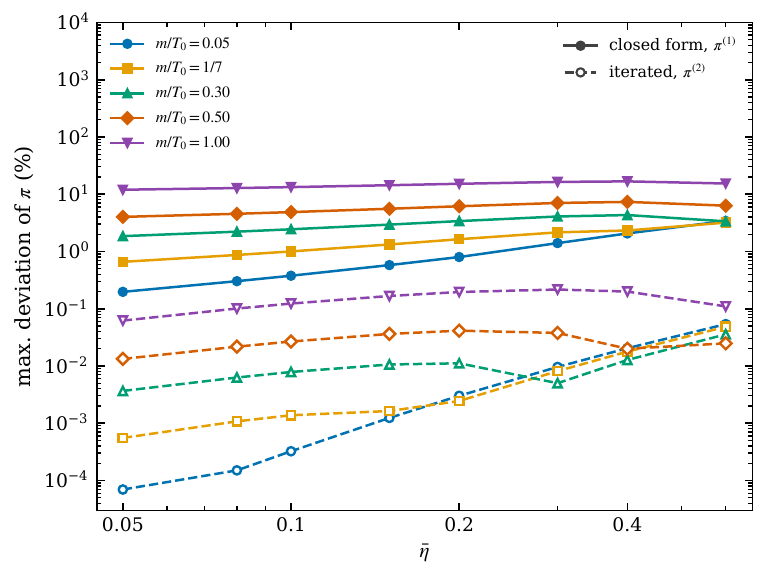}
\par\vspace{4pt}{\normalsize (a)}
\end{minipage}
\hfill
\begin{minipage}[t]{0.45\textwidth}
\centering
\includegraphics[width=\linewidth]{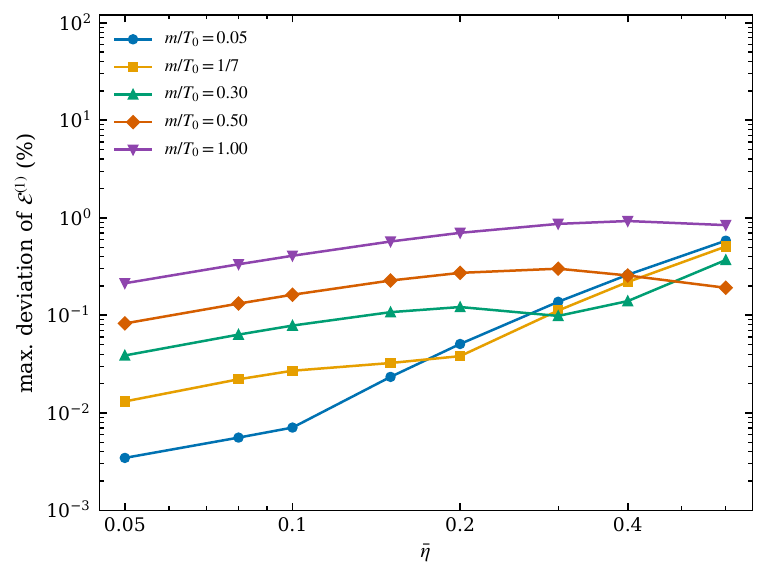}
\par\vspace{4pt}{\normalsize (b)}
\end{minipage}
\par\vspace{6pt}
\caption{Maximum pointwise relative deviation from the coupled
numerical solution of Bjorken flow over
$0.5\leq\tau\leq5.0\ \mathrm{fm}/c$, as a function of $\bar\eta$
for five values of the initial mass-to-temperature ratio:
(a) shear stress, for the closed form $\pi^{(1)}$ on the
ideal-order background (full symbols, solid lines) and for its
second iterate $\pi^{(2)}$ of Eq.~\eqref{eq:pi2_iterated} (open
symbols, dashed lines); (b) semi-analytical energy density
$\mathcal E^{(1)}$. All other parameters are those of
Sec.~\ref{subsec:numerical_bjorken}.}
\label{fig:bjorken_scan}
\end{figure*}

Figure~\ref{fig:bjorken_scan} and Table~\ref{tab:bjorken_scan}
summarize the parameter scan defined in
Sec.~\ref{subsec:numerical_bjorken}. Three features are
relevant for the use of the expressions as a reference.
First, the semi-analytical energy density $\mathcal E^{(1)}$
deviates from the coupled solution by less than $1\%$ over
the whole range examined (maximum $0.93\%$). Second, the
pointwise discrepancy of the closed-form shear stress
$\pi^{(1)}$ depends on both $\bar\eta$ and $m/T_0$.
Even for $m/T_0=0.05$ it increases with $\bar\eta$, reaching
$3.4\%$ at $\bar\eta=0.6$. At fixed $\bar\eta=0.2$ the
deviation increases from $0.8\%$ at $m/T_0=0.05$ to
approximately $15\%$ at $m/T_0=1$. This mass dependence is
consistent with the Navier--Stokes scale discussed above.
Across the scan, the ideal-order temperature at
$\tau=5.0\ \mathrm{fm}/c$ lies approximately $5\%$ to $34\%$
below the coupled temperature, and the shear-stress scale
depends on this difference through the term $m/T$.
For the bulk pressure, the peak-amplitude-normalized
discrepancy \eqref{eq:bjorken_bulk_peak_error_metric}
remains below $4.2\%$ in the scan. It is $0.27\%$ at the
benchmark pair, where the regularized and pointwise
maxima in Table~\ref{tab:bjorken_results_errors} are
both $0.57\%$. These values reflect the corresponding
normalizations.

Third, a single further iteration improves both the shear
stress and the diffusion current for every parameter pair
tested. The second shear-stress iterate $\pi^{(2)}$ of
Eq.~\eqref{eq:pi2_iterated} deviates by less than $0.25\%$
for all sampled pairs and by less than $0.06\%$ for
$m/T_0\leq0.5$. The second diffusion iterate
$n^{\eta_s(2)}$ has a maximum pointwise relative deviation
of about $2\%$ across the scan, while the first diffusion
approximation has deviations of approximately $10\%$ to
$110\%$ at the end of the evolution. The first-pass energy
and shear-stress expressions therefore provide a reference
at the level of a few percent for $m/T_0\lesssim0.15$ within
the sampled viscosity range. One further iteration reduces
the shear-stress error to below $0.25\%$ throughout the
sampled parameter domain.

\begin{table}[!t]
\caption{Maximum pointwise relative deviations (in percent)
of the Bjorken solutions from the coupled numerical solution
over $0.5\leq\tau\leq5.0\ \mathrm{fm}/c$, for $\bar\eta=0.2$
(upper part) and maximized over $0.05\leq\bar\eta\leq0.6$
(lower part), using the sampled viscosity values specified
in Sec.~\ref{subsec:numerical_bjorken}. For $\Pi^{(1)}$, the
maximum absolute deviation is divided by the peak amplitude
of the coupled bulk pressure
[Eq.~\eqref{eq:bjorken_bulk_peak_error_metric}].}
\label{tab:bjorken_scan}
\setlength{\tabcolsep}{3pt}
\begin{ruledtabular}
\begin{tabular}{lcccccc}
$m/T_0$ & $\mathcal E^{(1)}$ & $\pi^{(1)}$ & $\pi^{(2)}$ &
$\Pi^{(1)}$ & $n^{\eta_s(1)}$ & $n^{\eta_s(2)}$ \\
\hline
\multicolumn{7}{c}{$\bar\eta=0.2$} \\
$0.05$ & $0.051$ & $0.80$ & $0.0030$ & $1.9$ & $34$ & $0.090$ \\
$1/7$ & $0.038$ & $1.6$ & $0.0024$ & $0.27$ & $35$ & $0.041$ \\
$0.30$ & $0.12$ & $3.4$ & $0.011$ & $0.21$ & $38$ & $0.14$ \\
$0.50$ & $0.27$ & $6.2$ & $0.041$ & $0.30$ & $42$ & $0.46$ \\
$1.00$ & $0.70$ & $15$ & $0.20$ & $0.47$ & $56$ & $1.7$ \\
\multicolumn{7}{c}{maximum over $0.05\leq\bar\eta\leq0.6$} \\
$0.05$ & $0.58$ & $3.4$ & $0.054$ & $4.2$ & $70$ & $1.2$ \\
$1/7$ & $0.51$ & $3.2$ & $0.048$ & $2.4$ & $73$ & $1.1$ \\
$0.30$ & $0.37$ & $4.3$ & $0.036$ & $0.52$ & $78$ & $0.88$ \\
$0.50$ & $0.30$ & $7.3$ & $0.041$ & $0.30$ & $85$ & $0.46$ \\
$1.00$ & $0.93$ & $17$ & $0.22$ & $0.53$ & $110$ & $2.0$ \\
\end{tabular}
\end{ruledtabular}
\end{table}

Overall, the sequential analytical and semi-analytical
construction reproduces the coupled Bjorken evolution
with maximum regularized normalized discrepancies below
$1.4\%$ for the first-pass nontrivial observables examined.
The maximum pointwise relative deviations of the energy
density and viscous stresses are below $1.7\%$, and that
of the auxiliary diffusion current is about $35\%$.
For the second iterates the maximum pointwise deviations
of shear stress and diffusion decrease to approximately
$0.0024\%$ and $0.041\%$, respectively.
Independent integrations of the first-pass ideal-background
equations also agree with the corresponding analytical and
semi-analytical expressions, with maximum regularized
fractional discrepancies below $10^{-6}$. This comparison
establishes the numerical consistency of the formula
evaluation under the same prescribed background.
These statements refer to the benchmark parameters; the
dependence on $\bar\eta$ and $m/T_0$ is that given by the scan
above.

% ============================================================
% VI.B. RESULTS AND DISCUSSION: GUBSER FLOW
% ============================================================

\subsection{Gubser flow}
\label{subsec:results_gubser}

We compare the closed recursive analytical approximation
for conformal Gubser flow with direct numerical integration
of the coupled reduced equations. The conformal closure,
transport coefficients, and initial data are specified in
Sec.~\ref{subsec:numerical_gubser}. We first consider
initialization~A, with $m=0$, $\Gamma=4/3$,
$q=1\ \mathrm{fm}^{-1}$, $T_0=0.28\ \mathrm{GeV}$,
$\mathcal N_0=12\ \mathrm{fm}^{-3}$, and
$\hat\pi^{\eta\eta}(0)=0$. We subsequently examine
initialization~B on an earlier hypersurface and its
Navier--Stokes variant. The closed analytical profiles
for A and B use $\delta_\chi=10^{-3}$. Both the closed
and semi-analytical constructions are included in the
interval-refinement study.

Previous analytical and semi-analytical studies under
Gubser symmetry have provided benchmarks for
second-order dissipative hydrodynamics
\cite{Marrochio2015,Pang2015}.
Here, we assess a recursively matched closed
approximation for the particular reduced DNMR-type
system considered in this work, updating the local
thermodynamic state at successive de Sitter
interval boundaries.

The profiles are reconstructed at
$\tau=1.0$, $1.5$, and $2.0\ \mathrm{fm}/c$.
Except for the diagonal section used for $\pi^{xy}$,
they are evaluated along $y=0$ over
$-3\leq x\leq3\ \mathrm{fm}$.
The lower comparison panels display the signed
difference~\eqref{eq:gubser_normalized_deviation}.
The tables report the maximum absolute value of this
difference over all three proper-time slices, as in
Eq.~\eqref{eq:gubser_numerical_maximum_error}.

\begin{figure*}[!t]
\centering
\begin{minipage}[t]{0.45\textwidth}
\centering
\includegraphics[width=\linewidth]{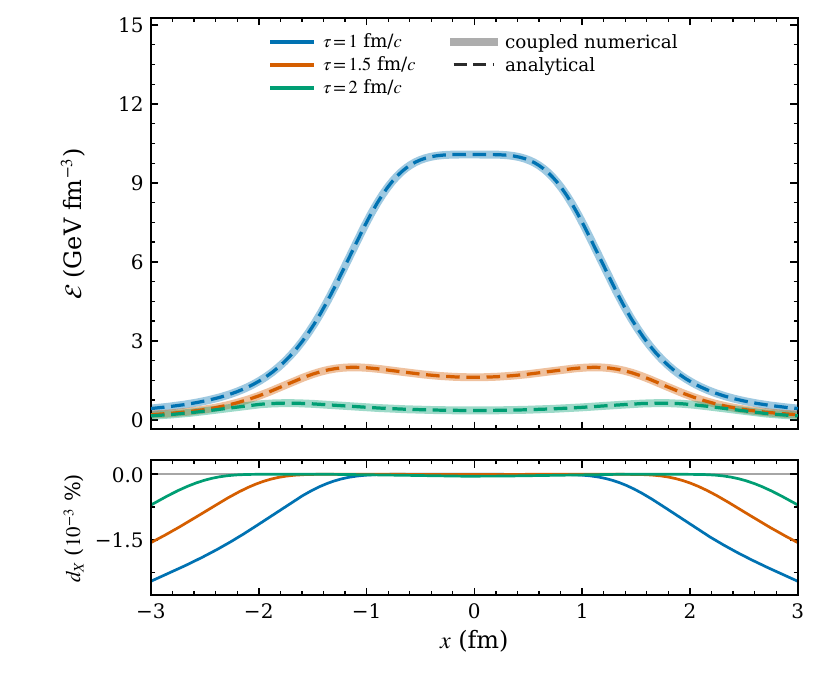}
\par\vspace{4pt}{\normalsize (a)}
\end{minipage}
\hfill
\begin{minipage}[t]{0.45\textwidth}
\centering
\includegraphics[width=\linewidth]{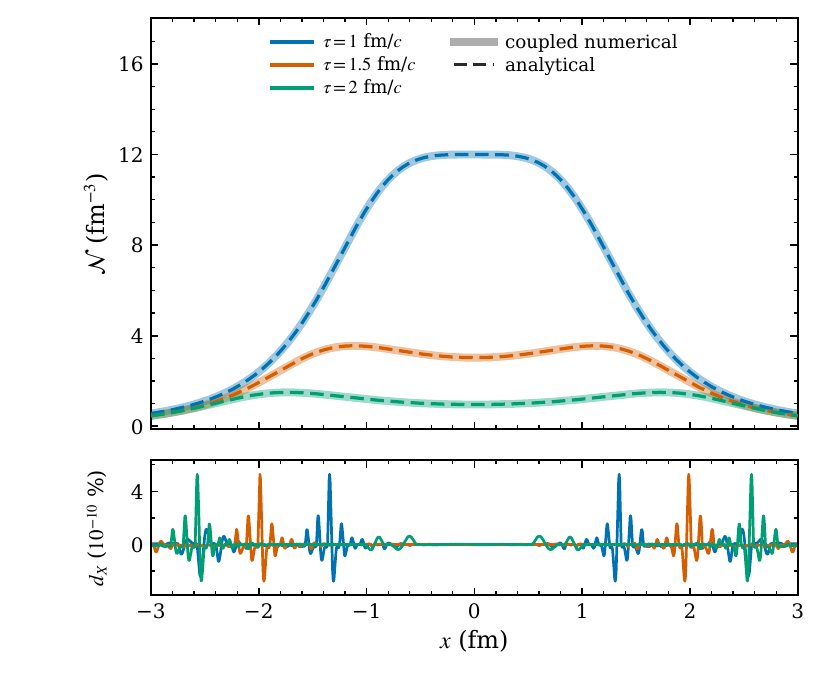}
\par\vspace{4pt}{\normalsize (b)}
\end{minipage}
\par\vspace{6pt}
\caption{Analytical and numerical profiles in conformal
Gubser flow for initialization~A: (a) energy density
$\mathcal E$ and (b) number density $\mathcal N$. The
three colors identify $\tau=1.0$, $1.5$, and
$2.0\ \mathrm{fm}/c$. Dashed curves show the recursive
closed analytical approximation for $\delta_\chi=10^{-3}$
and thick translucent solid curves the coupled numerical
solution. The lower part of each panel shows the signed
normalized difference $d_X$ of
Eq.~\eqref{eq:gubser_normalized_deviation}. The profiles
are evaluated along $y=0$.}
\label{fig:gubser_results_profiles}
\end{figure*}

\paragraph{Energy and number densities.}

Figure~\ref{fig:gubser_results_profiles}(a) shows the
transverse energy-density profiles. At
$\tau=1.0\ \mathrm{fm}/c$, the maximum occurs
at the transverse origin. At later times,
the distributions develop two symmetric maxima
at nonzero transverse positions.

The recursive analytical approximation reproduces
this evolution, including the changing radial
structure and the decrease of the energy density
toward the outer region. The maximum normalized
discrepancy is $0.0024\%$ over the three
proper-time slices.

The number density shown in
Fig.~\ref{fig:gubser_results_profiles}(b)
is reproduced with a maximum normalized discrepancy
of approximately $5.3\times10^{-10}\%$. This difference
reflects the numerical integration and interpolation of
the conserved number density, which is known exactly.
Its radial structure follows from
\begin{equation}
\hat{\mathcal N}(\rho)
=
\hat{\mathcal N}_0
\operatorname{sech}^2\rho
\end{equation}
and the coordinate transformation
$\rho(\tau,r)$.

The surface $\rho=0$ intersects a
constant-$\tau$ slice at
\begin{equation}
r=\sqrt{\tau^2-q^{-2}},
\qquad \tau\geq q^{-1}.
\label{eq:gubser_results_rho_zero}
\end{equation}

Consequently, the density maxima at
$\tau=1.5$ and $2.0\ \mathrm{fm}/c$
occur near $|x|=1.12$ and
$1.73\ \mathrm{fm}$, respectively.
These features follow from the exact number-density
profile and the coordinate transformation from the
$\rho=0$ hypersurface to a constant-$\tau$ slice.

\begin{figure}[!t]
\centering
\includegraphics[width=\columnwidth]{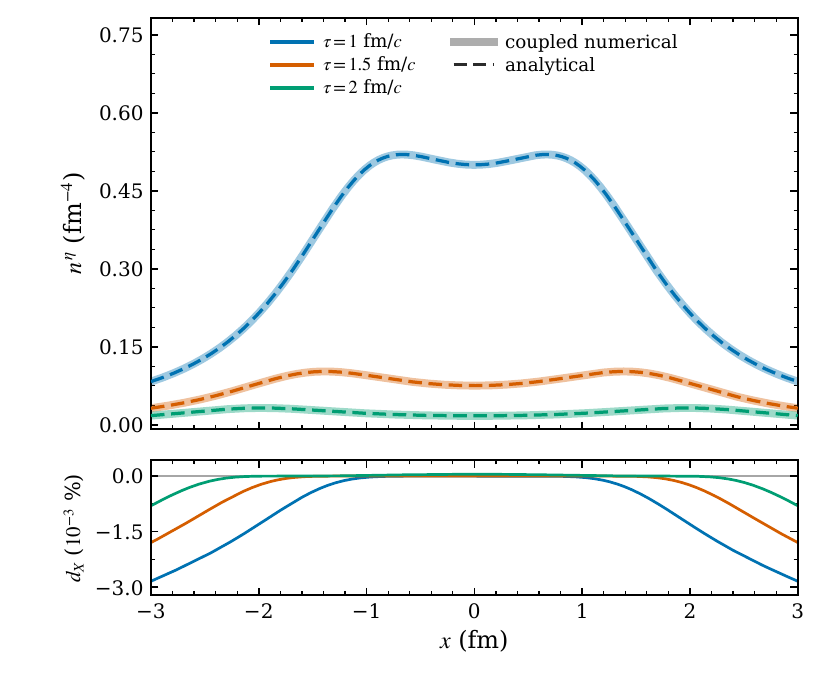}
\caption{Auxiliary longitudinal diffusion current $n^\eta$ in
conformal Gubser flow along $y=0$. Colors, line styles, and the
lower panel are as in Fig.~\ref{fig:gubser_results_profiles}.}
\label{fig:gubser_results_diffusion}
\end{figure}

\paragraph{Auxiliary longitudinal diffusion.}

Figure~\ref{fig:gubser_results_diffusion}
displays the longitudinal diffusion component
initialized at $\hat n_0^\eta=0.5$.
The reconstructed Milne amplitude decreases
between the plotted proper times, while
the recursive analytical propagator closely
follows the numerical solution driven by the coupled
temperature. The difference is zero on the initial
hypersurface and accumulates along the subsequent
propagation in either direction in $\rho$. The maximum
normalized discrepancy is $0.0028\%$.

\begin{figure*}[!t]
\centering
\begin{minipage}[t]{0.45\textwidth}
\centering
\includegraphics[width=\linewidth]{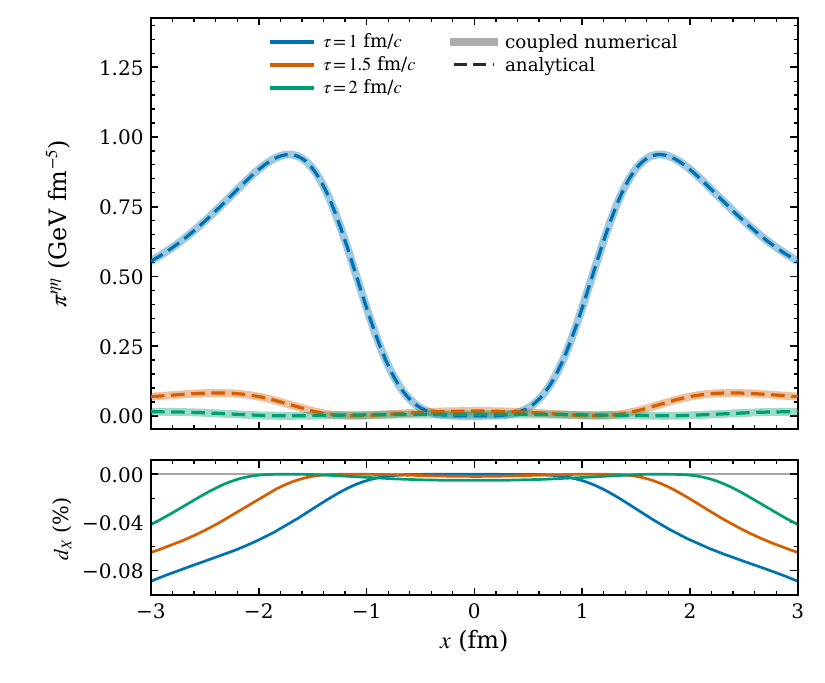}
\par\vspace{4pt}{\normalsize (a)}
\end{minipage}
\hfill
\begin{minipage}[t]{0.45\textwidth}
\centering
\includegraphics[width=\linewidth]{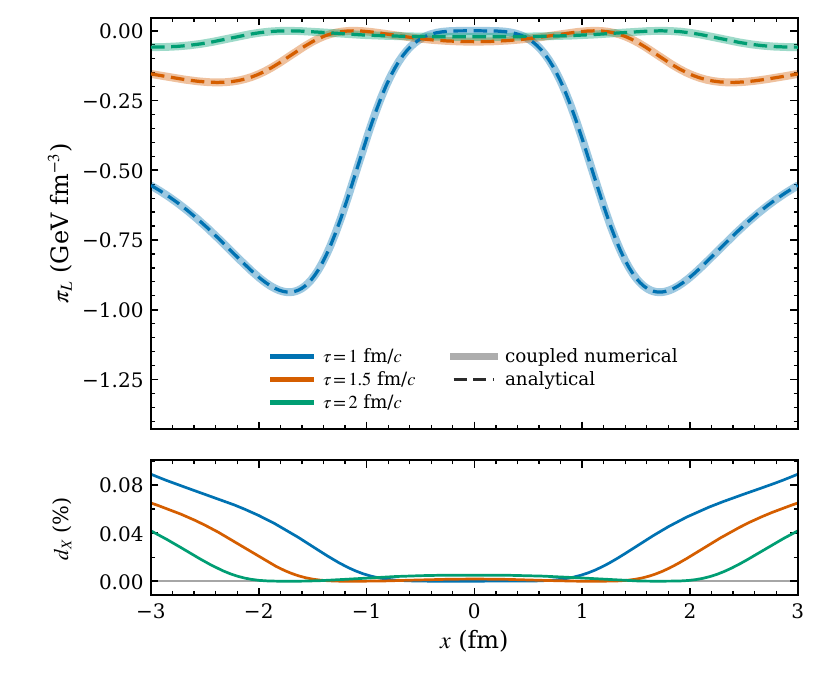}
\par\vspace{4pt}{\normalsize (b)}
\end{minipage}
\par\vspace{8pt}
\begin{minipage}[t]{0.45\textwidth}
\centering
\includegraphics[width=\linewidth]{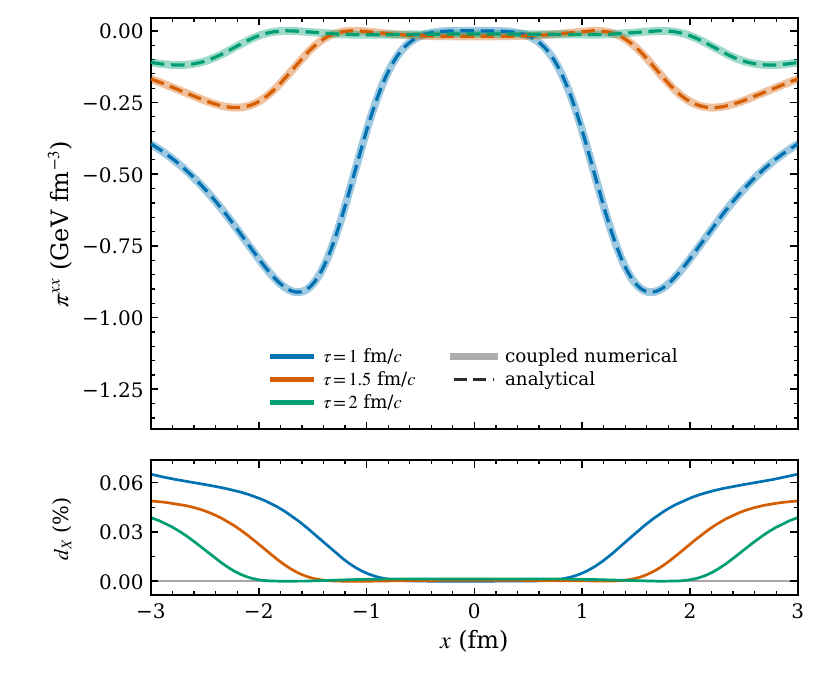}
\par\vspace{4pt}{\normalsize (c)}
\end{minipage}
\hfill
\begin{minipage}[t]{0.45\textwidth}
\centering
\includegraphics[width=\linewidth]{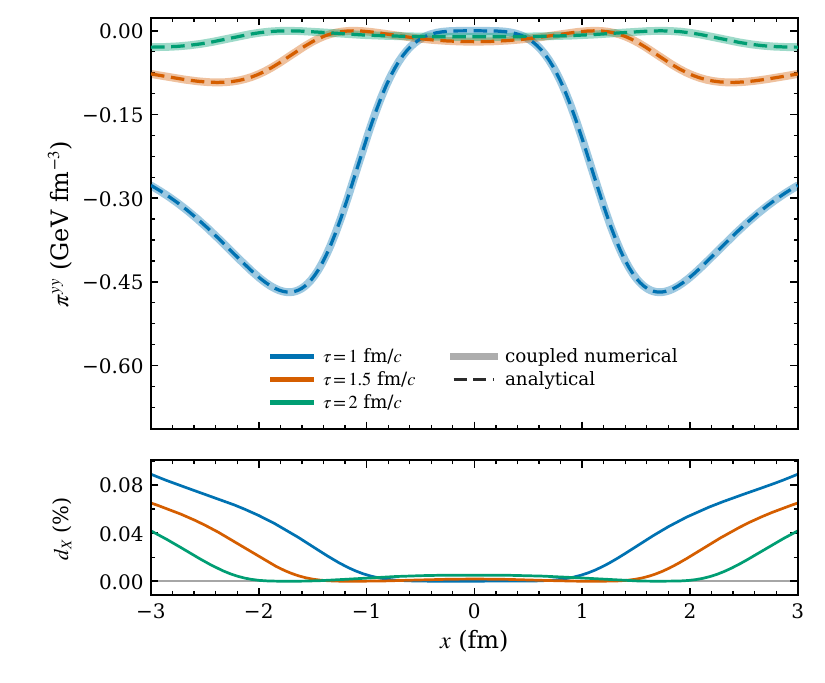}
\par\vspace{4pt}{\normalsize (d)}
\end{minipage}
\par\vspace{6pt}
\caption{Longitudinal and transverse shear-stress profiles in conformal Gubser flow along $y=0$: (a) contravariant Milne component $\pi^{\eta\eta}$, (b) longitudinal shear scalar $\pi_L=-\tau^2\pi^{\eta\eta}$, (c) $\pi^{xx}$, and (d) $\pi^{yy}$. Colors, line styles, and lower panels are as in Fig.~\ref{fig:gubser_results_profiles}.}
\label{fig:gubser_results_shear}
\end{figure*}

\paragraph{Longitudinal shear stress.}

Figure~\ref{fig:gubser_results_shear}(a)
presents the independent contravariant
Milne component $\pi^{\eta\eta}$.
The profiles are symmetric about the
transverse origin and vanish where
$\rho(\tau,|x|)=0$, consistently with
the initial condition
$\hat\pi^{\eta\eta}(0)=0$.

For the two later time slices,
the corresponding nodes occur near
$|x|=1.12$ and $1.73\ \mathrm{fm}$.
The maximum normalized discrepancy is
$0.089\%$, attained at
$\tau=1.0\ \mathrm{fm}/c$ near the
outer boundary of the displayed domain.

For comparison in pressure units, we use the
longitudinal shear scalar $\pi_L$ defined in
Eq.~\eqref{eq:gubser_numerical_longitudinal_shear}.
With the $(+,-,-,-)$ metric convention,
$\pi_L=\pi^\eta{}_\eta$, and the longitudinal effective
pressure in the local rest frame is $P_L=P_0-\pi_L$
[Eq.~\eqref{eq:gubser_numerical_effective_pressures}].

The corresponding profiles are shown in
Fig.~\ref{fig:gubser_results_shear}(b).
For the present initial conditions,
$\pi_L$ is nonpositive and vanishes
on the $\rho=0$ hypersurface.
For $\rho<0$, which for $\tau\geq q^{-1}$ corresponds to
$r>\sqrt{\tau^2-q^{-2}}$, the sign of $\hat\pi^{\eta\eta}$ is
opposite to that of the Navier--Stokes response defined
in Eq.~\eqref{eq:gubser_NS_value},
$\hat\pi^{\eta\eta}_{\mathrm{NS}}=2\hat\eta\hat\sigma^{\eta\eta}
=\tfrac43\hat\eta\tanh\rho$.
This branch is obtained by integrating the relaxation
equation from $\rho_0=0$ toward decreasing $\rho$.
The relaxation term amplifies deviations during
backward evolution, and the transient response to
the initial data drives the solution away from its
first-order constitutive value.

Multiplication by $-\tau^2$ reverses the sign of
$d_X$ at fixed proper time while preserving its
magnitude. The maximum discrepancy for $\pi_L$
therefore remains $0.089\%$.

\paragraph{Reconstruction of the shear-stress tensor.}

Although only $\hat\pi^{\eta\eta}$ is
evolved independently, the remaining
Milne components can be reconstructed
using the Gubser velocity field and the
symmetry, transversality, and tracelessness
conditions.

For compactness, we introduce
\begin{equation}
\mathcal A(\tau,r)
\equiv
\frac{\hbar c}{\tau^4}
\hat\pi^{\eta\eta}(\rho(\tau,r)).
\label{eq:gubser_results_shear_amplitude}
\end{equation}

With the radial velocity $v_r=\tanh\kappa$ of
Eq.~\eqref{eq:gubser_radial_velocity}, the Lorentz factor is
$\gamma_r^2=1/(1-v_r^2)=\cosh^2\kappa$.

Defining the transverse radial unit vector
$\hat r^i=(x/r,y/r)$, the spatial Cartesian
components take the compact form
\begin{equation}
\pi^{ij}
=
-\frac{\mathcal A}{2}
\left[
\delta^{ij}
+
(\gamma_r^2-1)\hat r^i\hat r^j
\right],
\qquad i,j\in\{x,y\}.
\label{eq:gubser_results_tensor_general}
\end{equation}

The corresponding temporal components are
\begin{equation}
\begin{aligned}
\pi^{\tau i}
&=
-\frac{\mathcal A}{2}
\gamma_r^2v_r\hat r^i,
\\
\pi^{\tau\tau}
&=
-\frac{\mathcal A}{2}
(\gamma_r^2-1),
\end{aligned}
\label{eq:gubser_results_tensor_temporal}
\end{equation}
with $\pi^{\tau\eta}=\pi^{i\eta}=0$
and $\pi^{\eta\eta}=\mathcal A/\tau^2$.

These expressions satisfy
\begin{equation}
u_\mu\pi^{\mu\nu}=0,
\qquad
\pi^\mu{}_\mu=0.
\label{eq:gubser_results_tensor_constraints}
\end{equation}

Although $\hat r^i$ is undefined
exactly at $r=0$, the complete
tensor expressions have regular
limits because $v_r$ vanishes there.

\begin{figure}[!t]
\centering
\includegraphics[width=\columnwidth]{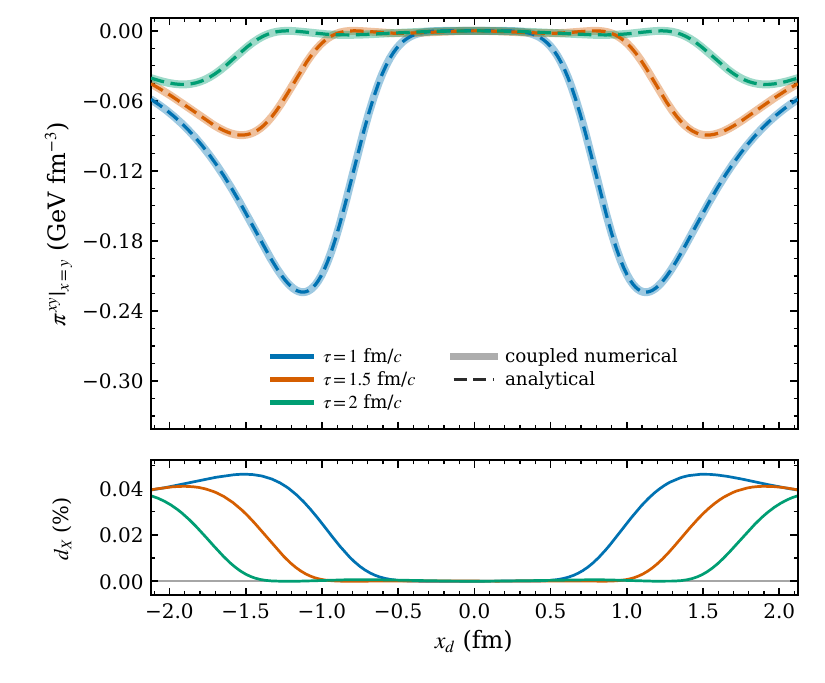}
\caption{Off-diagonal shear-stress component $\pi^{xy}$ in
conformal Gubser flow along the diagonal $x=y=x_d$, for which
$r=\sqrt{2}|x_d|$. Colors, line styles, and the lower panel are
as in Fig.~\ref{fig:gubser_results_profiles}.}
\label{fig:gubser_results_pixy}
\end{figure}

\paragraph{Transverse shear-stress components.}

Along the $y=0$ axis, the general
reconstruction gives
\begin{equation}
\begin{aligned}
\pi^{xx}
&=
-\frac{\mathcal A}{2}\gamma_r^2,
\\
\pi^{yy}
&=
-\frac{\mathcal A}{2}.
\end{aligned}
\label{eq:gubser_results_transverse_reconstruction}
\end{equation}

These components coincide at the
transverse origin, where $v_r=0$,
but differ at nonzero radius because
the $x$ direction is radial whereas
the $y$ direction is azimuthal.
Figures~\ref{fig:gubser_results_shear}(c)
and (d)
display the corresponding profiles.
The maximum normalized discrepancies
are $0.065\%$ and $0.089\%$,
respectively.

For the off-diagonal component,
we consider the diagonal section
$x=y=x_d$, where
$r=\sqrt{2}|x_d|$.

Equation~\eqref{eq:gubser_results_tensor_general}
then yields
\begin{equation}
\left.\pi^{xy}\right|_{x=y}
=
-\frac{\mathcal A}{4}
(\gamma_r^2-1).
\label{eq:gubser_results_pi_xy_reconstruction}
\end{equation}

This component vanishes at the
transverse origin and reflects
the anisotropy of the Cartesian
tensor components generated
by the radial flow.
Figure~\ref{fig:gubser_results_pixy}
shows the corresponding profile.
The plotted diagonal coordinate
satisfies $|x_d|\leq3/\sqrt{2}\ \mathrm{fm}$,
giving the same maximum radial distance
$r=3\ \mathrm{fm}$ as the other profiles.

The maximum normalized discrepancy
is $0.046\%$.

\paragraph{Accuracy and physical scope.}

Table~\ref{tab:gubser_results_errors} summarizes
the maximum amplitude-normalized discrepancies
between the recursive analytical approximation
and the fully coupled numerical solution over
the three proper-time slices.

The largest discrepancy among the quantities in the
table occurs in the shear-stress sector, at
$\tau=1.0\ \mathrm{fm}/c$ and $|x|=3\ \mathrm{fm}$.
All tabulated quantities agree within $0.09\%$ under
the adopted normalization at the benchmark threshold.
This accuracy refers to the amplitude of each
transverse profile. The signed differences in the
lower panels provide complementary information
about their spatial variation.

To quantify the dependence on the interval threshold,
we repeat the recursive propagation for $\delta_\chi$
between $10^{-1}$ and $10^{-4}$.
Table~\ref{tab:gubser_convergence} reports the actual
numbers of intervals used by each construction and
the maximum discrepancies on the same sampled
profiles. In the finer intervals, decreasing
$\delta_\chi$ by a factor of ten decreases the energy-
and shear-stress discrepancies by approximately one
order of magnitude. This behavior is consistent with
first-order global convergence for the regular coupled
evolution on the selected domain. Already at
$\delta_\chi=10^{-1}$, the energy discrepancy is
approximately $0.21\%$. For the closed approximation,
$\delta_\chi=10^{-2}$ gives a shear-stress discrepancy
below $1\%$.

The semi-analytical variant retains the exterior shear
relaxation exponential and evaluates the energy source
by quadrature. At $\delta_\chi=10^{-3}$ it reduces the
energy and shear-stress discrepancies to $0.00089\%$
and $0.037\%$, respectively, improving them by factors
of approximately $2.7$ and $2.4$. Both constructions
exhibit first-order convergence over the finer
thresholds. As discussed in
Secs.~\ref{subsec:gubser_shear_solution}
and~\ref{subsec:gubser_energy_solution}, the local
thermodynamic approximation introduces a first-order
global error, even when the exterior exponential is
retained. The expansion of that exponential can also
contribute at this order.

\begin{table}[!t]
\caption{Maximum fixed-time amplitude-normalized
discrepancies between the recursive analytical
and coupled numerical Gubser solutions for initialization~A
with $\delta_\chi=10^{-3}$, maximized over the three
proper-time slices.}
\label{tab:gubser_results_errors}
\begin{ruledtabular}
\begin{tabular}{lc}
Field $X$ & $\max_\tau\epsilon_X(\tau)$ \\
\hline
$\mathcal E$ & $0.0024\%$ \\
$\mathcal N$ & $<10^{-8}\%$ \\
$T$ & $0.052\%$ \\
$n^\eta$ & $0.0028\%$ \\
$\pi^{\eta\eta}$ & $0.089\%$ \\
$\pi_L$ & $0.089\%$ \\
$\pi^{xx}$ & $0.065\%$ \\
$\pi^{yy}$ & $0.089\%$ \\
$\left.\pi^{xy}\right|_{x=y}$ & $0.046\%$ \\
$P_\perp$ & $0.010\%$ \\
\end{tabular}
\end{ruledtabular}
\end{table}

\begin{table}[!t]
\caption{Maximum amplitude-normalized discrepancies (in percent) for the closed analytical (an) and semi-analytical (sa) constructions, for initialization~A. The entry $M_{\rm an}/M_{\rm sa}$ gives the actual interval counts of the two propagations from $\rho=0$ to the endpoints $\rho_{\min}\simeq-2.20935$ and $\rho_{\max}=\ln 2$.}
\label{tab:gubser_convergence}
\setlength{\tabcolsep}{2pt}
\begin{ruledtabular}
\begin{tabular}{lccccc}
$\delta_\chi$ & $M_{\rm an}/M_{\rm sa}$ &
$\epsilon_{\mathcal E}^{\mathrm{an}}$ &
$\epsilon_{\pi^{\eta\eta}}^{\mathrm{an}}$ &
$\epsilon_{\mathcal E}^{\mathrm{sa}}$ &
$\epsilon_{\pi^{\eta\eta}}^{\mathrm{sa}}$ \\
\hline
$10^{-1}$ & $36/36$ & $0.21$ & $7.4$ & $0.088$ & $3.5$ \\
$10^{-2}$ & $355/355$ & $0.024$ & $0.87$ & $0.0089$ & $0.36$ \\
$10^{-3}$ & $3545/3545$ & $0.0024$ & $0.089$ & $0.00089$ & $0.037$ \\
$10^{-4}$ & $35451/35452$ & $0.00025$ & $0.0089$ & $0.000089$ & $0.0037$ \\
\end{tabular}
\end{ruledtabular}
\end{table}

Nevertheless, numerical agreement with the
reduced hydrodynamic equations does not
necessarily imply that the corresponding
solutions remain within a controlled
near-equilibrium regime throughout the
investigated domain.
To examine the physical significance of
dissipative corrections, we consider the
effective principal pressures in the
local rest frame, defined in
Eq.~\eqref{eq:gubser_numerical_effective_pressures}.

For conformal Gubser flow, the two
transverse principal pressures are equal,
while the shear-stress contribution
redistributes the pressure between
the longitudinal and transverse directions,
preserving their average,
$(2P_\perp+P_L)/3=P_0$.

\begin{figure}[!t]
\centering
\includegraphics[width=\columnwidth]
{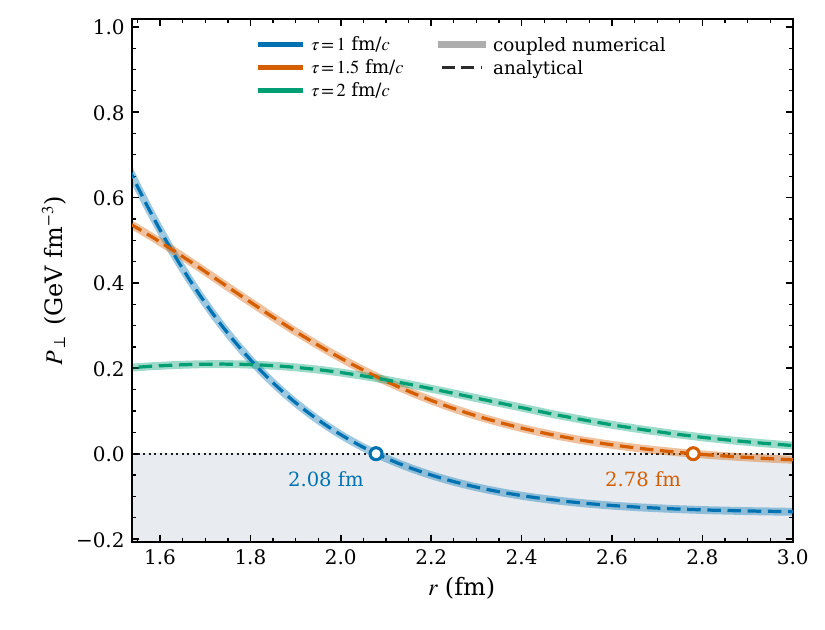}
\caption{
Enlarged profiles of $P_\perp$ in the outer transverse
region at three proper
times. Dashed curves show the recursive
analytical approximation; thick translucent solid
curves show the coupled numerical solution.
The dotted horizontal line marks $P_\perp=0$ and open
circles the sign changes of the coupled solution; in the
shaded band $P_\perp<0$ and, equivalently, $P_L>\mathcal E$.}
\label{fig:gubser_results_Pperp}
\end{figure}

Figure~\ref{fig:gubser_results_Pperp}
presents an enlarged view of the transverse
effective pressure $P_\perp$.
The recursive analytical approximation
reproduces the coupled numerical profiles
with a maximum amplitude-normalized
discrepancy of approximately $0.010\%$.

For $\tau=1.0\ \mathrm{fm}/c$, the transverse
effective pressure becomes negative beyond
$r\simeq2.08\ \mathrm{fm}$. At
$\tau=1.5\ \mathrm{fm}/c$, the corresponding
transition occurs near $r\simeq2.78\ \mathrm{fm}$,
whereas the profile at
$\tau=2.0\ \mathrm{fm}/c$ remains positive
within the investigated radial domain.
The effect of the normalization is particularly evident
near these crossings. For example, at $\tau=1.0\ \mathrm{fm}/c$
and the sampled radius $r\simeq2.0769\ \mathrm{fm}$,
the coupled and analytical transverse pressures are
approximately $4.71\times10^{-4}$ and $6.99\times10^{-4}$
in $\mathrm{GeV/fm^3}$, respectively. Their difference
corresponds to a local relative deviation of about
$48.5\%$ and a profile-normalized difference
$d_{P_\perp}\simeq0.00679\%$. Near a pressure zero,
the value of the local relative deviation is highly
sensitive to the denominator. The position of the
zero crossing is an additional diagnostic of the local
pressure behavior.

This behavior reflects the strong pressure
anisotropy generated by the shear-stress
correction. Large pressure anisotropies in
expanding relativistic systems have also
motivated anisotropic hydrodynamic formulations
\cite{Florkowski2011}. For the present configuration,
the longitudinal effective pressure remains
positive, while the transverse pressure
decreases and eventually becomes negative
in the outer region.

The relative magnitude of these dissipative
effects is characterized by the dimensionless
ratio $R_\pi$, defined in
Eq.~\eqref{eq:gubser_numerical_shear_ratio}.
The coupled numerical solution gives
$R_\pi\simeq0.981$ at
$\tau=1.0\ \mathrm{fm}/c$ and
$r=3.0\ \mathrm{fm}$, indicating that the
longitudinal shear-stress correction is
comparable in magnitude to the equilibrium
enthalpy density.

For the present configuration, where
$\mathcal A>0$ in the relevant outer region,
the conformal equation of state implies
\begin{equation}
P_\perp=P_0(1-2R_\pi).
\label{eq:gubser_results_Pperp_Rpi}
\end{equation}

Consequently, negative transverse pressure
appears when $R_\pi>1/2$ in this region.
However, this threshold should not be
interpreted as a sharp boundary separating
physically valid and invalid hydrodynamic
solutions.

The sign change of $P_\perp$ nevertheless has a
sharper meaning. Since the shear stress is traceless,
$2P_\perp+P_L=\mathcal E$, so that $P_\perp<0$ is equivalent
to $P_L>\mathcal E$: wherever the transverse pressure is
negative, the longitudinal pressure exceeds the energy
density and the dominant energy condition
\cite{HawkingEllis1973}, which for the type-I energy-momentum tensor in the
local rest frame requires $\mathcal E\geq0$ and
$\mathcal E\geq|P_i|$ for each principal pressure
$P_i$, is violated.
At $\tau=1.0\ \mathrm{fm}/c$ and $r=3.0\ \mathrm{fm}$,
$P_L=P_0(1+4R_\pi)\simeq1.64\,\mathcal E$. Constraints on
the far-from-equilibrium regime of second-order
theories, including conditions required by nonlinear
causality, are discussed in Ref.~\cite{Bemfica2021}.

Positive effective pressures alone do not
guarantee the applicability of a
near-equilibrium hydrodynamic description
\cite{Romatschke2019}. Significant
deviations from equilibrium may already
occur before the transverse pressure
vanishes. A more complete assessment
requires examining both the relative
magnitude of dissipative stresses and
the relevant Knudsen numbers associated
with microscopic relaxation and
macroscopic expansion.

The appearance of negative transverse
pressure therefore does not invalidate
the analytical--numerical agreement.
Instead, it identifies regions where
the dissipative corrections become
large enough that the applicability
of the near-equilibrium hydrodynamic
truncation is no longer assured.

\paragraph{Initialization on an early hypersurface.}

\begin{figure}[!t]
\centering
\includegraphics[width=\columnwidth]{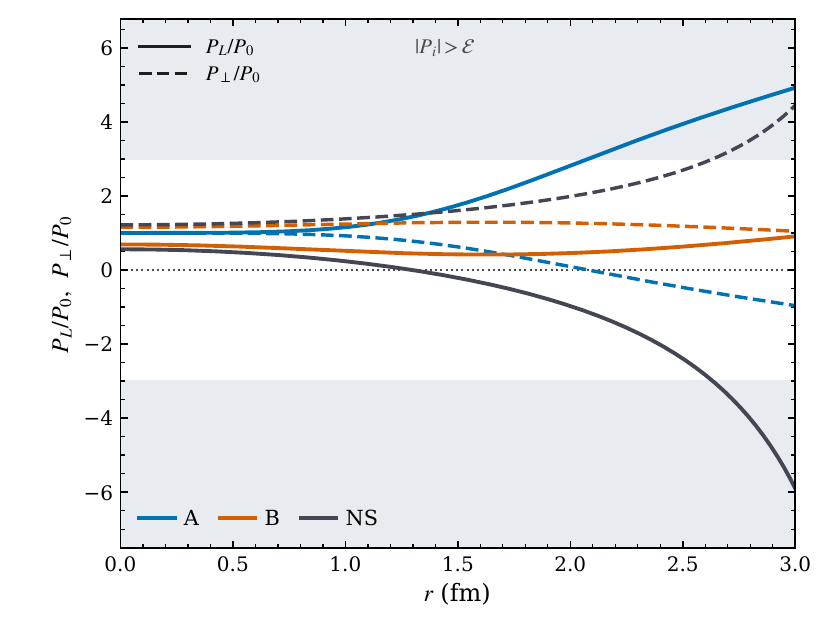}
\caption{Effective pressures in units of the equilibrium
pressure, $P_L/P_0$ (solid) and $P_\perp/P_0$ (dashed), at
$\tau=1.0\ \mathrm{fm}/c$ from the coupled numerical solutions
for initialization~A (vanishing shear stress at $\rho_0=0$,
integrated in both directions), initialization~B (vanishing
shear stress at $\rho_0=-2.3$, integrated forward), and the
Navier--Stokes start at $\rho_0=-2.3$. The shaded bands correspond to
$|P_i/P_0|>3$, where a principal-pressure ratio
violates the dominant energy condition.}
\label{fig:gubser_pressures_AB}
\end{figure}

The large shear stress of the outer region is tied to the
initialization. Figure~\ref{fig:gubser_pressures_AB} compares,
at $\tau=1.0\ \mathrm{fm}/c$, the effective pressures of
initialization~A with those of initialization~B
[Eq.~\eqref{eq:gubser_numerical_initialization_B}] and of its
Navier--Stokes variant, and
Table~\ref{tab:gubser_initializations} collects the extreme
values over the three proper-time slices. For
initialization~B, the shear stress has the sign
of the first-order response for $\rho_0<\rho<0$.
On the sampled profiles, the signed ratio
$\mathcal A/(\mathcal E+P_0)$ ranges approximately
from $-0.146$ to $0.013$, and the extrema of the
pressure ratios are given in the table.
In particular, the minimum of $P_L/P_0$ is about
$0.416$ and the maximum of $P_\perp/P_0$ is about
$1.292$. The largest anisotropy within the sampled
range is reached at $\rho\simeq-1.1$, and
$\hat\pi^{\eta\eta}$ changes sign at $\rho\simeq0.604$.
All effective pressures are positive and the dominant
energy condition holds over the range examined.

The Navier--Stokes start with the same matched
thermodynamic state at $\rho=0$ leads to larger
pressure anisotropies. On the early hypersurface the
low temperature results in a large first-order
shear stress relative to the energy density,
$\hat\pi^{\eta\eta}_{\mathrm{NS}}/\hat{\mathcal E}\simeq-3.0$
at $\rho_0$ for the state that reproduces the same
$\hat{\mathcal E}(0)$. The subsequent evolution retains a large
anisotropy. The longitudinal pressure becomes negative beyond
$r\simeq1.3\ \mathrm{fm}$ at $\tau=1.0\ \mathrm{fm}/c$ and
reaches a minimum of approximately $-5.9\,P_0$.
For initialization~B, the maximum
inverse Reynolds measure on the sampled profiles is
$R_\pi\simeq0.146$. The rescaled expansion Knudsen
number $\hat\tau_\pi|\hat\theta|$ is approximately
$5.13$ at $\rho_0$ for B, where $\hat T\simeq0.382$.
Thus, the small shear correction on the sampled
profiles and the regular forward integration are
advantageous for numerical benchmarking. A controlled
near-equilibrium expansion would additionally require
small gradient measures.

\begin{figure*}[!t]
\centering
\begin{minipage}[t]{0.45\textwidth}
\centering
\includegraphics[width=\linewidth]{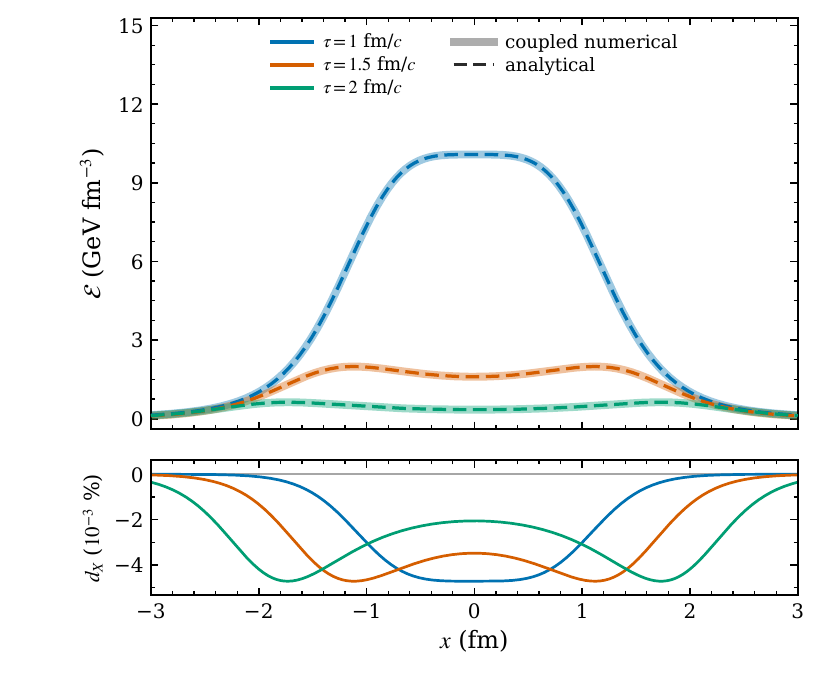}
\par\vspace{4pt}{\normalsize (a)}
\end{minipage}
\hfill
\begin{minipage}[t]{0.45\textwidth}
\centering
\includegraphics[width=\linewidth]{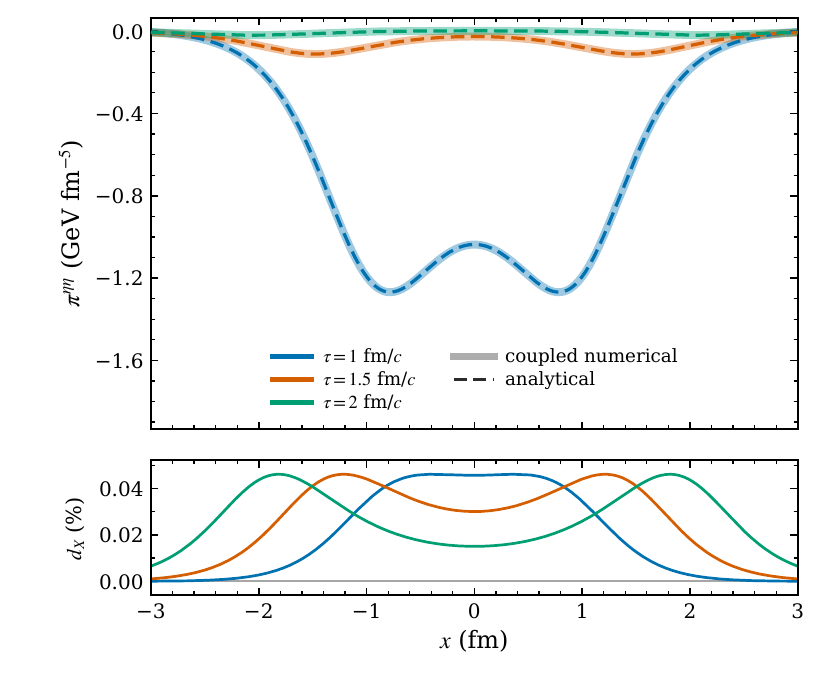}
\par\vspace{4pt}{\normalsize (b)}
\end{minipage}
\par\vspace{6pt}
\caption{Analytical and numerical profiles in conformal Gubser
flow for initialization~B
[Eq.~\eqref{eq:gubser_numerical_initialization_B}]: (a) energy
density $\mathcal E$ and (b) shear-stress component
$\pi^{\eta\eta}$ along $y=0$. Colors, line styles, and lower
panels are as in Fig.~\ref{fig:gubser_results_profiles}; the
recursive propagation proceeds forward from $\rho_0=-2.3$ with
$\delta_\chi=10^{-3}$.}
\label{fig:gubser_B_profiles}
\end{figure*}

The recursive construction applies to initialization~B
without modification. Figure~\ref{fig:gubser_B_profiles} shows
the energy density and the shear stress, and
Table~\ref{tab:gubser_B_convergence} the dependence of the
discrepancies on the interval threshold. For
$\delta_\chi=10^{-3}$ the maximum normalized discrepancies are
$0.0047\%$ for the energy density and $0.046\%$ for
$\pi^{\eta\eta}$ in the closed construction. The
semi-analytical variant gives $0.0012\%$ and $0.0034\%$,
respectively. Both constructions again display
approximately linear error reduction in the finer
thresholds. The improvement in the shear-stress
accuracy for B demonstrates the benefit of retaining
the exterior exponential. At $\tau=1.0\ \mathrm{fm}/c$,
the small discrepancies near the radial boundary are
also consistent with the short propagation from the
common initial hypersurface at $\rho_0=-2.3$.

\begin{table}[!t]
\caption{Extreme values of the signed ratio
$\mathcal A/(\mathcal E+P_0)$ and of the effective pressures
over the three proper-time slices and $|x|\leq3\ \mathrm{fm}$,
from the coupled numerical solutions for initialization~A,
initialization~B, and the Navier--Stokes start at
$\rho_0=-2.3$ (NS).}
\label{tab:gubser_initializations}
\setlength{\tabcolsep}{3pt}
\begin{ruledtabular}
\begin{tabular}{lcccccc}
 & \multicolumn{2}{c}{$\mathcal A/(\mathcal E+P_0)$} &
\multicolumn{2}{c}{$P_L/P_0$} &
\multicolumn{2}{c}{$P_\perp/P_0$} \\
 & min & max & min & max & min & max \\
\hline
$\mathrm{A}$ & $0.000$ & $0.981$ & $1.00$ & $4.93$ & $-0.96$ & $1.00$ \\
$\mathrm{B}$ & $-0.146$ & $0.013$ & $0.42$ & $1.05$ & $0.97$ & $1.29$ \\
$\mathrm{NS}$ & $-1.726$ & $-0.002$ & $-5.90$ & $0.99$ & $1.00$ & $4.45$ \\
\end{tabular}
\end{ruledtabular}
\end{table}

\begin{table}[!t]
\caption{Same as Table~\ref{tab:gubser_convergence} for initialization~B. The interval counts refer to the forward propagation from $\rho_0=-2.3$ to $\rho_{\max}=\ln 2$.}
\label{tab:gubser_B_convergence}
\setlength{\tabcolsep}{2pt}
\begin{ruledtabular}
\begin{tabular}{lccccc}
$\delta_\chi$ & $M_{\rm an}/M_{\rm sa}$ &
$\epsilon_{\mathcal E}^{\mathrm{an}}$ &
$\epsilon_{\pi^{\eta\eta}}^{\mathrm{an}}$ &
$\epsilon_{\mathcal E}^{\mathrm{sa}}$ &
$\epsilon_{\pi^{\eta\eta}}^{\mathrm{sa}}$ \\
\hline
$10^{-1}$ & $30/31$ & $0.44$ & $4.7$ & $0.14$ & $0.46$ \\
$10^{-2}$ & $302/302$ & $0.047$ & $0.46$ & $0.013$ & $0.035$ \\
$10^{-3}$ & $3020/3020$ & $0.0047$ & $0.046$ & $0.0012$ & $0.0034$ \\
$10^{-4}$ & $30193/30193$ & $0.00047$ & $0.0046$ & $0.00012$ & $0.00034$ \\
\end{tabular}
\end{ruledtabular}
\end{table}

The backward branch of initialization~A has a finite
radial extent. To estimate it, we introduce the ratio
$\xi=\hat\pi^{\eta\eta}/\hat{\mathcal E}$.
Equations~\eqref{eq:sys_E}, \eqref{eq:sys_pi},
\eqref{eq:sys_N}, and \eqref{eq:sys_T} give
\begin{equation}
\begin{aligned}
\frac{d\ln\hat T}{d\rho}
&=\left(\xi-\frac23\right)\tanh\rho,\\
\frac{d\xi}{d\rho}
&=-\frac{\hat T}{5\bar\eta}\xi
+\left(\frac{16}{45}+\frac{10}{21}\xi-\xi^2\right)
\tanh\rho.
\end{aligned}
\label{eq:gubser_results_reduced_Tx}
\end{equation}
For $\rho<0$, the backward growth of $\xi$ raises the
temperature once $\xi>2/3$, the same threshold at which
$P_\perp$ becomes negative. On the divergent branch,
the leading balance of these equations gives
\begin{equation}
\hat T\sim\frac{10\bar\eta}{\rho-\rho_c},
\qquad
\xi\sim\frac{1}{|\tanh\rho_c|(\rho-\rho_c)}.
\label{eq:gubser_results_singularity}
\end{equation}
Numerically integrating the reduced pair and extrapolating
$\rho-10\bar\eta/\hat T$ at the temperature thresholds
$10^4\hat T(0)$ and $10^6\hat T(0)$ yields
$\rho_c\simeq-3.6005$ for the benchmark parameters.
The corresponding estimates differ by less than $10^{-8}$
in $\rho$. By Eq.~\eqref{eq:gubser_numerical_coordinate_map},
the domain boundary lies at $r_c\simeq6.05$, $7.49$, and
$8.73\ \mathrm{fm}$ for $\tau=1.0$, $1.5$, and
$2.0\ \mathrm{fm}/c$, respectively. The displayed profiles
are confined to $|x|\leq3\ \mathrm{fm}$, reaching only
$\rho\simeq-2.21$ at their outermost de Sitter point.
The cutoff concerns the backward continuation of A for the
chosen thermodynamic closure and parameters. The forward
evolution of B remains regular over the sampled range.

% ============================================================
% VII. USE AS A BENCHMARK FOR (3+1)-DIMENSIONAL CODES
% ============================================================

\section{Use as a benchmark for (3+1)-dimensional codes}
\label{sec:benchmark_protocol}

This section describes how the solutions are used to test a
numerical code, for instance a (3+1)-dimensional grid-based or
SPH implementation of second-order dissipative hydrodynamics
with baryon diffusion. In both tests the code must be run with
the equation of state and the transport coefficients of
Secs.~\ref{subsec:gamma_eos}
and~\ref{subsec:transport_coefficients}. In particular, the
temperature that enters $\tau_\pi$ and $\tau_n$ must be
evaluated as $T=P_0/\mathcal N$; for a code that reads the
equation of state from a table this amounts to supplying the
algebraic relations
\eqref{eq:gamma_eos}--\eqref{eq:enthalpy_density}.
Table~\ref{tab:benchmark_summary} lists the fields and the
second-order terms of
Eqs.~\eqref{eq:dnmr_bulk_general}--\eqref{eq:dnmr_diffusion_general}
that each test exercises.

\begin{table*}[!t]
\caption{Summary of the benchmark configurations. The
numerical solution of the reduced equations provides the
reference for each test. The last column identifies the
analytical constructions and their accuracy assessments.}
\label{tab:benchmark_summary}
\begin{ruledtabular}
\begin{tabular}{p{2.5cm}p{2.5cm}p{3.5cm}p{3.9cm}p{2.9cm}}
Test & Fields compared & Reduced equations &
Second-order coefficients probed & Analytical representation \\
\hline
Bjorken flow &
$\mathcal E$, $\mathcal N$, $\pi$, $\Pi$, $n^{\eta_s}$ &
Eqs.~\eqref{eq:Bjorken_final_E}, \eqref{eq:Bjorken_final_N}, \eqref{eq:Bjorken_final_pi}, \eqref{eq:Bjorken_final_Pi}, \eqref{eq:Bjorken_final_n} &
$\delta_{\pi\pi}$, $\tau_{\pi\pi}$, $\lambda_{\pi\Pi}$, $\delta_{\Pi\Pi}$, $\lambda_{\Pi\pi}$, $\delta_{nn}$, $\lambda_{nn}$ &
Sec.~\ref{sec:bjorken}, Tables~\ref{tab:bjorken_results_errors}
and~\ref{tab:bjorken_scan} \\
Gubser flow, initialization~A &
$\mathcal E$, $\mathcal N$, $u^\mu$, $\pi^{\mu\nu}$, $n^{\eta}$ &
Eqs.~\eqref{eq:sys_E}, \eqref{eq:sys_pi}, \eqref{eq:sys_N}, \eqref{eq:sys_n} &
$\delta_{\pi\pi}$, $\tau_{\pi\pi}$, $\delta_{nn}$, $\lambda_{nn}$ &
Sec.~\ref{sec:gubser}, Tables~\ref{tab:gubser_results_errors}
and~\ref{tab:gubser_convergence} \\
Gubser flow, initialization~B &
Same as A & Same as A & Same as A &
Sec.~\ref{sec:gubser}, Table~\ref{tab:gubser_B_convergence} \\
\end{tabular}
\end{ruledtabular}
\end{table*}

\subsection{Bjorken test}
\label{subsec:protocol_bjorken}

The code is initialized at $\tau_0$ with fields that are
uniform in the transverse plane and independent of $\eta_s$:
the flow $u^\mu=(1,0,0,0)$ in Milne coordinates ($v_z=z/t$ in
Cartesian coordinates), $\mathcal E_0$, $\mathcal N_0$,
$\Pi_0$, the shear-stress tensor
$\pi^{xx}=\pi^{yy}=\pi_0/2$,
$\pi^{\eta_s\eta_s}=-\pi_0/\tau_0^2$
[Eqs.~\eqref{eq:bjorken_shear_definition}
and~\eqref{eq:bjorken_shear_transverse}], and the diffusion
current $n^{\eta_s}_0$, with the other shear-stress and
diffusion components set to zero. The reflection-symmetric
configuration uses $n^{\eta_s}_0=0$, and the auxiliary
relaxation test uses the nonzero value in
Eq.~\eqref{eq:bjorken_numerical_diffusion_test}.
The quantities to be compared at later times are
$\mathcal E$, $\mathcal N$, $\pi=-\tau^2\pi^{\eta_s\eta_s}$,
$\Pi$, and $n^{\eta_s}$. Their reference values follow from
Eqs.~\eqref{eq:Bjorken_final_E}, \eqref{eq:Bjorken_final_N},
\eqref{eq:Bjorken_final_pi}, \eqref{eq:Bjorken_final_Pi}, and
\eqref{eq:Bjorken_final_n} or, within the accuracy quantified
in Tables~\ref{tab:bjorken_results_errors}
and~\ref{tab:bjorken_scan}, from the analytical
and semi-analytical expressions of Sec.~\ref{sec:bjorken}.

The test probes the combinations of transport coefficients
that appear in the reduced equations. Omitting individual
terms generally changes these combinations. Omitting the
$\tau_{\pi\pi}$ contribution, for
example, changes the coefficient $38/21$ of
Eq.~\eqref{eq:Bjorken_final_pi} to $4/3$, and omitting the
$\lambda_{nn}$ contribution changes $12/5$ to $2$ in
Eq.~\eqref{eq:Bjorken_final_n}. Because the diffusion current
enters with a raised index, the test also discriminates
between its contravariant and covariant components, which obey
different equations (Sec.~\ref{subsec:bjorken_equations}). The
exact result~\eqref{eq:N_exact} for the number density
provides a check that is independent of all dissipative
terms.

\subsection{Gubser test}
\label{subsec:protocol_gubser}

The procedure follows the established practice for
Gubser-flow tests \cite{Marrochio2015,Du2020,Ingles2026}.
(i)~Choose initialization~A or~B and obtain
$\hat{\mathcal E}(\rho)$, $\hat{\mathcal N}(\rho)$,
$\hat\pi^{\eta\eta}(\rho)$, and $\hat n^\eta(\rho)$, either by
integrating Eqs.~\eqref{eq:sys_E}, \eqref{eq:sys_pi},
\eqref{eq:sys_N}, and~\eqref{eq:sys_n} or from the recursion
of Sec.~\ref{sec:gubser}.
(ii)~At the initial proper time of the code, evaluate
$\rho(\tau,r)$ from
Eq.~\eqref{eq:gubser_numerical_coordinate_map} at every cell
or particle and set the thermodynamic fields from
Eq.~\eqref{eq:gubser_numerical_milne_thermo}, the flow
velocity from Eqs.~\eqref{eq:gubser_radial_velocity}
and~\eqref{eq:gubser_velocity_milne}, the shear-stress tensor
from Eqs.~\eqref{eq:gubser_results_shear_amplitude},
\eqref{eq:gubser_results_tensor_general},
and~\eqref{eq:gubser_results_tensor_temporal}, and the
diffusion current from
Eq.~\eqref{eq:gubser_numerical_milne_dissipative}, with
$n^\tau=n^x=n^y=0$. All fields are independent of $\eta$.
(iii)~Evolve with the conformal closure $P_0=\mathcal E/3$,
$T=P_0/\mathcal N$, $\Pi=0$, and the coefficients of
Sec.~\ref{subsec:transport_coefficients}.
(iv)~Compare, at later proper times, the profiles of
$\mathcal E$, $\mathcal N$, the radial velocity, the
components of $\pi^{\mu\nu}$, and $n^\eta$ with the reference
evaluated at the same points.

The longitudinal diffusion component changes sign
under $\eta\mapsto-\eta$ and would vanish in a strictly
reflection-symmetric configuration. It is nevertheless a
legitimate auxiliary test field. Its independence of $\eta$
makes its divergence vanish, and the adopted truncation
leaves it decoupled from the energy-momentum sector.
The mode probes the implementation of the relaxation
equation~\eqref{eq:dnmr_diffusion_general}, including its
geometric terms, on a flow with transverse expansion. The same
strategy is adopted in Ref.~\cite{Du2020}. The gradient-driven
source proportional to $\kappa_n$ vanishes identically
in both flows, leaving that coefficient untested.
The bulk sector is probed in Bjorken flow because conformal
symmetry excludes it from Gubser flow.

Initialization~A provides a setup closely related to
earlier Gubser tests. The initial spatial domain must
remain within its finite radial extent described in
Sec.~\ref{subsec:results_gubser}. Any regulation of large
dissipative stresses modifies the reduced equations
whenever the regulator is active. A comparison must
therefore use an inactive regulator or be restricted to
the region in which it has no effect.

Initialization~B with $\rho_0=-2.3$ is particularly suitable
for an initial validation test, since the forward
propagation gives $R_\pi<0.15$ and positive effective
pressures throughout the sampled profiles.
Its geometric domain is given by
Eq.~\eqref{eq:gubser_numerical_B_domain}. An earlier initial
hypersurface increases the radial extent and requires a
new matching of the initial energy density. The pressure
anisotropy must then be reassessed.

Both initializations provide data over a finite
transverse disk at the initial Milne time. If boundary
values are unavailable from the reference solution,
comparisons in a causal implementation must be confined
to the domain of dependence of the prescribed initial
data. A conservative interior radius is obtained by
reducing the initial radius by the elapsed proper time
in units with $c=1$, as long as this radius is positive.

\subsection{Accuracy of the reference}
\label{subsec:protocol_accuracy}

The primary reference is the coupled numerical
integration of the reduced equations with the
specified tolerances. The analytical representations
provide complementary checks. In Bjorken flow the
ideal-background solutions agree with independent
numerical integrations of their defining equations,
with maximum regularized fractional discrepancies
below $10^{-6}$. For the first-pass closed shear and
diffusion expressions these discrepancies are below
$10^{-9}$. In Gubser flow, the refinement study
(Tables~\ref{tab:gubser_convergence}
and~\ref{tab:gubser_B_convergence}) exhibits first-order
global error reduction with respect to the interval
threshold on the regular domain investigated.

The analytical and semi-analytical representations
can also serve as reference profiles when their
quantified errors are below the desired tolerance.
At $\delta_\chi=10^{-3}$, the closed Gubser construction
gives maximum discrepancies below $0.09\%$ for the
fields in Table~\ref{tab:gubser_results_errors}
(initialization~A) and below $0.05\%$ for the energy
density and longitudinal shear stress of initialization~B,
using the amplitude normalization
\eqref{eq:numerical_normalized_error}. In the Bjorken
parameter scan, the second shear iterate gives a
maximum pointwise relative discrepancy below $0.25\%$.
The accuracy required for a multidimensional benchmark
should be assessed for the specific observables, error
normalization, and thermodynamic regime, including the
more sensitive auxiliary diffusion mode and the
bulk-pressure channel.

% ============================================================
% VIII. CONCLUSIONS
% ============================================================

\section{Conclusions}
\label{sec:conclusions}

We have developed analytical and semi-analytical
approximations to second-order dissipative relativistic
hydrodynamics under Bjorken and Gubser symmetries.
The reduced systems follow from a DNMR-type truncation
with a Gamma-law thermodynamic closure and
kinetic-theory-motivated transport coefficients.
The temperature entering the relaxation rates depends
on both the energy density and the conserved number
density. Direct numerical integration of the coupled
reduced equations provides the reference against which
we assess the accuracy of the analytical constructions.

For Bjorken flow, a finite mass parameter permits the
inclusion of shear stress, bulk pressure, and the
auxiliary longitudinal diffusion mode in the same
nonconformal system. The first-pass solutions for shear
stress and diffusion are obtained in closed form on the
ideal-order background, the former in terms of Kummer
functions. The bulk pressure and the dissipative energy
correction are evaluated by quadrature. For the benchmark
$m/T_0=1/7$ and $\bar\eta=0.2$, the maximum pointwise
relative deviations are $0.038\%$ for energy density,
$1.6\%$ for shear stress, and $0.57\%$ for bulk pressure.
Updating the temperature with the first-pass dissipative
energy correction and restoring the bulk-to-shear coupling
in the shear iterate reduce the maximum pointwise
deviations to about $0.0024\%$ for shear stress and
$0.041\%$ for diffusion.

The scan over 40 sampled pairs in the ranges
$0.05\leq\bar\eta\leq0.6$ and $0.05\leq m/T_0\leq1$
shows that the first-pass energy-density discrepancy
remains below $1\%$, while that of the first-pass shear
stress can reach approximately $17\%$. The first-pass
diffusion error grows substantially at late times,
reflecting the accumulated temperature difference in
the relaxation exponent. One further iteration reduces
the maximum pointwise deviations throughout the sampled
parameter grid to below $0.25\%$ for shear stress and to
at most about $2.01\%$ for the auxiliary diffusion current.

For conformal Gubser flow, we constructed a recursive
piecewise approximation whose local shear-stress, energy,
and diffusion solutions involve elementary and Gauss
hypergeometric functions. The interval-refinement study
is consistent with first-order global convergence.
At $\delta_\chi=10^{-3}$, the closed construction reproduces
the tabulated profiles of initialization~A with maximum
amplitude-normalized discrepancies below $0.09\%$.
For initialization~B, the corresponding discrepancies
for energy density and longitudinal shear stress are
below $0.05\%$. The semi-analytical variant, which retains
the exterior relaxation exponential and evaluates the
energy source by quadrature, further improves the
accuracy.

The comparison of initializations also clarifies the
scope of the Gubser reference solutions. For the adopted
closure, backward continuation from $\rho=0$ generates
large pressure anisotropies and ultimately a finite-radius
singularity outside the sampled benchmark domain.
The forward evolution from the earlier hypersurface
$\rho_0=-2.3$ with vanishing initial shear stress gives
positive effective pressures and $R_\pi<0.15$ throughout
the sampled profiles, making initialization~B a useful
alternative for numerical validation.

These results provide reference solutions for validating
multidimensional implementations of the selected
second-order hydrodynamic equations, including
grid-based and smoothed-particle hydrodynamics codes.
Section~\ref{sec:benchmark_protocol} describes how to
construct the initial data and compare the evolved
fields at fixed proper time.
The symmetry reductions isolate several dissipative
couplings and the bulk sector in Bjorken flow.
The gradient-driven diffusion source vanishes in both
flows, leaving the diffusion coefficient itself
untested. Agreement with the reference provides a
test of the numerical implementation within the
specified closure and normalization. Establishing the
microscopic validity of the transport parametrization
and the applicability of hydrodynamics requires
additional physical criteria. Extensions to more
general equations of state, gradient-driven diffusion,
and higher-order recursive approximations are natural
directions for future work.

\begin{acknowledgments}
J.C.J. acknowledges support from the Conselho Nacional de
Desenvolvimento Cient\'ifico e Tecnol\'ogico (CNPq) under
Grant Nos.~151390/2024-0, 201218/2025-9, and 201307/2026-0.
J.C.J. also acknowledges the hospitality of the Department
of Physics at San Diego State University, where part of
this work was carried out.
\end{acknowledgments}
% ============================================================
% BIBLIOGRAPHY IN FIRST-CITATION ORDER
% ============================================================

\end{document}